\documentclass{article}
\usepackage{amsthm}
\usepackage{amsmath}
\usepackage{amssymb}
\usepackage{hyperref}
\usepackage{cleveref}
\usepackage[a4paper, total={6in, 10in}]{geometry}
\usepackage{graphicx}
\usepackage{xcolor}
\usepackage{tikz}
\usepackage{chngcntr}
\usepackage{caption}
\usepackage{pdfpages}
\usepackage{picture}
\usepackage{subcaption}
\usetikzlibrary{patterns}
\usepackage{booktabs}
\usepackage{tikz-3dplot}
\usepackage{tablefootnote}
\newtheorem{definition}{Definition}
\newtheorem{theorem}{Theorem}[section]

\newtheorem{lemma}[theorem]{Lemma}
\newtheorem{observation}[theorem]{Observation}
\newtheorem{claim}[theorem]{Claim}

\title{Output-sensitive Algorithms for Pareto Sum}

\author{Geri Gokaj\\{\footnotesize Karlsruhe Institute of Technology}
\and Luzie Marianczuk\\{\footnotesize Johannes Gutenberg University of Mainz}
\and Carina Truschel\\{\footnotesize University of Konstanz}}

\date{}

\newcommand{\Q}{\ensuremath{\mathcal{Q}}}
\newcommand{\R}{\ensuremath{\mathbb{R}}}

\usepackage{tikz,xcolor,graphicx}
\usepackage[ruled,vlined,linesnumbered]{algorithm2e}
\SetKw{Return}{return}
\SetKw{KwNot}{not}
 
\SetKwProg{Fn}{Function}{:}{}
\SetKwFunction{FirstAlive}{FirstAlive}
\SetKwFunction{Advance}{Advance}
\SetKwInput{KwRequire}{Requires}
\SetKwInput{KwEnsure}{Ensures}
\SetKw{KwAnd}{and}
\SetKw{KwOr}{or}
\SetKw{Break}{break}

\SetKwFunction{Dominated}{Dominated}\SetKwFunction{Update}{Update}\SetKwFunction{Build}{Build}
\usepackage[noend]{algpseudocode}
\usepackage{mathtools}

\newcommand{\bigO}{\mathcal{O}}
\DeclareMathOperator*{\lexmin}{\min lex}
\begin{document}

\maketitle

\begin{abstract}
The \emph{Pareto sum} of two sets $A, B \subseteq \R^d$ is the Pareto front of their Minkowski sum $A+B$. It arises frequently when multi-criteria optimization algorithms combine partial solutions and is a major bottleneck in route planning. Recent work has led to a thorough understanding of the two-dimensional case, but beyond it many algorithmic and engineering approaches remain unexplored. In particular, already in three dimensions no algorithm is known that avoids both computing and storing all of $A+B$.

We fill this gap for every fixed dimension $d \geq 3$ with three new algorithms: \emph{Sort \& Skip}, \emph{Spatial Subdivision} and \emph{Pareto Sum via maximal empty orthants}. Sort \& Skip is a very simple algorithm that already achieves output-sensitive space, and the other two are output-sensitive in both time and space.

On the engineering side, we show on real-world data that output-sensitivity matters in practice. We implement our algorithms alongside the state of the art and compare them in an extensive experimental study with up to six competing approaches. Sort \& Skip consistently outperforms the state of the art on both synthetic and real-world data while guaranteeing output-sensitive space. For small outputs, the other two algorithms turn their output-sensitive running time into speedups of orders of magnitude.
\end{abstract}

\section{Introduction}
Many algorithms for multi-objective optimization problems rely on efficient merging and combining of partial solutions and filtering of dominated solutions. This process is captured by the Pareto sum problem, where we are given two Pareto sets $A,B$ and need to determine the set of non-dominated solutions in the Minkowski sum $M := \{ a+ b \mid a \in A, b \in B \} $, called Pareto sum (and denoted by $PS(A,B)$). Computing Pareto sums occurs as a frequent subroutine for various multi-objective optimization problems, such as in dynamic programming for shortest paths \cite{HernandezZKFS24}, multi-dimensional Knapsack \cite{ehrgott2000survey, erlebachApproxKnapsack}, multi-objective set cover \cite{lust2014variable}, multi-objective spanning tree and TSP \cite{konen2025parameterized} and multi-objective integer programming \cite{schulze2019multi}, as well as in multi-constraint problems \cite{Baldacci2011,Tilk2017}. Beyond these, the three-dimensional case appears as a subroutine in computational biology \cite{LibeskindHadasWBK14}. A prominent example is multi-objective route planning, where partial solutions are combined frequently and dominance filtering is required to keep the amount of intermediate solutions, and thereby computation times, manageable. The goal is to compute the set of Pareto-optimal paths from a given start node to a target node in a road network where edges are assigned multiple cost metrics. Especially when computing Pareto sums in hierarchical structures such as Contraction Hierarchies \cite{storandt2012route, FunkeHSST24LB, zhang2023efficient} partial paths are combined constantly, and there the Pareto sum problem becomes the bottleneck for practical performance.

Even though the Minkowski sum of two Pareto sets $A,B$ each of size $n$ has a quadratic size, it typically contains many dominated points. Hence, all algorithms that rely on computing and storing all points in $M$ maintain many redundant points and thus make inefficient use of space resources. In particular, once Pareto sum computation requires combining large input sets, the quadratic size of the Minkowski sum might render the entire computation infeasible on reasonable space restrictions. For bi-objective route planning the importance of output-sensitive space consumption for the Pareto sum problem was emphasized in \cite{FunkeHSST24LB}, which naturally extends to multi-objective route planning as well \cite{storandt2012route, funke2017personal}. Note that any algorithm enumerating the Minkowski sum requires $\Omega(n^2)$ time anyway. Ideally, both the running time and the space of an algorithm depend on the output size $k$ of the resulting Pareto sum, rather than on $n^2$.

The two-dimensional case has been well studied \cite{FunkeHSST24LB,GokajKST25,gokaj2026approximatingparetosumbounded,klamroth2024efficient,karathanasis_et_al:LIPIcs.ESA.2025.59}. Output-sensitive algorithms Sort \& Compare and Successive Sweep Search have been established in \cite{FunkeHSST24LB} with running times in $\bigO(n^2 \log n)$ and $\bigO(nk + n \log n)$, respectively. Interestingly, it was shown by \cite{GokajKST25} that two-dimensional Pareto sum over integers is fine-grained equivalent to an imbalanced variant of $3$-SUM called All-ints $3$-SUM$(n,n,k)$\footnote{Given sets $A,B$ of size $n$, set $C$ of size $k \leq n$, determine for each $c \in C$ if $\exists a \in A, b\in B$ s.t $a+b=c$.}. Naively, All-ints $3$-SUM$(n,n,k)$ can be solved in time $\tilde{\bigO}(nk)$\footnote{The notation $\tilde{\bigO}$ hides polylogarithmic factors}, but the recent $3$-SUM breakthroughs \cite{AlmanVW26, ChanIMY26} immediately give speedups for All-ints $3$-SUM$(n,n,k)$ in the regime $k=\Theta(n)$ (and nearby regimes), and thereby also a $\bigO((nk)^{1-\epsilon})$-time output sensitive algorithm for $2$-dimensional Pareto sum in these regimes. Perhaps needless to say, these algorithms do not seem too practical for now and the reduction only works for Pareto sum with integer sets.

Beyond two dimensions, much less is known. Already for $d=3$, no algorithm which is output-sensitive in time is known. This was left as an open question in \cite{FunkeHSST24LB}, and leads to our research question:
\begin{center}
\emph{Can we design practical output-sensitive Pareto sum algorithms for dimensions $d \geq 3$?}
\end{center}
A running time of $\bigO(nk)$ can mean spending about $n$ operations per output point. By the fine-grained equivalence of two-dimensional Pareto sum over integers with All-ints $3$-SUM$(n,n,k)$, doing substantially better in practice would require a practical improvement over the textbook approach for that problem. We make use of this observation when designing our algorithms.

\subsection{Related Work}
For higher dimensions $d \geq 3$ several algorithms for non-dominance filtering \cite{kung1975finding, kirkpatrick1985output, chen2012maxima} exist that can be applied to the Pareto sum problem by computing the Minkowski sum and simply filter dominated points afterwards. Naturally, these algorithms are not tailored towards the Pareto sum problem and are bound to have time and space in $\Omega(n^2)$. 

Multiple data structures handle non-dominance filtering while maintaining Pareto sets. Notable are ND trees \cite{JaszkiewiczLust}, space-partitioning ND trees \cite{lang2022space} and most recently ND+ trees \cite{karathanasis_et_al:LIPIcs.ESA.2025.59}. These approaches operate by obtaining the Minkowski sum and then successively maintaining its Pareto set by inserting (and pruning) points, though with lexicographic ordering, ND+ trees are guaranteed to exclusively contain Pareto sum points, eliminating the need for pruning. Still, all three of these algorithms require quadratic space as well.

The UPool algorithm \cite{kerberenes2022computing} uses the structure of the Minkowski sum and a priority queue to process points in lexicographical order, with a specific focus on successively computing the Minkowski sum over a finite family of subsets, rather than just two sets. The work does not contain a precise space or running time analysis, only discussing the sorting phase.

Considering the Pareto sum problem in $d \geq 3$ dimensions, the NonDomDC algorithm \cite{klamroth2024efficient} is the state-of-the-art outperforming the approaches of \cite{kerberenes2022computing}. This algorithm uses the structure of the Minkowski sum to efficiently compute the Pareto sum. However, it also requires access to the entire sum, thus also having quadratic space consumption. 

The complexity of Pareto sum has further theoretical relevance as demonstrated in \cite{GokajK25}. In particular, Pareto sum is hard for a large class of logical, additive and geometric problems.

\subsection{Our Contribution}
In this paper, we tackle the problem of efficiently computing Pareto sums of higher-dimensional Pareto sets with a focus on obtaining output-sensitive space consumption and running times. Our contributions can be stated as follows:
\begin{itemize}
    \item Building on the two-dimensional Sort \& Compare algorithm of~\cite{FunkeHSST24LB}, we obtain \emph{Sort \& Skip}: a generalization to higher dimensions with three improvements that speed it up substantially: a dominance structure that exploits structural properties of the problem, lazy insertion into the priority queue, and row witnesses. The algorithm remains simple and uses output-sensitive space.

    \item For small outputs, we design two new algorithms with output-sensitive running time. Both maintain a search region that contains every undiscovered Pareto sum point and repeatedly query the search region for a new point. The two algorithms make opposite choices in how they represent this search region. The \emph{Subdivision} algorithm keeps the search space as a union of pairwise disjoint boxes and runs in time $\tilde{\bigO}(nk^{d-1})$, whereas the \emph{Pareto Sum via maximal empty orthants} algorithm keeps it as a union of overlapping orthants\footnote{An orthant is a box that is unbounded from below in every coordinate.} and runs in time $\tilde{\bigO}(nk^{\lfloor d/2 \rfloor})$ for $k \in \bigO(n)$. To the best of our knowledge, these are the first algorithms with output-sensitive running time for $d \geq 3$, which answers an open question of~\cite{FunkeHSST24LB}. 
    
    \item All three algorithms are engineered for practical performance (Section~\ref{sec:Implementation}), including the query function that poses the main bottleneck of the two box based approaches, and suitable heuristics and data structures for all three algorithms. 

    \item We analyze the relative size of Pareto sums arising from route planning data considering up to $d=8$ cost dimensions. For the majority of instances, less than $10 \%$ of the Minkowski sum belongs to the Pareto sum, and in the three-dimensional case it is well below $1 \%$ (Section~\ref{sub:OutputExp}). This underscores the importance of algorithms with output-sensitive space consumption.
    Finally, an experimental study compares all approaches of Table~\ref{tab:algos}, each implemented and engineered by us, on synthetic data and on real-world data from multi-objective route planning (Section~\ref{sec:eval}). Sort \& Skip is the fastest algorithm when the output is large, and the two box based algorithms are the fastest when it is small. 
\end{itemize}

\begin{table}[h]
\caption{Worst-case running time and space, for input Pareto sets of size $n = \max(|A|,|B|)$ and output size $k = |PS(A,B)|$. The first block is prior work, with the bounds as stated in the cited works\tablefootnote{\cite{kerberenes2022computing} only includes a partial and implicit running time analysis.}; the second block is this paper. }
\label{tab:algos}
\centering
\begin{tabular}{@{}*{4}{l}@{}}
\toprule
\textbf{Algorithm} &
\textbf{Time} & \textbf{Space} & \textbf{Ref.}\\
\midrule
SPND trees &
$\bigO(n^4)$ & $\bigO(n^2)$ & \cite{lang2022space}\\
ND$^+$ trees &
$\bigO(n^4)$ & $\bigO(n^2)$ & \cite{karathanasis_et_al:LIPIcs.ESA.2025.59}\\
NonDomDC &
$\bigO(n^3)$ & $\bigO(n^2)$ & \cite{klamroth2024efficient}\\
KLP &
$\bigO(n^2\log^{d-2}n)$& $\bigO(n^2)$ & \cite{kung1975finding}\\
UPool &
$\bigO(n^2(\log n+k))$ & $\bigO(n^2)$ & \cite{kerberenes2022computing}\\
\midrule
Brute force &
$\bigO(n^4)$ & $\bigO(n+k)$ & \S\ref{sub:bruteForce}\\
Sort \& Compare &
$\bigO(n^2(\log n + \log^{d-1}k))$ & $\bigO(n+k\log^{d-1}k)$ & \S\ref{sec:skip}\\
Sort \& Skip &
$\bigO(n^2(\log n + \log^{d-2}k))$ & $\bigO(n+k\log^{d-2}k)$ & \S\ref{sec:skip}\\
Subdivision &
$\bigO(n\min\{k^{d-1},n^2\}\log^{d-2}n)$ & $\bigO(n\log^{d-2}n+k^{d-1})$ & \S\ref{sec:sub_d_dim}\\
Empty orthants &
$\bigO(nk^{\lfloor d/2\rfloor}\log^{d-2}n + k^{\lfloor d/2\rfloor+1}\log^{d-2}k)$ & $\bigO(n\log^{d-2}n+k^{\lfloor d/2\rfloor})$ & \S\ref{sec:meo}\\
\bottomrule
\end{tabular}
\end{table}

\section{Technical Overview of the Algorithms}
In the following, we describe the theoretical basis of our Algorithms designed for Pareto sum in $\R^d$. In order for the algorithms to perform efficiently in practice, substantial engineering is required, which we describe in Section \ref{sec:Implementation}. Note that we can assume that input sets $A,B$ are Pareto sets, or preprocess them in time $\bigO(n \log^{d-2}(n))$ via \cite{kung1975finding} if needed. While all three algorithms are designed for dimensions $d\geq3$, they are valid for $d=2$ as well.

\subsection*{Preliminaries}
For $n \in \mathbb{N}$ let $[n] = \{1,\dots,n\}$. For $a, b \in \R^d$ we write $a \leq b$ if $a_i \leq b_i$ for all $i \in [d]$, and $a < b$ if $a_i < b_i$ for all $i \in [d]$. The point $a$ \emph{weakly dominates} $b$ if $a \leq b$, and $a$ \emph{dominates} $b$ if $a \leq b$ and $a \neq b$. The \emph{Pareto front} of a set $S \subseteq \R^d$ consists of the points of $S$ that are not dominated by any point of $S$, and $S$ is a \emph{Pareto set} if it equals its Pareto front. We write $a \leq_{lex} b$ if $a = b$, or $a_i < b_i$ for the first coordinate $i$ in which $a$ and $b$ differ, and $\lexmin(S)$ for the minimum of $S$ in this order. Note that $a \leq b$ implies $a \leq_{lex} b$. The \emph{Pareto sum} $PS(A,B)$ of two sets $A, B \subseteq \R^d$ is the Pareto front of their Minkowski sum $A+B = \{a+b \mid a \in A,\ b \in B\}$.

\subsection*{Sort \& Compare}\label{overview:sc}
The basis for our first Algorithm is the Sort \& Compare algorithm from \cite{FunkeHSST24LB}, designed for two-dimensional Pareto sum, which readily transfers to higher-dimensions. The straight-forward generalization of the Sort \& Compare algorithm takes two lexicographically sorted Pareto sets $A,B \subseteq \R^d$ as input and returns their Pareto sum $PS(A,B) \subseteq A + B$. We  maintain a lexicographic min-priority queue of $n$ points, one for each row\footnote{In \cite{FunkeHSST24LB}, the matrix $M$ is traversed column-wise; this yields the same result since $A+B$ is symmetric.} of the Minkowski sum matrix $M$. The min-priority queue is initialized with the first point in each of the $n$ rows of $M$ i.e., $\{M_{i,0} \mid i \in [n] \}$. In each iteration, we extract the current min-element from the priority queue and check for dominance against previously established Pareto sum points. If the candidate point is not dominated, it is part of the Pareto sum, otherwise it is discarded. After processing a candidate $M_{i,j}$, we advance along its row until we reach a successor $M_{i,j'}$ that is not dominated by the most recently established Pareto sum point, if such a point exists, and insert it into the queue. All intermediary row points are discarded. With the initial sorting of the input sets $A,B$ and the row-wise insertion, the points of the Minkowski sum are extracted from the queue in global lexicographic order, making it sufficient to check for potential dominators among previously established Pareto sum points. 
The priority queue holds at most $n$ points at any one time, one per row, allowing us to process the Minkowski sum in lexicographic order in running time $\bigO(n^2 \log n)$ with only $\bigO(n)$ space consumption. The identified Pareto sum points are stored in a dominance structure, which is also used to perform dominance checks. Using orthogonal range trees with fractional cascading yields a total running time in $\bigO(n^2(\log n+ \log^{d-1}k))$ and space in $\bigO(n+k\log^{d-1}k)$ for any $d\geq 3$. 

\subsection*{Sort \& Skip}\label{overview:skip}
While the Sort \& Compare algorithm readily transfers to higher-dimensions, a naive implementation does not perform well in practice. The two-dimensional case in \cite{FunkeHSST24LB} benefits from a structural exploit that results in constant (rather than logarithmic) time for each dominance check, i.e. $\bigO(\log^{d-2}k)$, rather than $\bigO(\log^{d-1}k)$. This benefit does not transfer to $d\geq 3$. We suggest three major improvements of the higher dimensional Sort \& Compare leading to our Sort \& Skip algorithm; a dominance structure that exploits structural qualities of the problem, a more thorough filtering procedure for points prior to adding to the priority queue, and a more specialized preliminary witness test. 

First, we observe that due to the points being processed in lexicographical order, only the last $d-1$ coordinates are relevant for dominance checks. Instead of performing dominance checks directly on the identified Pareto sum points, we use a separate dominance structure $F$, for which we can omit the first coordinate. $F$ then does not store the actual Pareto sum points, but only the relevant information of potential dominators for future candidates. This both reduces the dimensionality of $F$ and allows pruning based on dominance on only the last $d-1$ coordinates. We can again use orthogonal range trees with fractional cascading. 

As a second major improvement, we elaborate on the filter applied to new points before they are added to the priority queue. The original Sort \& Compare algorithm makes use of the \textit{move-to-front} heuristic \cite{Bentley1993}, which observes that more recently discovered Pareto sum points tend to be strong dominator candidates for future checks, by employing a witness of such a point. New Minkowski sum points are only inserted into the priority queue if they are not dominated by this witness. For the Sort \& Skip, we additionally perform a full dominance check with the entirety of $F$ before inserting into the queue. 

Finally, we elaborate on the idea of the witness itself. Instead of a global witness, we use individual witnesses for each row, and instead of the most recently established Pareto sum point, we use the most recent dominator of a point within that row. We always consult the witness before checking for dominance with $F$, both before inserting points into the priority queue, and after extracting them. This is more rigorous than the single witness employed by the Sort \& Compare without affecting the total running time or space consumption. Applying all of these improvements to the Sort \& Compare (Algorithm \ref{alg:sweep}) yields our first algorithm, the Sort \& Skip (Algorithm \ref{alg:skip}), whose full details can be found in Section \ref{sec:skip}.

\begin{theorem}
The Sort \& Skip algorithm solves the $d$-dimensional Pareto sum problem in running time $\bigO(n^2 (\log n + \log^{d-2}k))$ and space $\bigO(n+k\log^{d-2}k)$.
\end{theorem}

\subsection*{Search Space methods and Query}
The two dimensional case suggests a budget of about $n$ work per output Pareto sum point. Motivated by this insight, we design algorithms which maintain a search space of undiscovered Pareto sum points in which we repeatedly query for a new Pareto sum point. Let us first see how we can achieve such a query function. To this end, we consider regions in the form of \emph{boxes} $\Q=\bigtimes_{i = 1}^{d} I_i$ with half-open intervals $I_i$, and \emph{orthants} $C(u)=\{x \in \R^d\mid x<u\}$. 

Given a box $\Q$ with the aim to find the lexicographically minimal point $p_{min} \in A+B$ that lies within $\Q$, i.e. $p_{min}=\lexmin((A+B)\cap \Q)$, let us try to achieve this in time $\tilde{\bigO}(n)$.

Note that $p_{min}=a+b$ for some $a \in A, b\in B$; a simple idea is to iterate over all possible $b \in B$ and find the lexicographically minimal point $a\in A$ in the region $\Q-b$ (the box $\Q$ translated by the vector $-b$). Each $b \in B$ yields such a point and from the resulting sums we can choose $p_{min}$ as the lexicographic minimum. This leads us to the simple Algorithm \ref{algo:query_d_dim_intro}, which we use as a subroutine in the following algorithms.

\begin{algorithm}[H]
    \caption{Query $(\Q, T_A, B)$}
    \label{algo:query_d_dim_intro}
    \KwIn{A box $\Q $; a structure $T_A$ that realizes $T_A(\Q)=\lexmin(A \cap \Q)$, or $(\infty,\dots,\infty)$ if $A\cap \Q$ is empty; 
    $B \subset \R^d$.}
    \KwOut{$p_{min} = \lexmin((A + B)\cap\Q)$, or $(\infty,\dots,\infty)$ if $(A+B)\cap\Q$ is empty.}
    $p_{min} \leftarrow (\infty,\dots, \infty)$\\
    \For{$b \in B$}{
        $a_{min} \leftarrow T_A(\Q-b)$\\
        $p_{min} \leftarrow \lexmin(a_{min} + b , p_{min})$\\
    }
    \Return{$p_{min}$}
\end{algorithm}

Implementing $T_A$ as an orthogonal range tree with fractional cascading on $A$ allows us to realize $T_A(\Q)$ for any region $\Q$ (box or orthant) in polylogarithmic time, yielding total running time $\bigO(n\log^{d-1}(n))$ per Query and space $\bigO(n\log^{d-1}(n))$ for $T_A$. Note that by the improvements described in Section \ref{sec:Implementation} in Lemma \ref{lem:eng-first} and Observation\ref{obs:orthants}, we can reduce both of these bounds by one log factor, achieving $\bigO(n\log^{d-2}(n))$ time and space.

With this subroutine, it remains to design algorithms which maintain a search space to repeatedly query for new Pareto sum points.

\subsection*{Spatial Subdivision}
\begin{figure}[h]
\centering
\begin{tikzpicture}[scale=0.34,>=stealth,line join=round,line cap=round,
  pt/.style={circle,fill=black,inner sep=1.5pt},
  edge/.style={black!55},
  cut/.style={black!55,densely dashed},
  guide/.style={black!45,densely dotted},
  lab/.style={font=\small}]

\def\op{0.60}
\colorlet{cellA}{blue!50!cyan}
\colorlet{cellB}{orange}

\fill[black!8,opacity=\op] (0,0,0)--(2,0,0)--(2,6,0)--(0,6,0)--cycle;
\fill[black!13,opacity=\op] (0,0,0)--(0,6,0)--(0,6,6)--(0,0,6)--cycle;
\fill[black!11,opacity=\op] (0,6,0)--(2,6,0)--(2,6,6)--(0,6,6)--cycle;
\fill[black!11,opacity=\op] (0,0,0)--(2,0,0)--(2,0,6)--(0,0,6)--cycle;
\fill[black!6,opacity=\op] (0,0,6)--(2,0,6)--(2,6,6)--(0,6,6)--cycle;

\fill[cellA!28,opacity=\op] (2,0,0)--(6,0,0)--(6,3,0)--(2,3,0)--cycle;
\fill[cellA!42,opacity=\op] (2,0,0)--(6,0,0)--(6,0,6)--(2,0,6)--cycle;
\fill[cellA!36,opacity=\op] (2,3,0)--(6,3,0)--(6,3,6)--(2,3,6)--cycle;
\fill[cellA!48,opacity=\op] (6,0,0)--(6,3,0)--(6,3,6)--(6,0,6)--cycle;
\fill[cellA!22,opacity=\op] (2,0,6)--(6,0,6)--(6,3,6)--(2,3,6)--cycle;

\fill[cellB!38,opacity=\op] (2,3,0)--(6,3,0)--(6,6,0)--(2,6,0)--cycle;
\fill[cellB!50,opacity=\op] (2,6,0)--(6,6,0)--(6,6,3)--(2,6,3)--cycle;
\fill[cellB!62,opacity=\op] (6,3,0)--(6,6,0)--(6,6,3)--(6,3,3)--cycle;
\fill[cellB!44,opacity=\op] (2,3,3)--(6,3,3)--(6,6,3)--(2,6,3)--cycle;

\fill[black!36,opacity=\op] (2,3,3)--(6,3,3)--(6,3,6)--(2,3,6)--cycle;
\fill[black!36,opacity=\op] (2,6,3)--(6,6,3)--(6,6,6)--(2,6,6)--cycle;
\fill[black!46,opacity=\op] (6,3,3)--(6,6,3)--(6,6,6)--(6,3,6)--cycle;
\fill[black!26,opacity=\op] (2,3,6)--(6,3,6)--(6,6,6)--(2,6,6)--cycle;
\fill[black!31,opacity=\op] (2,3,3)--(2,6,3)--(2,6,6)--(2,3,6)--cycle;

\draw[edge]
  (0,0,0)--(6,0,0)--(6,6,0)--(0,6,0)--cycle;
\draw[edge]
  (0,0,6)--(6,0,6)--(6,6,6)--(0,6,6)--cycle;
\draw[edge]
  (0,0,0)--(0,0,6)  (6,0,0)--(6,0,6)
  (6,6,0)--(6,6,6)  (0,6,0)--(0,6,6);

\draw[cut]
  (2,0,0)--(2,6,0)--(2,6,6)--(2,0,6)--cycle;

\draw[cut]
  (2,3,0)--(6,3,0)  (2,3,6)--(6,3,6)
  (2,3,0)--(2,3,6)  (6,3,0)--(6,3,6);

\draw[cut]
  (2,3,3)--(6,3,3)  (2,6,3)--(6,6,3)
  (2,3,3)--(2,6,3)  (6,3,3)--(6,6,3);

\draw[guide] (2,3,3)--(2,3,0);
\draw[guide] (2,3,3)--(2,0,3);
\draw[guide] (2,3,3)--(0,3,3);

\node[pt] at (2,3,3) {};
\node[above, xshift=4pt, yshift=2pt, lab] at (2,3,3) {$p^*$};

\draw[->] (0,0,0)--(7.2,0,0) node[right, lab] {$x$};
\draw[->] (0,0,0)--(0,7.2,0) node[below right, lab] {$y$};
\draw[->] (0,0,0)--(0,0,7.2) node[above left, lab] {$z$};

\node[lab] at (4.2, 1.2, 5.5) {$\Q_1$};
\node[lab] at (4.5, 6.0, 1.2) {$\Q_2$};
\node[lab] at (4.5, 4.5, 5.2) {$D_2$};
\node[lab] at (0.8,4, 4.8) {$D_1$};

\end{tikzpicture}
\caption{Subdivision of a box $\Q\subseteq\R^3$ induced by the point $p^*$. Since $p^*$ is lexicographcally minimal in $(A+B)\cap \Q$, the region $D_1$ is empty of any point of $A+B$. Every point in the region $D_2$ is dominated by $p^*$. Further Pareto sum points can therefore only lie in $\Q_1$ and $\Q_2$.}
\label{fig:subdivision}
\end{figure}
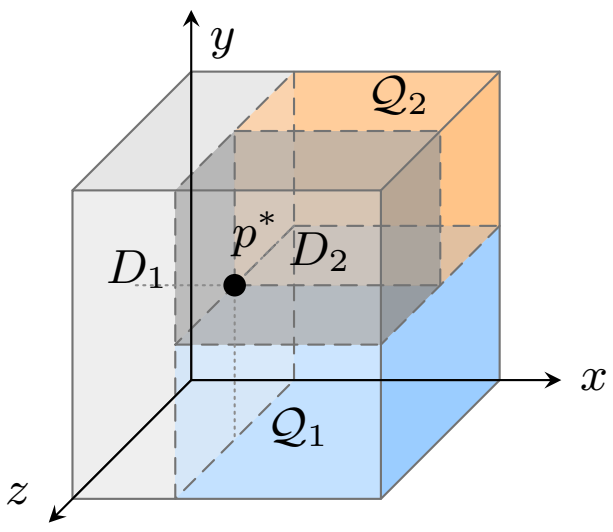

Our second algorithm partitions the space $\R^d$ into disjoint regions in the form of boxes, only examining regions that can feasibly contain new Pareto sum points. We initialize the search space by a big box $\R^d$, and process all following sub-boxes in strictly lexicographical order by maintaining them in a priority queue. For the box $\Q$ at the front of the queue, we query the lexicographically minimal point $p_{min} \in (A+B) \cap \Q$. If $p_{min}$ is not dominated by any previously established Pareto sum point, we add it to the output and set $p^*=p_{min}$. Otherwise $p_{min}$ is dominated by some established Pareto sum point $p^*$, and we crucially leverage this dominator for the subdivision instead. In both cases we subdivide the active box $\Q$ along $p^*$. For $i \in [d-1]$ let
\[
  \Q_i \;=\; \Q \cap \{\, q \in \R^d \mid  q_j \ge p^*_j \text{ for } j \le i,
  \;\; q_{i+1} < p^*_{i+1} \,\},
\]
and let $D_1 = \Q \cap \{q \in \R^d \mid q_1 < p^*_1\}$ and $D_2 = \Q \cap \{q \in \R^d  \mid q \ge p^*\}$. Every point of $\Q$ lies in exactly one of these $d+1$ sets, and each of them is again a box, being the intersection of $\Q$ with axis-parallel halfspaces. Notably the sub-boxes are disjoint. We illustrate this in Figure~\ref{fig:subdivision} for dimension $d=3$. Furthermore, it is quickly apparent that $D_1$ contains no point of $A+B$ and $D_2$ no further Pareto sum point, so only the boxes $\Q_1,\dots,\Q_{d-1}$ need to enter the queue. Every processed box costs one query, so the running time is $\tilde{\bigO}(n)$ per box, thus it remains to precisely bound the number of boxes ever created. We do this carefully in Section \ref{sec:sub_d_dim} to obtain the following theorem:
\begin{theorem}
The Subdivision algorithm solves the $d$-dimensional Pareto sum problem in time $\bigO(nk^{d-1} \log^{d-2}(n))$ and space $\bigO(k^{d-1} + n\log^{d-2}(n)).$
\end{theorem}

\subsection*{Pareto Sum via maximal empty orthants}
For our final algorithm, we give up the guarantee of disjoint regions. Instead of boxes, we use orthants, and allow them to overlap. In return, no dominance test is needed, and the worst-case number of explored regions is smaller.

Let an apex be a point $u \in (\R \cup \{\infty\})^d$, and the orthant with apex $u$ is $C(u) = \{x \in \R^d \mid x < u\}$. Let $K$ be the set of Pareto sum points established so far. An orthant $C(u)$ is \emph{empty} if it contains no point of $K$, and \emph{maximal empty} if in addition, there is no empty orthant $C(u')$ with $u' \geq u \neq u'$. The algorithm maintains the set $U$ of apexes of all maximal empty orthants. These orthants cover the region that is not dominated by $K$, and hence every Pareto sum point not yet discovered. In multi-objective optimization, the apexes in $U$ are known as local upper bounds and describe the search region of scalarization methods~\cite{KLV15,DK15}.

\begin{figure}[t]
\centering
\def\op{0.60}
\colorlet{mebdom}{black!80}
\colorlet{mebgrey}{black!35}
\colorlet{mebblue}{blue!50!cyan}
\colorlet{meborange}{orange}
\tikzset{
  mebpic/.style={scale=0.35,>=stealth,line join=round,line cap=round},
  pt/.style={circle,fill=black,inner sep=1.5pt},
  apex/.style={circle,draw=black,fill=white,inner sep=1.5pt},
  oldapex/.style={circle,draw=black!55,fill=white,inner sep=1.5pt},
  edge/.style={black!55},
  cut/.style={black!55,densely dashed},
  lab/.style={font=\small}}
\newcommand{\mebbox}[7]{%
  \fill[#1!20,opacity=\op] (#2,#4,#6)--(#3,#4,#6)--(#3,#5,#6)--(#2,#5,#6)--cycle;
  \fill[#1!25,opacity=\op] (#2,#4,#6)--(#3,#4,#6)--(#3,#4,#7)--(#2,#4,#7)--cycle;
  \fill[#1!30,opacity=\op] (#2,#4,#6)--(#2,#5,#6)--(#2,#5,#7)--(#2,#4,#7)--cycle;
  \fill[#1!55,opacity=\op] (#3,#4,#6)--(#3,#5,#6)--(#3,#5,#7)--(#3,#4,#7)--cycle;
  \fill[#1!35,opacity=\op] (#2,#5,#6)--(#3,#5,#6)--(#3,#5,#7)--(#2,#5,#7)--cycle;
  \fill[#1!45,opacity=\op] (#2,#4,#7)--(#3,#4,#7)--(#3,#5,#7)--(#2,#5,#7)--cycle;
}
\newcommand{\mebframe}{%
  \mebbox{mebdom}{2}{6}{3}{6}{3}{6}
  \draw[edge] (0,0,0)--(6,0,0)--(6,6,0)--(0,6,0)--cycle;
  \draw[edge] (0,0,6)--(6,0,6)--(6,6,6)--(0,6,6)--cycle;
  \draw[edge] (0,0,0)--(0,0,6) (6,0,0)--(6,0,6) (6,6,0)--(6,6,6) (0,6,0)--(0,6,6);
  \draw[edge] (2,3,6)--(6,3,6)--(6,6,6)--(2,6,6)--cycle (2,3,3)--(2,3,6) (6,3,3)--(6,3,6) (2,6,3)--(2,6,6);
  \draw[cut] (2,3,3)--(6,3,3)--(6,6,3)--(2,6,3)--cycle;
  \node[lab] at (4.6,4.9,6) {$D_2$};
  \node[pt] at (2,3,3) {};
  \node[below, yshift=-1pt, lab] at (2,3,3) {$p_{min}$};
  \node[oldapex] at (6,6,6) {};
  \node[below right, xshift=-1pt, yshift=1pt, lab] at (6,6,6) {$u$};
  \draw[->] (0,0,0)--(7.2,0,0) node[right, lab] {$x$};
  \draw[->] (0,0,0)--(0,7.2,0) node[below right, lab] {$y$};
  \draw[->] (0,0,0)--(0,0,7.2) node[above left, lab] {$z$};
}
\begin{minipage}[b]{0.32\textwidth}\centering
\begin{tikzpicture}[mebpic]
  \mebbox{mebgrey}{0}{2}{0}{6}{0}{6}
  \draw[cut] (2,0,0)--(2,6,0)--(2,6,6)--(2,0,6)--cycle;
  \mebframe
  \node[apex] at (2,6,6) {};
  \node[below left, xshift=2pt, yshift=-1pt, lab] at (2,6,6) {$u^{(1)}$};
\end{tikzpicture}\\[2pt]
{\small (a) $u^{(1)} = u[1 \mapsto (p_{min})_1]$}
\end{minipage}\hfill
\begin{minipage}[b]{0.32\textwidth}\centering
\begin{tikzpicture}[mebpic]
  \mebbox{mebblue}{0}{6}{0}{3}{0}{6}
  \draw[cut] (0,3,0)--(6,3,0)--(6,3,6)--(0,3,6)--cycle;
  \mebframe
  \node[apex] at (6,3,6) {};
  \node[right, lab] at (6,3,6) {$u^{(2)}$};
\end{tikzpicture}\\[2pt]
{\small (b) $u^{(2)} = u[2 \mapsto (p_{min})_2]$}
\end{minipage}\hfill
\begin{minipage}[b]{0.32\textwidth}\centering
\begin{tikzpicture}[mebpic]
  \mebbox{meborange}{0}{6}{0}{6}{0}{3}
  \draw[cut] (0,0,3)--(6,0,3)--(6,6,3)--(0,6,3)--cycle;
  \mebframe
  \node[apex] at (6,6,3) {};
  \node[right, lab] at (6,6,3) {$u^{(3)}$};
\end{tikzpicture}\\[2pt]
{\small (c) $u^{(3)} = u[3 \mapsto (p_{min})_3]$}
\end{minipage}
\caption{The orthant $C(u)$ of an apex $u \in \R^3$, and the newly found point $p_{min}$.
For a point $u$, an index $j$ and a value $x$, we write $u[j \mapsto x]$ for the point obtained from $u$ by replacing its $j$-th coordinate by $x$.
$C(u)$ is replaced by the orthants of the three children $u^{(j)} = u[j \mapsto (p_{min})_j]$, which together cover $C(u)$ except for the dark region $D_2 = \{q \in C(u) \mid q \geq p_{min}\}$ that is weakly dominated by $p_{min}$.
The orthant $C(u^{(1)})$ is analogous to the region $D_1$ of Figure~\ref{fig:subdivision}: as $p_{min}$ is the lexicographic minimum of $(A+B) \cap C(u)$, it contains no point of $A+B$.}
\label{fig:maxboxes}
\end{figure}
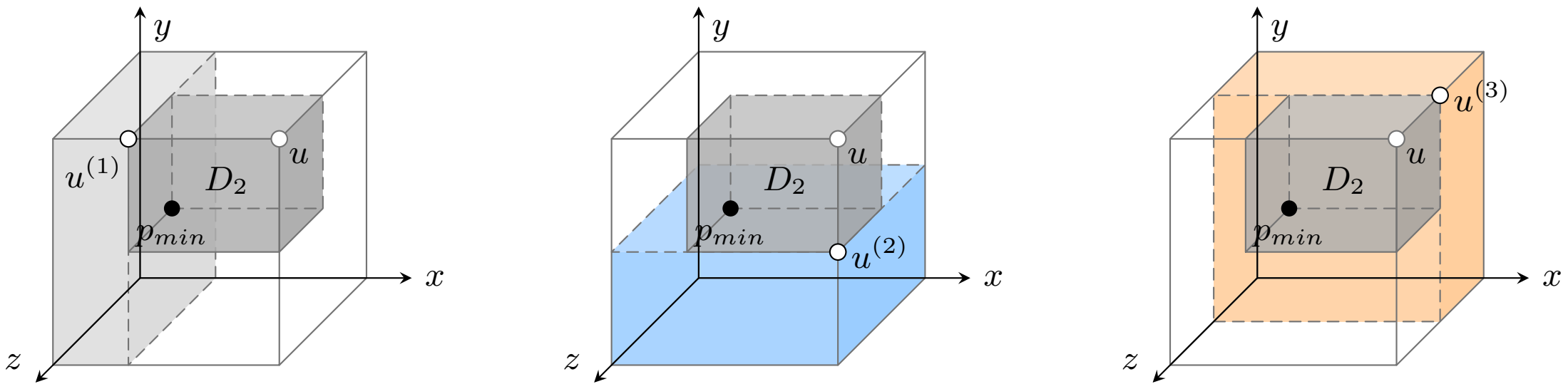

Initially $U = \{(\infty, \dots, \infty)\}$. Every apex is open when it enters $U$. The algorithm repeatedly takes an open apex $u \in U$ and queries $p_{min}$, the lexicographically smallest point of $(A+B) \cap C(u)$, with Algorithm~\ref{algo:query_d_dim_intro}. If no such point exists, $u$ is closed. Otherwise $p_{min}$ is a new Pareto sum point, requiring no dominance test, since all potential dominators of a point lie within the same orthant. We add $p_{min}$ to $K$ and update $U$. Every apex $u' \in U$ with $p_{min} < u'$ is removed, since its orthant is no longer empty. Every such removed apex $u'$ creates $d$ children, where the $j$-th child replaces the $j$-th coordinate of $u'$ by that of $p_{min}$, and we only keep the children whose orthants are maximal empty; see Figure~\ref{fig:maxboxes} for $d = 3$ with the same region and point as in Figure~\ref{fig:subdivision}.

The orthant of a closed apex contains no sum, so a closed apex is never removed in this manner. Hence each query either finds one of the $k$ output points or closes an apex.
The final set $U$ consists of the apexes of the maximal empty orthants of $PS(A,B)$. A set of $k$ points has $\bigO(k^{\lfloor d/2 \rfloor})$ maximal empty orthants~\cite{KRSV08}, and at most $2k+1$ for $d = 3$~\cite{DK15}, so there are $\bigO(k^{\lfloor d/2 \rfloor})$ queries. The apexes to remove for a new point are found by scanning $U$, which takes $\bigO(k^{\lfloor d/2 \rfloor + 1})$ time in total. The children are tested for maximality with orthogonal range trees on $K$, which takes $\bigO(k^{\lfloor d/2 \rfloor + 1} \log^{d-2} k)$ time in total. 
\begin{theorem}
For $d \geq 3$, Pareto Sum via maximal empty orthants computes $d$-dimensional Pareto sum in time
$\bigO\bigl(nk^{\lfloor d/2\rfloor} \log^{d-2} n + k^{\lfloor d/2\rfloor +1} \log^{d-2} k\bigr)$
and space $\bigO(n \log^{d-2} n + k^{\lfloor d/2\rfloor})$. In particular, for $k \in \bigO(n)$ the running time is $\tilde{\bigO}(nk^{\lfloor d/2\rfloor})$.
\end{theorem}
Our algorithm follows the generic scheme of~\cite{KLV15} from multi-objective optimization. The search region is maintained in the same way, as a set of local upper bounds, but the algorithms differ in how they find new points. The details of our running time analysis can be found in Section \ref{sec:meo}. 

\section{Sort \& Skip}\label{sec:skip}
We recall the Sort \& Compare algorithm found in
\cite{FunkeHSST24LB}, for which there is a straightforward generalization to higher dimensions $d$. 

\begin{algorithm}[H]\label{alg:sweep}
\DontPrintSemicolon
\KwIn{Pareto sets $A, B \subseteq \R^d$, sorted lexicographically; a dominance structure $F$ on $\R^{d}$}%
\KwOut{$PS(A,B)$ in lexicographic order}
$K \gets \emptyset$; $F \gets \emptyset$; $W \gets \bot$\;
$\mathcal P \gets$ lexicographic min-priority queue holding $(A_i + B_0,\ i,\ 0)$ for every $i$\;
\While{$\mathcal P \ne \emptyset$}{
  $(p, i, j) \gets \mathcal P.\mathrm{pop}()$\;
  \If{\KwNot $F.\mathrm{dominates}(p)$}{$K \gets K \cup \{p\}$; $F.\mathrm{insert}(p)$; $W \gets p$\;}
  \While{$j+1 < |B|$}{
    $q \gets A_i+B_{j+1}$\;
    \uIf{$W \le q$}{$j \gets j+1$}
    \Else{$\mathcal P .\mathrm{push}((q, i, j+1))$; \Break\;}
  }
}
\Return {$K$}\;
\caption{Sort \& Compare for dimension $d$.}
\end{algorithm}

\begin{lemma}\label{lemma:sc-correct}
Algorithm \ref{alg:sweep} is correct, i.e. it returns a set $K$ such that $K=PS(A,B)$.
\end{lemma}
\begin{proof}
    Due to the min-priority queue, points in the Minkowski sum $M$ are considered in lexicographic ascending order. Any dominator $q$ of a point $p \in M$ extracted as the current min-element from the priority queue must satisfy $q \leq_{lex} p$ and has been extracted from $\mathcal{P}$ before $p$. Either $q \in K$, or $K$ contains a dominator of $q$, which by transitivity is also a dominator of $p$. Hence, the dominance check eliminates $p$. Otherwise, if $p\in PS(A,B)$, we cannot find a dominator, and the algorithm adds it to the set $K$. 
\end{proof}

We enhance this in Algorithm \ref{alg:skip} by several improved techniques. As in the original version, the algorithm takes two lexicographically sorted Pareto sets and returns their Pareto sum. A lexicographic min-priority queue holds at most one point for each row of the Minkowski sum matrix while delivering the points in global lexicographically sorted order. Dominance checks for candidates are only performed on previously established Pareto sum points, and no pruning of identified points is required. Whenever a point is extracted from the queue, its row successor is inserted if it passes a preliminary dominance check, which includes a witness. We refer to this as \emph{lazy push} to the queue. Our improvements concern the properties of $F$, the nature of the preliminary check, and the choice of witness. 

While the advantage of processing points in a dominance-preserving order is not a new discovery \cite{kung1975finding,Bazgan2009}, our dominance structure exploits two structural properties of the sorted traversal. Since we maintain a separate list of Pareto sum points, $F$ does not store such points, but instead maintains information about potential dominators. As discussed before, for the purpose of dominance checks, we can fully omit the first coordinate. Not only does this reduce the dimension of points within $F$, it also leads to the removal of some points that, while part of the Pareto sum, are redundant as potential dominators. This \emph{pruning} step is carried out after each insertion of a new point, which may dominate some points in $F$ on coordinates $2$ through $d$. 

\begin{observation}\label{ob:sort-skip-dim}
    Let $p,q \in M \subseteq \R^d$ with $p \leq_{lex} q$. Then $p$ weakly dominates $q$ iff $(p_2,\dots,p_d)$ weakly dominates $(q_2,\dots,q_d)$.%
\end{observation}%
\begin{observation}\label{ob:sort-skip-dom}
    Let $p,q \in PS(A,B) \subseteq \R^d$ and $r \in M$ with $p \leq_{lex} q \leq_{lex} r$. Let further $(q_2,\dots,q_d)$ dominate $(p_2,\dots,p_d)$. 
    If $p$ dominates $r$, then $q$ dominates $r$ as well.
\end{observation}

With Observation \ref{ob:sort-skip-dom}, only dominance on the latter coordinates are relevant for dominance checks. As such, if two Pareto sum points are established where one dominates the other in all but the first coordinate, the other point can be discarded from the dominance structure $F$. In practice, this leads to further speed-up of dominance checks in practical running times.

Our first witness test uses row witnesses; for a point $M_{ij} = A_i+B_j$ of the Minkowski sum matrix, we check for dominance against the most recent dominator of a point in row $i$. To this end, we simply maintain a row witness and update it whenever a new dominator is found through the dominance structure. The witness test itself can then be realized in constant time. With these changes to algorithm \ref{alg:sweep}, we end up with algorithm \ref{alg:skip}.

\begin{algorithm}[h]
\DontPrintSemicolon
\KwIn{Pareto sets $A, B \subseteq \R^d$, sorted lexicographically; a dominance structure $F$ on $\R^{d-1}$}
\KwOut{$PS(A,B)$ in lexicographic order}
$K \gets \emptyset$; $F \gets \emptyset$; $w_i \gets \bot$ for $i\in[n]$\;
$\mathcal P \gets$ lexicographic min-priority queue holding $(A_i + B_0,\ i,\ 0)$ for $i\in[n]$\;
\While{$\mathcal P \ne \emptyset$}{
  $(p, i, j) \gets \mathcal P.\mathrm{pop}()$\;
  \uIf{$w_i\neq\bot$ \KwAnd $w_i \le (p_2,\dots,p_d)$}{$\Advance(i,j+1)$\;}
  \uElseIf{$F.\mathrm{dominates}((p_2,\dots,p_d))$ with dominator $w$}{$w_i \gets w$; $\Advance(i,j+1)$\;}
  \Else{$K \gets K \cup \{p\}$; $F.\mathrm{insert}((p_2,\dots,p_d))$; $\Advance(i,j+1)$\;}
}
\Return {$K$}\;
\Fn{\Advance{$i$,$j$}}{
  \While{$j < |B|$}{
    $q \gets A_i+B_j$\;
    \uIf{$w_i\neq\bot$ \KwAnd $w_i \le (q_2,\dots,q_d)$}{$j \gets j+1$\;}
    \uElseIf{$F.\mathrm{dominates}((q_2,\dots,q_d))$ with dominator $w$}{$w_i \gets w$; $j \gets j+1$\;}
    \Else{$\mathcal P.\mathrm{push}((q, i, j))$; \Return\;}
  }
}
\caption{Sort \& Skip}
\label{alg:skip}
\end{algorithm}

While the choice of witness does not change the worst case running time of the algorithm, well-chosen witnesses can nevertheless drastically affect practical running times by filtering out large numbers of dominated points with little effort. Additionally, while performing an additional full check with the dominance structure $F$ before adding new points to the priority queue is slightly more expensive than only the witness test, it drastically reduces the number of points actually inserted, reducing heap operations from $n^2$ to around $k$ in our practical tests, as well as the number of dominance checks to be performed on candidates after extracting form the queue.

\begin{lemma}\label{lemma:sort-skip-correct}
Algorithm \ref{alg:skip} is correct, i.e. it returns a set $K$ such that $K=PS(A,B)$.
\end{lemma}
\begin{proof}
    With Lemma \ref{lemma:sc-correct}, the algorithm considers all potential dominators of a point $p \in M$ before $p$ is extracted from the queue. With Observations \ref{ob:sort-skip-dim} and \ref{ob:sort-skip-dom}, $F$ contains a dominator of $p$ at the time of its extraction if and only if $p$ is not part of the Pareto sum.
    The algorithm discards exactly the points in $M \setminus PS(A,B)$, and returns a set $K=PS(A,B)$.
\end{proof}%

\textbf{Running time:} For both Sort \& Compare and Sort \& Skip, maintaining the priority queue takes $\bigO(n^2\log n)$ in the worst case, and maintaining and checking the witnesses takes constant time per point, so $\bigO(n^2)$ in total. The dominance structure $F$ is, in the worst case, queried by every point, and $k$ points are inserted in total. Using orthogonal range trees with fractional cascading, maintaining $F$ and performing dominance checks takes $\bigO(n^2 \log^{d-1}k)$ time for the Sort \& Compare and $\bigO(n^2 \log^{d-2}k)$ time for the Sort \& Skip. This yields a total running time of $\bigO(n^2 (\log n+\log^{d-1}k))$ for the Sort \& Compare, and $\bigO(n^2 (\log n+\log^{d-2}k))$ for the Sort \& Skip.

\textbf{Space Consumption:} The priority queue takes up space $\bigO(n)$, and the Pareto sum $\bigO(k)$. The witnesses require space $\bigO(1)$ for Sort \& Compare and $\bigO(n)$ for Sort \& Skip. The dominance structure requires $\bigO(k\log^{d-1}k)$ for the Sort \& Compare and $\bigO(k\log^{d-2}k)$ for the Sort \& Skip. In total, Sort \& Compare has a total space consumption of $\bigO(n+k\log^{d-1}k)$, Sort \& Skip has one of $\bigO(n+k\log^{d-2}k)$.

\section{Spatial Subdivision} \label{sec:sub_d_dim}
Let us start with the first search space approach. We make use of the query function Algorithm \ref{algo:query_d_dim_intro}, and require the following definition of boxes in $d$-dimensional space.
\begin{definition}[Box]
A box $\Q$ in $\R^d$ is the Cartesian product of intervals $ \Q := I_1 \times \dots  \times I_d$, where each $I_j$ is an open, closed, or half-open interval.
\end{definition}

We can now state Algorithm \ref{algo:d_dim_pareto_sum}. We show the correctness of Algorithm \ref{algo:d_dim_pareto_sum} in the following.

\begin{algorithm}[H]
    \caption{The subdivision algorithm.}
    \label{algo:d_dim_pareto_sum}
        \KwRequire{Sets $A,B \subset \R^d$. }
    \KwEnsure{$C=PS(A,B)$.}
    Build $T_A$ as an orthogonal range tree over the set $A$ \\
    $\Q_0 \leftarrow (-\infty, \infty) \times \dots \times (-\infty, \infty)$,    $K \leftarrow \emptyset$\\
    $p_{min} \leftarrow \text{Query}(\Q_0, T_A,B)$\\
    Define $\mathcal{P}$ as lexicographic min-priority queue\\
    $\mathcal{P}\text{.push}((p_{min}, \Q_0))$\\
    \While{$\mathcal{P} \neq \emptyset$}{
        $(p_{min}, \Q) \leftarrow \mathcal{P}\text{.pop()}$ \\
        Let $\Q = I_1 \times I_2 \times  \dots  \times I_d$\\
        Let $p^*$ be a weak dominator of $p_{min}$ (i.e., $p^* \leq p_{min}$) in $K$\\
        \If{no such $p^*$ exists}{
            $K \leftarrow K \cup \{p_{min}\}$\\
            $p^* \leftarrow p_{min}$\\
        }
        \For{$ i \in [d-1]$}{
            $\Q_i \leftarrow \bigtimes_{j = 1}^{i} I_j \cap [p^*_j,\infty) \quad  \times I_{i+1} \cap (-\infty,p^*_{i+1}) \times \quad \bigtimes_{j=i+2}^{d} I_j$\\
            \If{$\Q_i$ is non-empty}{
                $p_{new}^i \leftarrow \text{Query}(\Q_i, T_A, B)$\\
                \If{$p_{new}^i \neq (\infty, \infty, \dots,  \infty)$}{
                    $\mathcal{P}\text{.push}( (p_{new}^i, \Q_i))$\\
                }
            }
        }
    }
    $C \gets K$\\
    \Return{$C$}
\end{algorithm}
\begin{lemma}\label{lemma:subdivision-d-correct}
Algorithm \ref{algo:d_dim_pareto_sum} is correct, i.e. it returns a set $C$ such that $C=PS(A,B)$.
\end{lemma}
\begin{proof}
 For $PS(A,B) \subseteq C$, we show the invariant that \[PS(A,B) \setminus K \subseteq \bigcup_{(p,\Q) \in \mathcal{P}} \Q.\] 
This clearly holds in the beginning. 
Let $\Q$ be the currently popped box.
Let $q \in PS(A,B) \setminus K$.
If  $ q \not \in \Q$ the invariant still holds as we do not change points outside of $\Q$. Assume now that $q \in \Q$.
It remains to show that if $q \in PS(A,B)$ then \[q \in \bigcup_{i=1}^{d-1} \Q_i.\]
For this assume that $q \not \in \Q_i$ for all $i \in [d-1].$ 
If $q \not \in \Q_1$ then either $q_{1} < p^*_{1}$ contradicting the lexicographical minimality or $q_{1} \geq p^*_{1}$ and $ q_{2} \geq p^*_{2}$.
If $q \not \in \Q_2$, then $q_{3} \geq p^*_{3}$ and inductively it holds for all $i \leq d$ that 
$q_{i} \geq p^*_{i}$ and thus $q$ is weakly dominated by $p^* \in K$ and can be discarded.

Let us focus on the other inclusion $C\subseteq PS(A,B)$. Let $p_{min}$ be added to $K$.  The invariant tells us that every point of $PS(A,B)$ either lies in $K$ or in a box of the queue. A point of $K$ does not dominate $p_{min}$ by the test of the algorithm. A point in a box of the queue cannot dominate $p_{min}$ either because this contradicts the choice of our box.

The algorithm terminates as the boxes created from a box $\Q$ are pairwise disjoint subsets of $\Q$, so the boxes in the queue are pairwise disjoint at any time. None of the created boxes contains $p_{min}$, since each of them requires some coordinate to be smaller than that of $p^* \leq p_{min}$. Hence the number of points of $A+B$ that lie in a box of the queue decreases in every iteration, and the algorithm terminates after at most $|A+B| \leq n^2$ iterations. In the end we have $PS(A,B) \subseteq K$ as the queue is empty.
\end{proof}
\begin{lemma}\label{lemma:boxes-d}
The total number of boxes created throughout Algorithm \ref{algo:d_dim_pareto_sum} is bounded by $\bigO(\min(n^2, k^{d-1})).$
\end{lemma}
\begin{proof} 
Consider the recursion tree of Algorithm~\ref{algo:d_dim_pareto_sum}. Every pushed box
$\Q$ is a node, labeled with its point $p_{\min}(\Q)$, and its children
are the boxes pushed when $\Q$ is popped. For each coordinate $j \in \{2,\dots,d\}$,
the at most $k$ values $\{p_j \mid  p \in PS(A,B)\}$ split $\R$ into at most $k+1$
intervals, closed below and open above. This yields a grid $\Gamma$ on $\R^{d-1}$
with at most $(k+1)^{d-1}$ cells. We claim that for any two distinct nodes
$\Q \neq \Q'$, the projections of $p_{\min}(\Q)$ and
$p_{\min}(\Q')$ onto the coordinates $2,\dots,d$ lie in different cells of $\Gamma$.

Let $\mathcal{R}$ be the lowest common ancestor of $\Q$ and $\Q'$, and let
$p^*$ be the point along which $\mathcal{R}$ is subdivided. By
Lemma~\ref{lemma:subdivision-d-correct}, $p^* \in C \subseteq PS(A,B)$.
\begin{itemize}
  \item If one node is an ancestor of the other, say $\mathcal{R} = \Q$, then
  $\Q' \subseteq \Q_i$ for some $i$, hence
  $p_{\min}(\Q')_{i+1} < p^*_{i+1} \le p_{\min}(\Q)_{i+1}$,
  where the last inequality holds since $p^*$ weakly dominates $p_{\min}(\Q)$.
  \item Otherwise $\Q \subseteq \mathcal{R}_i$ and $\Q' \subseteq \mathcal{R}_j$
  for some $i < j$. By construction, every point in $\mathcal{R}_i$ has $(i+1)$-th
  coordinate smaller than $p^*_{i+1}$, and every point in $\mathcal{R}_j$ has $(i+1)$-th
  coordinate at least $p^*_{i+1}$, since $i+1 \le j$.
\end{itemize}
In both cases the two points are separated by the grid value $p^*_{i+1}$ in coordinate
$i+1 \ge 2$, so they lie in different cells of $\Gamma$. In particular, the labels are
pairwise distinct points of $A+B$. Hence the number of pushed boxes is at most
$\min\bigl(|A+B|, (k+1)^{d-1}\bigr) \le \min\bigl(n^2, 2^{d-1}k^{d-1}\bigr)$.
Since each popped box creates at most $d-1$ boxes, the total number of boxes created is
$\bigO(\min(n^2, k^{d-1}))$ for constant $d$.
\end{proof}

\textbf{Running time:} 
By Lemma~\ref{lemma:boxes-d}, $\bigO(\min(n^2, k^{d-1}))$ boxes are created, and for each of them we call Query once, which takes $\bigO(n \log^{d-2} n)$ time. We keep the points of $K$ in an orthogonal range tree that supports dominator queries and insertions in time $\bigO(\log^{d-2} k)$. This results in a total running time of $\bigO(n \min(n^2, k^{d-1}) \log^{d-2} n)$.

\textbf{Space consumption:} Maintaining an orthogonal range tree for the points in $A$ requires $\bigO(n \log^{d-2} n)$ space, the total number of boxes in worst-case can require $\bigO(k^{d-1})$ space. Furthermore, the orthogonal range tree needed for the points in $C$ requires only $\bigO(k \log^{d-2} k)$. This leads to a total space consumption of $\bigO(n \log^{d-2}n + k^{d-1})$. Conclusively, we can state:
\begin{theorem}
The $d$-dimensional output-sensitive Pareto sum problem can be solved in time \[\bigO(n \min(n^2, k^{d-1}) \log^{d-2} n) \text{ and space } \bigO(k^{d-1} + n\log^{d-2}(n)).\]
\end{theorem}

\section{Pareto Sum via Maximal Empty Orthants}\label{sec:meo}
In this section, we present the Pareto Sum via maximal empty orthants algorithm. We reuse the Query Algorithm \ref{algo:query_d_dim_intro}, to find a lexicographically minimal point in $(A+B) \cap Q$ for a region $Q$. As stated before maintaining the search region idea follows from \cite{KLV15}, we deviate a bit from their presentation, and prove our own runtime and correctness results. 
\begin{definition}[Apex]
An apex is a point $u \in (\R \cup \{\infty\})^d.$
\end{definition}

\begin{definition}[Cells]
The open orthant of an apex $u$, is denoted by $C(u):= \{ x \in \R^d \mid x < u\}$. We call $C(u)$ the cell of apex $u$.
\end{definition}
\begin{definition}[Local upper bounds \cite{KLV15}]
Let $K$ be a set of points. We call an apex $u$ a local upper bound of $K$ if
\begin{enumerate}
\renewcommand{\labelenumi}{\arabic{enumi})}
\item there is no $k \in K$ with $k<u$, 
\item for all coordinates $i$ with $u_i <\infty$ there exists $k \in K$ such that $u_i=k_i$ and $k_j<u_j$ for all $j \neq i$ (we call such a $k \in K$ a defining point of $u$ for coordinate $i$).
\end{enumerate}
We write $U(K)$ as the set of local upper bounds of $K$.
\end{definition}
Condition~1) says that the cell $C(u)$ contains no point of $K$, whereas 
Condition~2) says that the cells of the local upper bounds are maximal, they cannot be enlarged, i.e., raising $u_i$ would put a point of $K$ (the defining point) inside the cell $C(u)$.
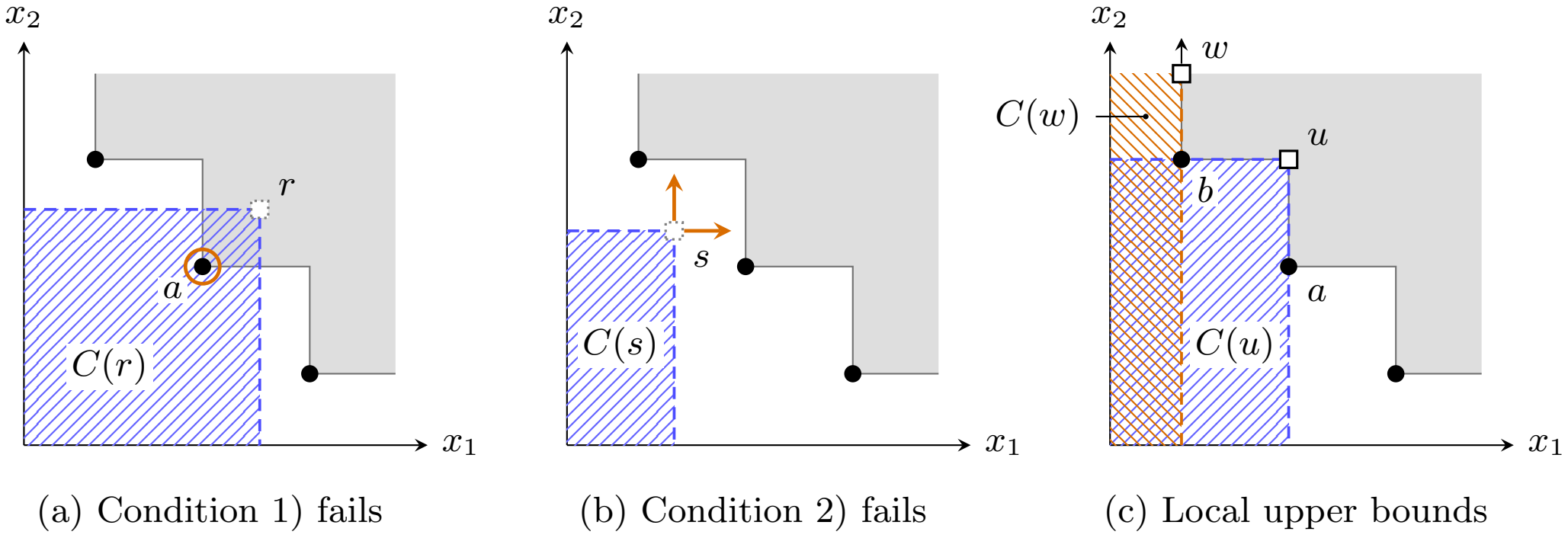
\begin{figure}[!htb]
\centering
\begin{tikzpicture}[scale=0.62,>=stealth,
  pt/.style={circle,fill=black,inner sep=1.5pt},
  lub/.style={rectangle,draw=black,fill=white,inner sep=2.1pt,line width=0.6pt},
  apex/.style={rectangle,draw=black!50,fill=white,inner sep=2.1pt,
               line width=0.6pt,densely dotted},
  cellA/.style={pattern=north east lines,pattern color=blue!60},
  cellB/.style={pattern=north west lines,pattern color=orange!85!black},
  bdA/.style={blue!70,densely dashed,line width=0.7pt},
  bdB/.style={orange!85!black,densely dashed,line width=0.7pt},
  lab/.style={fill=white,inner sep=1.2pt,font=\small}]
\def\T{5.2}
\newcommand{\lubframe}{%
  \fill[black!13] (1,\T)--(1,4)--(2.5,4)--(2.5,2.5)--(4,2.5)--(4,1)--(\T,1)
                  --(\T,\T)--cycle;
  \draw[black!55] (1,\T)--(1,4)--(2.5,4)--(2.5,2.5)--(4,2.5)--(4,1)--(\T,1);
  \draw[->] (0,0)--(\T+0.45,0) node[right]{\small$x_1$};
  \draw[->] (0,0)--(0,\T+0.45) node[above]{\small$x_2$};
}
\newcommand{\lubpoints}{%
  \node[pt] at (1,4) {}; \node[pt] at (2.5,2.5) {}; \node[pt] at (4,1) {};
}
\begin{scope}
  \lubframe
  \fill[cellA] (0,0) rectangle (3.3,3.3);
  \draw[bdA] (0,3.3)--(3.3,3.3)--(3.3,0);
  \lubpoints
  \draw[orange!85!black,line width=0.9pt] (2.5,2.5) circle (0.24);
  \node[apex] at (3.3,3.3) {};
  \node[font=\small,anchor=south west] at (3.36,3.3) {$r$};
  \node[lab,anchor=north east] at (2.3,2.36) {$a$};
  \node[lab] at (1.2,1.1) {$C(r)$};
  \node[font=\small] at (2.6,-0.95) {(a) Condition~1) fails};
\end{scope}
\begin{scope}[shift={(7.6,0)}]
  \lubframe
  \fill[cellA] (0,0) rectangle (1.5,3);
  \draw[bdA] (0,3)--(1.5,3)--(1.5,0);
  \lubpoints
  \draw[->,orange!85!black,line width=0.9pt] (1.64,3)--(2.3,3);
  \draw[->,orange!85!black,line width=0.9pt] (1.5,3.14)--(1.5,3.8);
  \node[apex] at (1.5,3) {};
  \node[font=\small,anchor=north west] at (1.56,2.92) {$s$};
  \node[lab] at (0.75,1.4) {$C(s)$};
  \node[font=\small] at (2.6,-0.95) {(b) Condition~2) fails};
\end{scope}
\begin{scope}[shift={(15.2,0)}]
  \lubframe
  \fill[cellA] (0,0) rectangle (2.5,4);
  \fill[cellB] (0,0) rectangle (1,\T);
  \draw[bdA] (0,4)--(2.5,4)--(2.5,0);
  \draw[bdB] (1,0)--(1,\T);
  \lubpoints
  \node[lub] at (2.5,4) {};
  \node[lub] at (1,\T) {};
  \draw[->,thin] (1,\T+0.14)--(1,\T+0.5);
  \node[font=\small,anchor=south west] at (2.56,4.0) {$u$};
  \node[font=\small,anchor=south west] at (1.08,\T+0.02) {$w$};
  \node[font=\small,anchor=north west] at (2.56,2.44) {$a$};
  \node[lab,anchor=north west] at (1.14,3.84) {$b$};
  \node[lab] at (1.75,1.4) {$C(u)$};
  \node[font=\small,anchor=east] at (-0.2,4.6) {$C(w)$};
  \draw[thin] (-0.2,4.6)--(0.5,4.6);
  \fill (0.5,4.6) circle (1.1pt);
  \node[font=\small] at (2.6,-0.95) {(c) Local upper bounds};
\end{scope}
\end{tikzpicture}
\caption{Apexes and cells for a set $K$ of three points; the grey region is weakly dominated by $K$. (a) $C(r)$ contains the point $a$, so $r$ violates Condition~1). (b) $C(s)$ is empty but can be enlarged, so $s$ violates Condition~2). (c) The local upper bounds $u$ and $w = (b_1,\infty)$. The defining points of $u$ are $a$ for coordinate~$1$ and $b$ for coordinate~$2$.}
\label{fig:defs}
\end{figure}

\begin{figure}[!htb]
\centering
\begin{tikzpicture}[scale=0.8,>=stealth,
  pt/.style={circle,fill=black,inner sep=1.5pt},
  lub/.style={rectangle,draw=black,fill=white,inner sep=2.1pt,line width=0.6pt},
  apex/.style={rectangle,draw=black!50,fill=white,inner sep=2.1pt,
               line width=0.6pt,densely dotted},
  lab/.style={fill=white,inner sep=1.2pt,font=\small}]
\def\T{5.2}
  \fill[black!13] (1,\T)--(1,4)--(2.5,4)--(2.5,2.5)--(4,2.5)--(4,1)--(\T,1)
                  --(\T,\T)--cycle;
  \fill[pattern=north east lines,pattern color=blue!60] (0,0) rectangle (1.5,3);
  \draw[black!55] (1,\T)--(1,4)--(2.5,4)--(2.5,2.5)--(4,2.5)--(4,1)--(\T,1);
  \draw[blue!70,densely dashed,line width=0.7pt] (0,4)--(2.5,4)--(2.5,0);
  \draw[->] (0,0)--(\T+0.45,0) node[right]{\small$x_1$};
  \draw[->] (0,0)--(0,\T+0.45) node[above]{\small$x_2$};
  \draw[->,orange!85!black,line width=0.9pt] (1.64,3)--(2.36,3);
  \draw[->,orange!85!black,line width=0.9pt] (2.5,3.14)--(2.5,3.86);
  \node[pt] at (1,4) {}; \node[pt] at (2.5,2.5) {}; \node[pt] at (4,1) {};
  \node[apex] at (1.5,3) {}; \node[apex] at (2.5,3) {}; \node[lub] at (2.5,4) {};
  \node[font=\small,anchor=south east] at (1.46,3.06) {$s$};
  \node[font=\small,anchor=north] at (2.0,2.9) {$\rho_1$};
  \node[font=\small,anchor=west] at (2.6,3.5) {$\rho_2$};
  \node[font=\small,anchor=south west] at (2.56,4.0) {$\varphi(s)$};
  \node[font=\small,anchor=north west] at (2.56,2.44) {$a$};
  \node[font=\small,anchor=south east] at (0.94,4.06) {$b$};
  \node[lab] at (0.75,1.4) {$C(s)$};
\end{tikzpicture}
\caption{The operation $\rho_i$ for the set $K$ of Figure~\ref{fig:defs}. Starting from an apex $s$ that satisfies Condition~1), $\rho_1$ moves the right side of the cell outwards until it meets the point $a$, and then $\rho_2$ moves the upper side until it meets $b$. The result $\varphi(s)=\rho_2(\rho_1(s))$ is a local upper bound (dashed cell) with defining points $a$ and $b$.}
\label{fig:rho}
\end{figure}
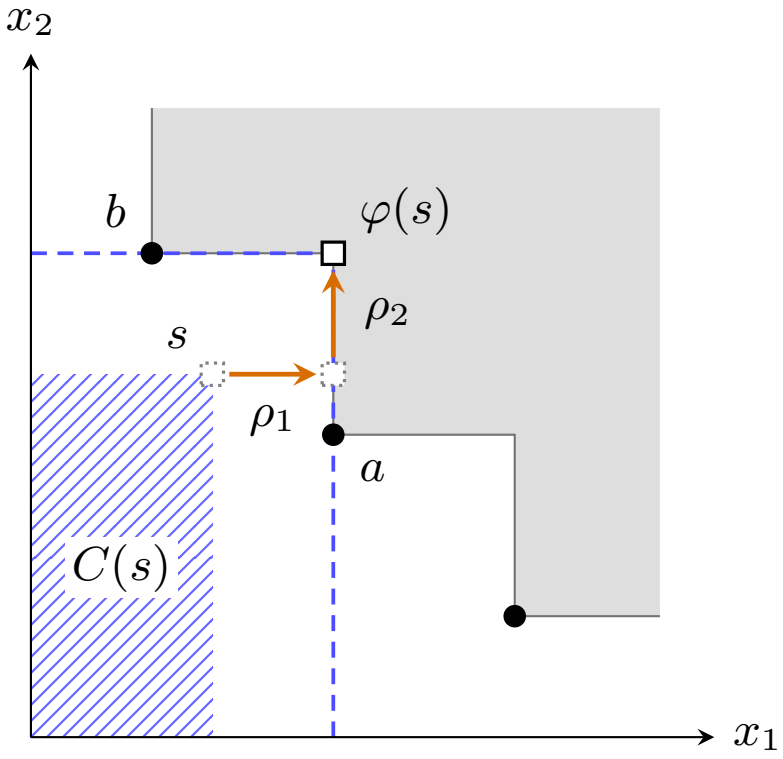

Notice that by raising the coordinates as much as Condition~1) permits, allows us to achieve Condition~2). We can define such a raising formally for a point $u$  and a fixed coordinate $i$ by the function $\rho_i$ with its coordinates defined as follows:
\begin{align*}
(\rho_i(u))_j=
\begin{cases}
\min\{ k_i \mid k_{\ell} <u_{\ell} \text{ for } \ell\neq i  \}, \quad \text{}\min \emptyset = \infty &\text{$j=i$},\\
\ u_{j} \quad & \text{else. }
\end{cases}
\end{align*}
Applying this operation once for each coordinate yields an apex whose cell is maximal empty, i.e.,  a local upper bound; see Figure~\ref{fig:rho}. We write
\begin{align*}
\varphi(u):= \rho_{d}(\dots \rho_2 (\rho_1(u))\dots ).
\end{align*}
\begin{lemma}\label{lem:raise}
Let $u$ be an apex that satisfies Condition~1). Then every $\rho_i(u)$ satisfies Condition~1) and $\rho_i(u) \geq u$. Moreover, $\varphi(u) \in U(K)$ and $\varphi(u) \geq u$.
\end{lemma}
\begin{proof}
Let $S = \{p \in K \mid p_\ell < u_\ell \text{ for all } \ell \neq i\}$, so that $(\rho_i(u))_i = \min_{p \in S} p_i$. As no $p \in K$ has $p < u$, every $p \in S$ has $p_i \geq u_i$, hence $\rho_i(u) \geq u$. A point $p \in K$ with $p < \rho_i(u)$ would lie in $S$ and have $p_i < \min_{q \in S} q_i$, a contradiction, so $\rho_i(u)$ satisfies Condition~1). If $(\rho_i(u))_i < \infty$, then a point of $S$ attaining the minimum is a defining point of $\rho_i(u)$ for coordinate $i$, and it remains one when other coordinates are raised afterwards. Hence $\varphi(u)$ satisfies both conditions, and $\varphi(u) \geq u$.
\end{proof}

\begin{lemma}[Search Space \cite{KLV15}]\label{lem:SearchSpace}
Let $K$ be a finite set of points. The cells of the local upper bounds $U(K)$ cover exactly the points that are not weakly dominated by $K$, i.e.,
\begin{align*}
\bigcup_{u \in U(K)} C(u) = \{ x \in \R^d \mid \not \exists p \in K: p \leq x\}. 
\end{align*}
\end{lemma}
\begin{proof}
For the first direction, let $x \in C(u)$ for some $u \in U(K)$, then $x<u$. Assume there exists $p \in K$ with $p \leq x$, then $p \leq x<u$ and thus $p<u$, contradicting Condition~1).
We continue with the other direction. Let $x\in \R^d$ s.t. $\not \exists p \in K: p \leq x$. Every $p \in K$ has $x_i < p_i$ for some coordinate $i$. Choose $\epsilon > 0$ such that $x_i + \epsilon \leq p_i$ for all $p \in K$ and all coordinates $i$ with $x_i < p_i$. Then the apex $s := x + (\epsilon, \dots, \epsilon)$ satisfies Condition~1), and by Lemma~\ref{lem:raise}, $\varphi(s)$ is a local upper bound with $x < s \leq \varphi(s)$, so $x \in C(\varphi(s))$.
\end{proof}

\begin{lemma}[Update \cite{KLV15,DachertKLV17}]\label{lem:update}
Let $K$ be a finite set of points, let $p \in \R^d$, and let $U_p := \{u \in U(K) \mid p < u\}$ be the set of local upper bounds whose cells contain $p$. For $u \in U_p$ and $j \in [d]$, let $u^{(j)} := u[j \mapsto p_j]$ be the apex obtained from $u$ by replacing its $j$-th coordinate with $p_j$. Then
\begin{align*}
U(K \cup \{p\}) = \bigl(U(K) \setminus U_p\bigr) \cup \bigl\{ u^{(j)} \bigm| &u \in U_p,\ j \in [d],\\
&u^{(j)} \text{ satisfies Condition~2) for } K \cup \{p\} \bigr\}.
\end{align*}
Moreover, $u^{(j)}$ satisfies Condition~2) for $K \cup \{p\}$ if and only if for every coordinate $i \neq j$ with $u_i < \infty$ there is a defining point $z$ of $u$ for coordinate $i$ with $z_j < p_j$.
\end{lemma}
\begin{proof}
An apex $u \in U(K) \setminus U_p$ satisfies both conditions for $K \cup \{p\}$, as $p \notin C(u)$ and its defining points remain. Let $u \in U_p$ and $j \in [d]$. As $p_j < u_j$, we have $C(u^{(j)}) \subseteq C(u)$, so $C(u^{(j)})$ contains no point of $K$, and it does not contain $p$ since $u^{(j)}_j = p_j$. Hence $u^{(j)}$ satisfies Condition~1) for $K \cup \{p\}$, and it lies in $U(K \cup \{p\})$ if and only if it satisfies Condition~2). This shows ``$\supseteq$''.

For ``$\subseteq$'', let $v \in U(K \cup \{p\})$. Then $p \not< v$, so if $v \in U(K)$, then $v \in U(K) \setminus U_p$. Otherwise there is a coordinate $j$ with $v_j < \infty$ for which no point of $K$ is a defining point of $v$. Hence $p$ is one, that is, $p_j = v_j$ and $p_\ell < v_\ell$ for all $\ell \neq j$. Let $u := \rho_j(v)$, where $\rho_j$ is taken with respect to $K$. By Lemma~\ref{lem:raise}, $u$ satisfies Condition~1) for $K$. We have $u_j > v_j$, as otherwise a point of $K$ would be a defining point of $v$ for coordinate $j$, and if $u_j < \infty$, a point attaining the minimum in the definition of $\rho_j$ is a defining point of $u$ for coordinate $j$. For every coordinate $i \neq j$ with $v_i < \infty$, a defining point of $v$ for coordinate $i$ is different from $p$, as $p_i < v_i$, so it lies in $K$ and is also a defining point of $u$. Thus $u \in U(K)$, $p < u$ and $v = u^{(j)}$.

For the second statement, $p$ is a defining point of $u^{(j)}$ for coordinate $j$. For a coordinate $i \neq j$ with $u_i < \infty$, the point $p$ is not a defining point, as $p_i < u_i$. A point $z \in K$ is one if and only if $z_i = u_i$, $z_\ell < u_\ell$ for all $\ell \notin \{i,j\}$ and $z_j < p_j$, that is, if and only if $z$ is a defining point of $u$ for coordinate $i$ with $z_j < p_j$.
\end{proof}
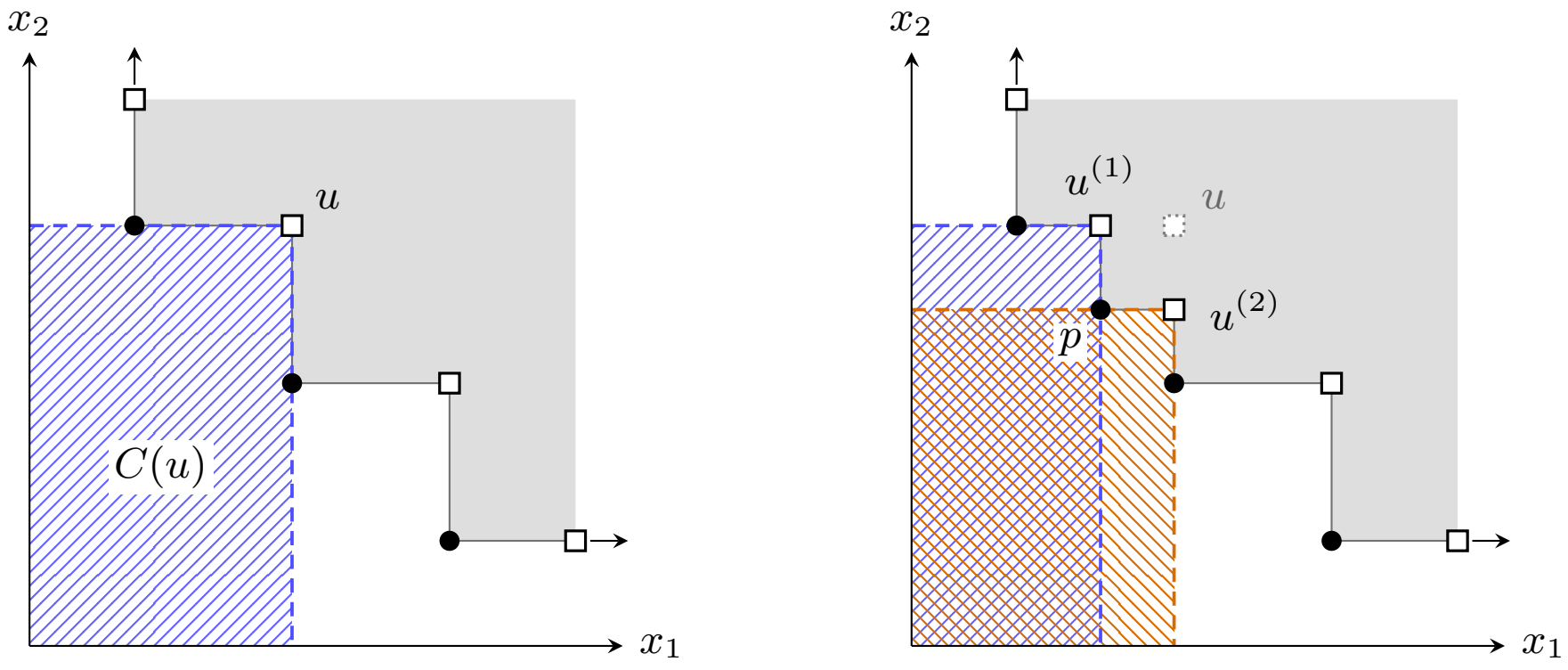
\begin{figure}[!htb]
\centering
\begin{tikzpicture}[scale=0.78,>=stealth,
  pt/.style={circle,fill=black,inner sep=1.5pt},
  lub/.style={rectangle,draw=black,fill=white,inner sep=2.1pt,line width=0.6pt},
  gone/.style={rectangle,draw=black!50,fill=white,inner sep=2.1pt,
               line width=0.6pt,densely dotted},
  lab/.style={fill=white,inner sep=1.2pt,font=\small}]
\def\T{5.2}
\begin{scope}
  \fill[black!13] (1,\T)--(1,4)--(2.5,4)--(2.5,2.5)--(4,2.5)--(4,1)--(\T,1)
                  --(\T,\T)--cycle;
  \fill[pattern=north east lines,pattern color=blue!60] (0,0) rectangle (2.5,4);
  \draw[black!55] (1,\T)--(1,4)--(2.5,4)--(2.5,2.5)--(4,2.5)--(4,1)--(\T,1);
  \draw[blue!70,densely dashed,line width=0.7pt] (0,4)--(2.5,4)--(2.5,0);
  \draw[->] (0,0)--(\T+0.45,0) node[right]{\small$x_1$};
  \draw[->] (0,0)--(0,\T+0.45) node[above]{\small$x_2$};
  \node[pt] at (1,4) {}; \node[pt] at (2.5,2.5) {}; \node[pt] at (4,1) {};
  \node[lub] at (2.5,4) {}; \node[lub] at (4,2.5) {};
  \node[lub] at (1,\T) {};  \node[lub] at (\T,1) {};
  \draw[->,thin] (1,\T+0.14)--(1,\T+0.5);
  \draw[->,thin] (\T+0.14,1)--(\T+0.5,1);
  \node[font=\small,anchor=south west] at (2.56,4.0) {$u$};
  \node[lab] at (1.25,1.7) {$C(u)$};
  \node[font=\small] at (2.6,-0.9) {(a) $K$ and $U(K)$};
\end{scope}
\begin{scope}[xshift=8.4cm]
  \fill[black!13] (1,\T)--(1,4)--(1.8,4)--(1.8,3.2)--(2.5,3.2)--(2.5,2.5)
                  --(4,2.5)--(4,1)--(\T,1)--(\T,\T)--cycle;
  \fill[pattern=north east lines,pattern color=blue!60] (0,0) rectangle (1.8,4);
  \fill[pattern=north west lines,pattern color=orange!85!black] (0,0) rectangle (2.5,3.2);
  \draw[black!55] (1,\T)--(1,4)--(1.8,4)--(1.8,3.2)--(2.5,3.2)--(2.5,2.5)
                  --(4,2.5)--(4,1)--(\T,1);
  \draw[blue!70,densely dashed,line width=0.7pt] (0,4)--(1.8,4)--(1.8,0);
  \draw[orange!85!black,densely dashed,line width=0.7pt] (0,3.2)--(2.5,3.2)--(2.5,0);
  \draw[->] (0,0)--(\T+0.45,0) node[right]{\small$x_1$};
  \draw[->] (0,0)--(0,\T+0.45) node[above]{\small$x_2$};
  \node[pt] at (1,4) {}; \node[pt] at (2.5,2.5) {}; \node[pt] at (4,1) {};
  \node[pt] at (1.8,3.2) {};
  \node[gone] at (2.5,4) {};
  \node[lub] at (1.8,4) {}; \node[lub] at (2.5,3.2) {};
  \node[lub] at (4,2.5) {};
  \node[lub] at (1,\T) {};  \node[lub] at (\T,1) {};
  \draw[->,thin] (1,\T+0.14)--(1,\T+0.5);
  \draw[->,thin] (\T+0.14,1)--(\T+0.5,1);
  \node[font=\small,anchor=south west,black!60] at (2.6,4.0) {$u$};
  \node[font=\small,anchor=south] at (1.8,4.14) {$u^{(1)}$};
  \node[font=\small,anchor=west] at (2.68,3.2) {$u^{(2)}$};
  \node[lab,anchor=north east] at (1.68,3.08) {$p$};
  \node[font=\small] at (2.6,-0.9) {(b) $K \cup \{p\}$ and $U(K \cup \{p\})$};
\end{scope}
\end{tikzpicture}
\caption{The update step of Lemma~\ref{lem:update} in two dimensions. (a) A set $K$ of three points and
its four local upper bounds (squares); two of them have an infinite coordinate, indicated by an arrow.
The cell of the local upper bound $u$ is hatched. (b) A new point $p \in C(u)$ is inserted. The apex $u$
is removed and replaced by its children $u^{(1)} = u[1 \mapsto p_1]$ and $u^{(2)} = u[2 \mapsto p_2]$,
whose cells are hatched. The other local upper bounds do not change, as their cells do not contain $p$.}
\label{fig:lub}
\end{figure}

\begin{algorithm}[H]
\DontPrintSemicolon
\KwIn{Pareto sets $A,B\subset\R^d$}
\KwOut{$K=PS(A,B)$}
Let $T_A$ be an orthogonal range tree on the set $A$ \;
$K\gets\emptyset$;\quad $U\gets\{(\infty,\dots,\infty)\}$, and this cell is open\;
\While{there exists an open cell $u\in U$}{
  $p\gets \text{Query}(C(u), T_A, B)$\;
  \uIf{$p=(\infty, \dots, \infty)$}{
    close $u$\tcp*[r]{$C(u)$ contains no sum}
  }
  \Else{
    report $p$;\quad $K\gets K\cup\{p\}$\;
    \ForEach{$v\in U$ with $p<v$}{
      remove $v$ from $U$\;
      insert the children $v^{(j)}$, $j \in [d]$, that pass the test of
      Lemma~\ref{lem:update}, as open cells\;
    }
    close the child $u^{(1)}$ of the queried cell, if it was
    inserted\tcp*[r]{free}
  }
}
\Return{$K$}
\caption{Pareto Sum via maximal empty orthants}\label{alg:cells}
\end{algorithm}
 \subsubsection*{Correctness:}
 \begin{lemma}
The algorithm is correct, i.e., it returns a set $K$ with $K=PS(A,B)$.
 \end{lemma}
 \begin{proof}
 We show the invariant that 
 \[ PS(A,B) \setminus K   \subseteq \bigcup_{u \in U}C(u). \] 
 This clearly holds at the beginning of the algorithm.
 In each step, Query returns the lexicographically minimal point $p$ in $C(u)$. If $p \neq ( \infty, \dots, \infty)$, this has to be a part of the Pareto sum, as by Lemma \ref{lem:SearchSpace} it is in the search space and it is lexicographically minimal in the given cell. As the cells are orthants, any potential dominator needs to lie in $C(u)$.
 By the update Lemma \ref{lem:update}, the cells which include the point $p$ are updated, assuring $U=U(K)$ after every iteration. This ensures the invariant in the next iteration.
 The child $u^{(1)}$ can be closed, as $p$ is lexicographically minimal, so $C(u^{(1)})$ contains no point of $A+B$.

 We continue with $K \subseteq PS(A,B)$. As argued before, every point added to $K$ lies in $PS(A,B)$.

 The algorithm terminates, as each found point is new ($C(u)$ contains no point of $K$), so there are at most $|A+B|$ finds.
 Between two finds, $U$ does not change, and each iteration closes one of its finitely many open cells.
 
 Closed cells contain no point of $A+B$, and every cell is closed in the end, so the invariant leaves nothing in $PS(A,B) \setminus K$. 
 \end{proof}

\subsubsection*{Running time:}
Let $H=|U(PS(A,B))|$ be the size of the final family of local upper bounds. Algorithm~\ref{alg:cells} performs $\bigO(k + H)$ many queries.
It remains to bound the number $H$. A set of $k$ points in general position has $\bigO(k^{\lfloor d/2 \rfloor})$ local upper bounds \cite{KRSV08, KLV15}, and most importantly at most $2k+1$ for dimension $d=3$ \cite{DK15}. The next lemma extends the bound for sets in general position to all Pareto sets in $\R^d$. We will make use of it in the running time analysis. Its proof formalizes a remark of Kaplan, Rubin, Sharir and Verbin \cite{KRSV08}, who mention that the general position assumption can be avoided by a symbolic perturbation.

\begin{lemma}\label{lem:bound}
For every Pareto set $N \subseteq \R^d$ of $k$ points there is a Pareto set $N'$ of
$k$ points in general position (no two points share a coordinate value) with
$|U(N)| \leq |U(N')|$.
\end{lemma}
\begin{proof}
Let $\gamma > 0$ be the smallest positive difference between two
values that points of $N$ take in the same coordinate, i.e.,
\[
  \gamma := \min\{\, |x_i - y_i| \mid  i \in [d],\ x, y \in N,\ x_i \neq y_i \,\},
\]
and let $\epsilon := \gamma/(k+1)$. Number the points of $N$ as $q^{1}, \dots, q^{k}$ and define
$N' := \{\, q^{j} + j\epsilon(1,\dots,1) \mid j \in [k] \,\}$.
Every point is shifted by less than $\gamma$ in every coordinate, and no two points are
shifted by the same amount. So values that were equal in $N$ become distinct in $N'$, and
values that were distinct in $N$ keep their order in $N'$. In particular, $N'$ is again a
Pareto set of $k$ points, and it is in general position.

Let $u \in U(N)$. If a point $q^{j} + j\epsilon(1,\dots,1)$ of $N'$ were below $u$, then
$q^{j} < q^{j} + j\epsilon(1,\dots,1) < u$, contradicting Condition~1) for $N$. Thus $u$ satisfies Condition~1)
for $N'$, and we can enlarge its cell to a maximal one by setting
\begin{align*}
  \varphi(u) := \rho^{N'}_{d}\bigl(\cdots \rho^{N'}_{2}(\rho^{N'}_{1}(u)) \cdots\bigr).
\end{align*}
By Lemma \ref{lem:raise}, applied to $N'$, we have $\varphi(u) \in U(N')$ and
$u \leq \varphi(u)$.

\begin{claim}
For every $u \in U(N)$,
\begin{align*}
  u_i \leq \varphi(u)_i < u_i + \gamma
  \quad \text{for every coordinate $i$ with $u_i < \infty$.}
\end{align*}
\end{claim}
\begin{proof}
The first inequality follows from $u \leq \varphi(u)$. For the second, let $q^{s}$ be a
defining point of $u$ for coordinate $i$, so that $q^{s}_i = u_i$ and
$q^{s}_{\ell} < u_{\ell}$ for every $\ell \neq i$. Let
$\tilde q := q^{s} + s\epsilon(1,\dots,1) \in N'$.

Let $\ell \neq i$. We show $\tilde q_{\ell} < u_{\ell}$. This is clear if
$u_{\ell} = \infty$. If $u_{\ell} < \infty$, then $u_{\ell}$ is a value that a point of $N$
takes in coordinate $\ell$, by Condition~2), and so is $q^{s}_{\ell}$. As the two values are
different, $u_{\ell} - q^{s}_{\ell} \geq \gamma$ by the definition of $\gamma$, while
$s\epsilon \leq k\epsilon < \gamma$. Hence
$\tilde q_{\ell} = q^{s}_{\ell} + s\epsilon < u_{\ell} \leq \varphi(u)_{\ell}$
for every $\ell \neq i$.

On the other hand, $\tilde q < \varphi(u)$ does not hold, because $\varphi(u)$ satisfies Condition~1)
for $N'$. Thus
$\varphi(u)_i \leq \tilde q_i = u_i + s\epsilon < u_i + \gamma$.
\end{proof}

It remains to show that the claim implies that $\varphi$ is injective. Let $u, v \in U(N)$
with $u \neq v$, and assume without loss of generality that $u_i < v_i$ for some coordinate
$i$. By Condition~2), a finite coordinate of an apex in $U(N)$ is a value that a point of $N$ takes in
that coordinate. So either $v_i = \infty$, or $u_i$ and $v_i$ are two different such values,
and in both cases $u_i + \gamma \leq v_i$ by the choice of $\gamma$. With the claim for $u$
and with $v \leq \varphi(v)$,
\begin{align*}
  \varphi(u)_i < u_i + \gamma \leq v_i \leq \varphi(v)_i .
\end{align*}
Hence $\varphi(u) \neq \varphi(v)$. So $\varphi \colon U(N) \to U(N')$ is injective, and
$|U(N)| \leq |U(N')|$.
\end{proof}

\begin{theorem}
Let $d \geq 3$, Algorithm \ref{alg:cells} computes $d$-dimensional output-sensitive Pareto sum in time 
\begin{align*}
\bigO(nk^{\lfloor d/2\rfloor} \log^{d-2}(n) + k^{ \lfloor d/2\rfloor +1} \log ^{d-2} (k) )
\end{align*}
and space $\bigO(n \log^{d-2}(n) + k^{\lfloor d/2\rfloor}).$ Note that for $k=\bigO(n)$ the running time becomes $\tilde{\bigO}(nk^{\lfloor d/2\rfloor}).$
\end{theorem}
\begin{proof}
Storing the points of $A$ in an orthogonal range tree costs time $\bigO(n\log^{d-2}(n))$ using fractional cascading and Observation \ref{obs:orthants}.
We note that at every step the algorithm either finds a Pareto sum point or closes an open cell. Each requires a query operation. A closed cell contains no point of $A+B$, so it is never removed. Every cell closed by an empty query is in the final $U(PS(A,B))$ and by Lemma \ref{lem:bound} there are $\bigO(k^{\lfloor d/2 \rfloor})$ many. In the worst-case the total number of queries delivers a running time of $\bigO( nk^{\lfloor d/2 \rfloor}\log^{d-2}(n) )$. It remains to analyze how fast we can perform the update step. Let $p$ be the new Pareto sum point. We first find all cells $u$ with $p<u$, for this we can just perform a scan on the elements of $U$. Note that all scans in total can take at most $\bigO(k^{\lfloor d/2 \rfloor+1})$ time by Lemma \ref{lem:bound}.

We continue with the children $v$ of one such found $u$.
By Lemma \ref{lem:update} a child $v=u^{(j)}$ of $u$ satisfies Condition~2) if and only if for every coordinate $i \neq j$ with $u_i < \infty$ there is a defining point $z$ of $u$ for coordinate $i$, so $v_i=z_i$ and $z_j<p_j$. We can store for each coordinate $i$ an orthogonal range tree for the points in $K$ grouped by their $i$-th coordinate, and check if there is one with $z_j < p_j$. This costs time $\bigO(k^{\lfloor d/2 \rfloor} k \log^{d-2} k)$ due to having at most $k$ finds and $\bigO(k^{\lfloor d/2 \rfloor})$ removed cells per find. 
Thus the final running time follows.

Let us analyze the space $T_A$ requires space $\bigO(n \log^{d-2}(n))$, and $U$ has at most $\bigO(k^{\lfloor d/2 \rfloor})$ many apexes at all times. We require that the orthogonal range trees space usage stays within $\bigO(k^{\lfloor d/2 \rfloor})$, which for $d=3$ means linear space. To satisfy this requirement in general we keep an orthogonal range tree on $d-2$ of the remaining coordinates that store the minima of the last coordinate, this requires space $\bigO(k \log ^{d-3}k).$
\end{proof}

\section{Engineering Techniques} \label{sec:Implementation}
In addition to the general schemes of our algorithms, we applied several engineering techniques to make our implementation efficient in practice. 

\subsection{Engineering the Sort \& Skip Algorithm}\label{sec:eng-skip}
The Sort \& Compare (Algorithm \ref{alg:sweep}) and Sort \& Skip algorithm (Algorithm \ref{alg:skip}) rely on a dominance structure $F$ for dominance checks of candidates against previously established Pareto sum points. For $d \geq 3$, this structure can be realized in a number of ways. The simplest scheme is to compare candidates against all previously established Pareto sum points, proceeding in lexicographically descending order in line with the move-to-front heuristic. With a simple list this takes only $\bigO(k)$ space, but up to $\bigO(k)$ running time per dominance checks for each candidate. For the Sort \& Skip, the omission of the first coordinate may reduce the actual size of $F$ by employing pruning techniques whenever a new point is inserted. This does not reduce the worst-case running time, but may speed up dominance checks in practice at the cost of slightly more expensive insertions with pruning. 

With slightly higher, but still output-sensitive, space consumption, we can perform dominance checks more efficiently. For $d=3$, our implementation realizes $F$ as a two-dimensional staircase kept in a balanced search tree, with $\bigO(\log k)$ time per operation. For $d \geq 4$ we use static kd-trees combined by the logarithmic method~\cite{BentleySaxe80}, where every node stores the coordinate-wise minimum of its points to prune the search.

\subsection{Engineering the Query Function}\label{sec:eng-query}
The spatial subdivision Algorithm~\ref{algo:d_dim_pareto_sum} and the maximal empty orthants Algorithm~\ref{alg:cells} rely on the Query Algorithm~\ref{algo:query_d_dim_intro} to find the lexicographically minimal point in a box and orthant, respectively. This function contributes the majority of the running time for both algorithms in our practical experiments.
We exploit some structural properties of the bounds of boxes and orthants to simplify the structure $T_A$, introduce bounding procedures to quickly identify empty search regions and irrelevant points $b$, and iterate over the remaining viable points to allow early termination once a lexicographic minimum is found. 

\subsubsection*{Reducing logarithmic factors}
Let $\Q = \bigtimes_{i = 1}^{d} I_i$ be a box. We can write the half-open intervals $I_i=[\ell_i,u_i)$ with $\ell_i \in \R\cup \{-\infty \}$ and $u_i \in \R \cup \{\infty \}$. Note that $u_1=\infty$ and $\ell_d=-\infty$ for all boxes in the subdivision and that the bound $\ell_1$ never contributes to a restriction of the points in $Q$. 

\begin{lemma}\label{lem:eng-first}
Let $\Q = I_1 \times \dots \times I_d$ be a box created by Algorithm~\ref{algo:d_dim_pareto_sum}, with $I_1 = [\ell_1, \infty)$. Every $p \in A+B$ with $p_i \in I_i$ for all $i=2,\dots,d$ satisfies $p_1 \ge \ell_1$, and thus $p \in \Q$.
\end{lemma}
\begin{proof}
We use induction on the depth of the box in the recursion tree. For the initial box there is nothing to show, as $\ell_1 = -\infty$. Now let $\Q'$ be a box created when its parent $\Q$ is subdivided along a point $p^*$, and assume the claim holds for $\Q$. Let $p \in A+B$ with $p_i \in I'_i$ for all $i = 2,\dots,d$. As $I'_i \subseteq I_i$, the induction hypothesis gives $p \in \Q$. The point $p_{\min}(\Q)$ is the lexicographically minimal $a+b$ in $\Q$, and $p^* \le p_{\min}(\Q)$, so
$  p_1 \ge p_{\min}(\Q)_1 \ge p^*_1 .
$%
The lower bound of $\Q'$ in the first coordinate is $\ell'_1 = \max\{\ell_1, p^*_1\}$, and both values are at most $p_1$. Hence $p_1 \ge \ell'_1$ and $p \in \Q'$.
\end{proof}

With Lemma \ref{lem:eng-first}, we can fully omit the first coordinate when calling $T_A$ for the subdivision algorithm. 
For orthants, $T_A$ is built on the coordinates $2,\dots,d$ as well.
\begin{observation}\label{obs:orthants}
Let $C(u)$ be a cell and $b \in B$. Let $a$ be the lexicographically minimal point of $A$ with $(a_2, \dots,a_d) + (b_2, \dots, b_d) < (u_2, \dots, u_d)$, if such a point exists. If $a_1 + b_1 < u_1$, then $a+b$ is the lexicographically minimal point of $A+b$ in $C(u)$. Otherwise, $(A+b)\cap C(u)$ is empty.
\end{observation}
This holds because $a$ has the smallest first coordinate among all points that meet the bounds in the coordinates $2,\dots,d$. One comparison thus takes care of the first coordinate.

In the implementation, one structure handles the last two coordinates. We insert the points into a segment tree over coordinate $d-1$ in increasing order of coordinate $d$ and keep every intermediate version of the tree (a persistent segment tree~\cite{DriscollSST89}). An upper bound on coordinate $d$ then simply selects a version, in which a range query on coordinate $d-1$ takes $\bigO(\log n)$ time. This matches fractional cascading in running time and is simpler to implement.

\subsubsection*{Box heuristics}
When considering a box $\Q$, we perform a first simple bounding procedure to check if it can feasibly contain any points of $A+B$ at all. To this end, we use the global coordinate minima and maxima $\underline{A}_i = \min_{a \in A}{a_i}$ and $\overline{A}_i=\max_{a \in A}{a_i}$ for $i\in[d]$ on $A$ (and for $B$ analogously). 

The box $\bigtimes_{i=1}^d [\underline{A}_i+\underline{B}_i,\overline{A}_i+\overline{B}_i]$ provides a global bounding box that all points of $A+B$ must lie within. If a box $\Q$ lies fully outside these bounds, i.e., if $\underline{A}_i+\underline{B}_i\geq u_i$ or $\overline{A}_i+\overline{B}_i <\ell_i$ for any $i\in[d]$, $\Q$ must be empty and is discarded. In the same manner, we can discard a single $b \in B$ from consideration if $\underline{A}_i+b_i\geq u_i$ or $\overline{A}_i+b_i<\ell_i$ for any $i\in[d]$, since the sum $A+b$ then does not intersect $\Q$. 

For a box $\Q$ and a point $b \in B$, we call the \emph{window} of $b$ 
\[
   W_b(\Q) = \{\, a \in A \mid \ell_2 \le a_2 + b_2 < u_2 \,\}.
\]
$W_b$ serves as a first filter on just the second coordinate interval of $\Q$, and provides us with a bound on the lexicographically minimal point in $(A+b)\cap \Q$. We use the second coordinate because the bound on the first one excludes no point of $A+B$ that satisfies the other bounds.

\begin{observation}\label{obs:eng-window}
Let $\Q$ be a box, $b \in B$ and $W = W_b(\Q)$.
\begin{enumerate}
  \item The Window test:  If $W = \emptyset$, or $\exists i=3,\dots,d$ with $\min_{a \in W} a_i + b_i \ge u_i$ or $\max_{a \in W} a_i + b_i < \ell_i$, then $(A+b) \cap \Q = \emptyset$.
  \item The Window bound: Otherwise let $a^* = \lexmin W$. Then $a^* + b \leq_{lex} p$ for every $p \in (A+b) \cap \Q$. In particular, if $a^* + b \in \Q$, then $a^* + b=\lexmin((A+b) \cap \Q)$.
\end{enumerate}
\end{observation}

Both statements hold because $(A+b) \cap \Q \subseteq W + b$. We keep $A$ sorted by the second coordinate, so $W_b$ is a contiguous range, which we can find via two simple binary searches. If $b$ that passes the window test, we call $\lambda_b = a^* + b$ its \emph{window bound}. Intuitively, it is the best point that $b$ could contribute, and no sum of $b$ inside $\Q$ lexicographically precedes it.

For a box $\Q$, Query first performs the bounding box test to quickly identify empty boxes. Then, for every $b \in B$, the bounding box test and window test are performed. If $b$ passes both, we call it a \emph{candidate} and compute its window bound. Query maintains the best currently found point $\hat{p}\in (A+B) \cap \Q$ and considers candidates sorted by lexicographically increasing window bounds. If a window bound lies within $\Q$, we compare it to and possibly update $\hat{p}$. Otherwise, we call $T_A$ restricted to the window $W_b$ and compare the result to $\hat{p}$. If a window bound lexicographically larger than $\hat{p}$ is encountered, none of the remaining candidates can provide a better point, and Query terminates early. 
\subsubsection*{Reducing the number of tests}
So far, Query performs the bounding box test and the window test for every $b \in B$. This takes time proportional to $|B|$ for every box, even if only few points of $B$ are candidates. We now describe three ways to collect the candidates of a box without looking at all of $B$. For every box, we use the one that has to look at the fewest points.
\begin{itemize}
  \item \emph{Sweep.} We use it when the box is bounded on both sides in the second coordinate. It saves work in two ways. First, a point $b$ can only have a non-empty window if $\ell_2 - \overline{A}_2 \le b_2 < u_2 - \underline{A}_2$. In $B$ sorted by the second coordinate, these points form a contiguous range, which we find by binary search, so the rest of $B$ is never looked at. Second, we go through this range in decreasing order of $b_2$. Then both ends of the window only move to the right in $A$, so we find all windows with two pointers instead of binary searches, and we maintain the minima and maxima of the window with monotone deques.\footnote{A monotone deque maintains the potential minima of the sliding window in order. When the window moves, only the points that leave or enter it require action, and every point is inserted and removed at most once, which gives linear total time.} In total, the sweep takes time linear in the number of points of $A$ and $B$ involved. If only few points of $B$ are involved, we look up each window separately instead. 
  \item \emph{Scan.} We use it when the box is not bounded on both sides in the second coordinate, since the sweep has no short range then. We go through $B$ in lexicographic order, but neither from the beginning nor to the end. We skip the points at the beginning whose sums are too small in the first coordinate to lie in the box, and we stop as soon as no later point can beat the best point $\hat p$ found so far. The earlier we know a good $\hat p$, the earlier the scan stops, so we start with the point of $B$ that produced the point $p_{\min}$ of the parent box.
  \item \emph{Inherited lists.} If a box lies inside another box, each of its candidates is also a candidate of the outer box, because both tests can only fail more often when a box shrinks. A box therefore stores its list of candidates. A box created inside it does not go through $B$ again. It takes the stored list and repeats the two tests for each entry with its own bounds, and the entries that pass form its own list. The work is thus proportional to the length of the parent's list instead of $|B|$, and the lists become shorter with every level. If a list gets too long, we discard it.
\end{itemize}
Let us discuss the running time of the tests.
The bounding box test can be realized in $\bigO(1)$, allowing for quick identification of empty boxes and non-candidates $b$. Since all windows $W_b$ we encounter in the course of the algorithm are ranges on $A$ sorted by the second coordinate, we can use sparse tables\footnote{A sparse table answers range-minimum queries on a fixed array.} to find the window bounds and lexicographic minima in $\bigO(1)$ time after $\bigO(n\log n)$ preprocessing in total.
\subsubsection*{Further heuristics}
The tree $T_A$ is only built when it is called for the first time. Using the techniques above this need not happen at all. For $d > 8$ we do not build $T_A$ at all and scan the window $W_b$ instead as the log factors dominate the practical running time for this dimension.

In the pseudocode of Query, we have always chosen $A$ as the set to build the orthogonal range tree. But we can choose whether to build the tree $T$ on $A$ or on $B$. We estimate the number of candidates per box by the following simple formula:
\[
  q(A) = |B| \cdot \prod_{i=1}^{d} \min\Bigl\{1, \frac{\overline{A}_i - \underline{A}_i}{\overline{B}_i - \underline{B}_i}\Bigr\}.
\]
The formula is defined analogously for $B$, and we build $T$ on the set with the smaller estimate.

\subsection{Engineering the Subdivision Algorithm}\label{sec:eng-sub}

Let us see how to speed up the search for a weak dominator. Algorithm~\ref{algo:d_dim_pareto_sum} needs a weak dominator $p^* \in K$ of $p_{\min}$. Boxes are popped in lexicographic order of their points, so every $q \in K$ satisfies $q_1 \le p_{\min}(\Q)_1$, and only the coordinates $2,\dots,d$ have to be compared (cf.\ Observation~\ref{ob:sort-skip-dim}).

\subsubsection*{Fast dominance test for $d=3$ via treaps}
For $d = 3$, the point $p = p_{\min}(\Q)$ is weakly dominated by $K$ if and only if some $q \in K$ satisfies $q_2 \le p_2$ and $q_3 \le p_3$, that is, if and only if
$  \min\{\, q_3 \mid q \in K,\ q_2 \le p_2 \,\} \le p_3$.
We therefore keep $K$ in a treap sorted by the second coordinate, in which every node stores the smallest third coordinate of its subtree. In this order, the points $q \in K$ with $q_2 \le p_2$ come first. We find the smallest third coordinate among them by walking from the root to the position of $p_2$ and combining the stored minima of the $\bigO(\log k)$ subtrees to the left of this path. If this minimum is at most $p_3$, the point that attains it weakly dominates $p$, and we use it as $p^*$. Otherwise no point of $K$ weakly dominates $p$, and $p$ is a new Pareto sum point. A test or an insertion takes $\bigO(\log k)$ expected time, and the tree takes $\bigO(k)$ space, so no range tree is needed.

\subsubsection*{Dominance test for $d \geq 4$}
For $d \ge 4$ there is no such one-dimensional test, and we keep $K$ in a kd-tree.\footnote{Kd-trees perform well in practice with linear space, despite linear worst-case query time.} The kd-tree splits the points of $K$ by the coordinates $3,\dots,d$. The second coordinate is not used for splitting. Instead, every node stores the smallest second coordinate among the points of its subtree. When we search for a dominator of $p_{\min}$, we skip a subtree if its region lies beyond $p_{\min}$ in some coordinate $j \ge 3$, or if its stored minimum is larger than the second coordinate of $p_{\min}$. In both cases it contains no dominator.  Among all weak dominators of $p_{\min}$ we take the one with the smallest last coordinate as $p^*$, which can avoid queries later.

\subsubsection*{Parent box information}
For the scan and the inherited lists of Section~\ref{sec:eng-query}, every box in the priority queue stores the point of $B$ that produced its point $p_{\min}$ and, if it has one, its candidate list.

\subsection{Engineering Pareto Sum via Maximal Empty Orthants}\label{sec:eng-meb}
Most of the engineering techniques here follow the ideas of the subdivision section.

\subsubsection*{Storing and updating the cells}
The pseudocode keeps closed cells in $U$ only to simplify the proofs. A closed cell contains no point of $A+B$, so it is never removed and never needed again, and the implementation stores and scans only the open cells. A new cell is closed at once, without a query, if the bounding boxes show that it is empty or if it is the first child of the queried cell.

In the running time analysis, the test of Lemma~\ref{lem:update} is answered with range trees over $K$. The implementation instead stores with every cell $v$ one defining point $z^{i}$ for each coordinate $i$ with $v_i < \infty$, and inserts the child $v^{(j)}$ if and only if $p_j \ge z^{i}_j$ for every such coordinate $i \ne j$. This takes at most $d-1$ comparisons. Ties are broken by the order in which the points were found, so the input does not have to be in general position.

Algorithm~\ref{alg:cells} is correct for every order in which the open cells are queried. We always query the open cell with the lexicographically smallest apex, found with a binary heap, which keeps the number of open cells small.
\subsubsection*{Querying orthants}
A cell has no lower bounds. In $A$ sorted by the second coordinate, the window $W_b$ is therefore a prefix instead of an arbitrary range. The window minima and the lexicographic minimum of Observation~\ref{obs:eng-window} then become prefix minima, which we read from plain arrays instead of sparse tables. The point $a^*$ has the smallest first coordinate in the window. So if even $a^* + b$ violates the bound $u_1$ of the cell, that is, if $a^*_1 + b_1 \ge u_1$, then no point of $A+b$ lies in the cell, and we discard $b$.

Calling $T_A$ is expensive, so we first try to avoid it. The window gives a lower bound for the answer of $b$ by looking only at the second coordinate. We obtain a lower bound in the same way from every coordinate starting from the third and keep the largest of them. If this bound is not smaller than $\hat p$, we skip $b$. If it lies in the cell, it is the answer for $b$. Only in the remaining case do we call $T_A$.

\subsubsection*{Parent cell information}
As in the subdivision, a new cell inherits three things from the cell it was created from. The first is a point $\lambda$ such that every point of $A+B$ in the cell is lexicographically at least $\lambda$. The query skips all $b$ that cannot reach $\lambda$ in the first coordinate. The second is the point of $B$ that produced the last point, which the query tries first. The third is the candidate list. In addition, the list stores for every $b$ the best known lower bound on the points of $A+b$ in the cell. Intuitively, an answer that was computed for $b$ in the parent cell is a lower bound in every child, since a child is a part of its parent and cannot contain a smaller point. If this point still lies in the child, it is the answer there as well.
\section{Experimental Evaluation}\label{sec:eval}
We implemented all algorithms listed in Table~\ref{tab:algos} in C++, using the engineering techniques described in Section~\ref{sec:Implementation}. Section \ref{sec:competing} describes the competing approaches in more detail and provides a brute force algorithm which we exclude from this evaluation due to its $\bigO(n^4)$ running time. All experiments were conducted on a single core of an AMD Ryzen Threadripper 3970X 32-core processor ($3.7$~GHz) with 256~GB of RAM. Reported running times are averaged over 10 independent runs, or 5 runs for instances with running times exceeding one hour.

\subsection{Input Generators}\label{sub:generator}
We propose five input generators for the Pareto sum problem. For the first three generators, \textit{uniform}, \textit{Gaussian}, and \textit{exponential}, we sample $d$ sequences of $n$ values in the range $[0, 10n)$ from the respective distribution. The input set is then built by sorting the coordinates of odd dimensions, i.e., $1, 3, \dots$, in ascending order and those of even dimensions, i.e., $2, 4, \dots$, in descending order, which ensures that the points are mutually non-dominated. The \textit{sphere} generator uses the Gaussian distribution to sample $n$ points on the surface of the $d$-dimensional unit sphere, to which we apply a Pareto filter to obtain the input Pareto set. Lastly, the \textit{constant} generator uses a construction presented in~\cite{GokajKST25} to generate input sets of size $n$ whose Pareto sum has a constant size of $k=12$. It first uses the \textit{uniform} generator to obtain initial Pareto sets $A$ and $B$, computes the maximum value $M$ over all dimensions, and then augments both sets by a constant number of mutually non-dominating points that depend on $M$. The Pareto sum of the augmented sets contains only sums of these newly added points and is therefore of constant size. For details, see Section~\ref{sec:const_out}.

\subsection{Route Planning Benchmark}
\label{sub:benchmarkData}
To evaluate our output-sensitive algorithms on multi-objective route planning data, we use an established benchmark~\cite{funke2017personal}: the German road network derived from OpenStreetMap\footnote{\url{https://www.openstreetmap.org}} with eight cost metrics, namely distance, travel time, elevation gain, energy consumption of electric vehicles, surface penalty, number of segments, number of traffic lights, and number of crossings. Each instance consists of two Pareto sets $A$ and $B$, containing the Pareto-optimal paths from a source node $s$ to an intermediate node $v$ and from $v$ to a target node $t$, respectively. The Pareto sum $PS(A,B)$ then corresponds to the Pareto-optimal $s$-$t$ paths via $v$, forming a shortcut from $s$ to $t$. Note that in this benchmark, $A$ and $B$ are not necessarily of equal size, but all algorithms can easily be adapted to this setting.

\subsection{Relevance of Output-Sensitive Space Consumption}
\label{sub:OutputExp}
\begin{figure}
    \centering
    \includegraphics[width=0.7\linewidth]{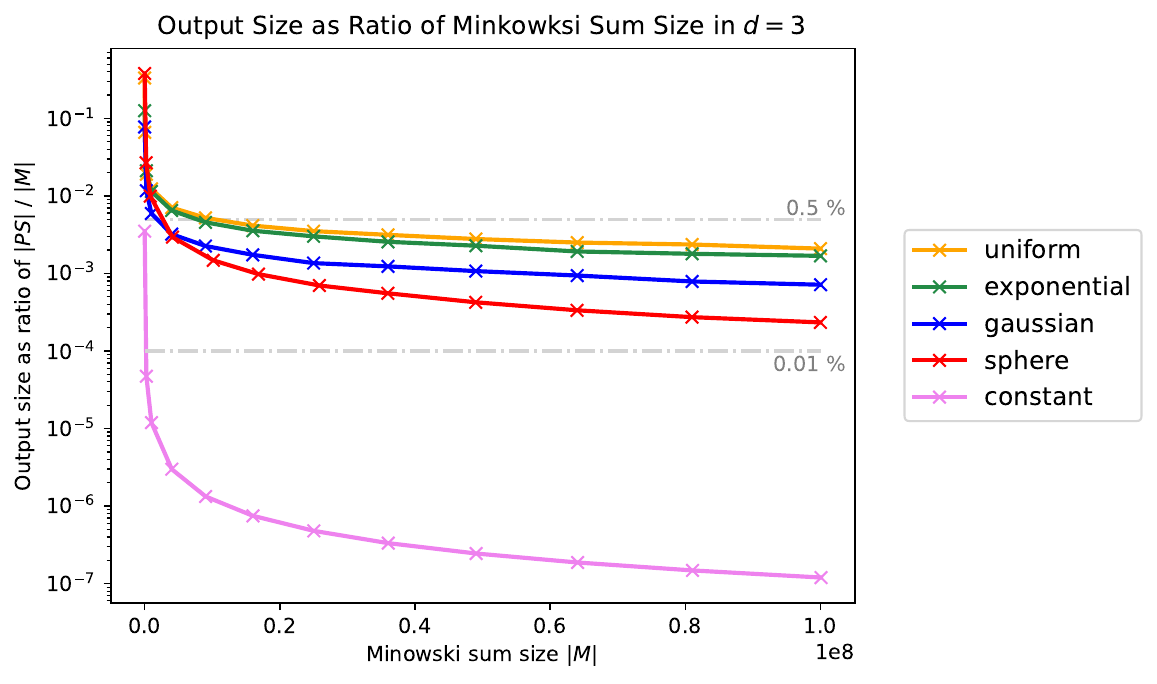}
    \caption{Output size for all five different input generators measured as ratio of Pareto-optimal points in the Minkowski sum in $d=3$ dimensions.}
    \label{fig:outputGen}
\end{figure}

\begin{figure}
\centering
\includegraphics[width=0.6 \linewidth]{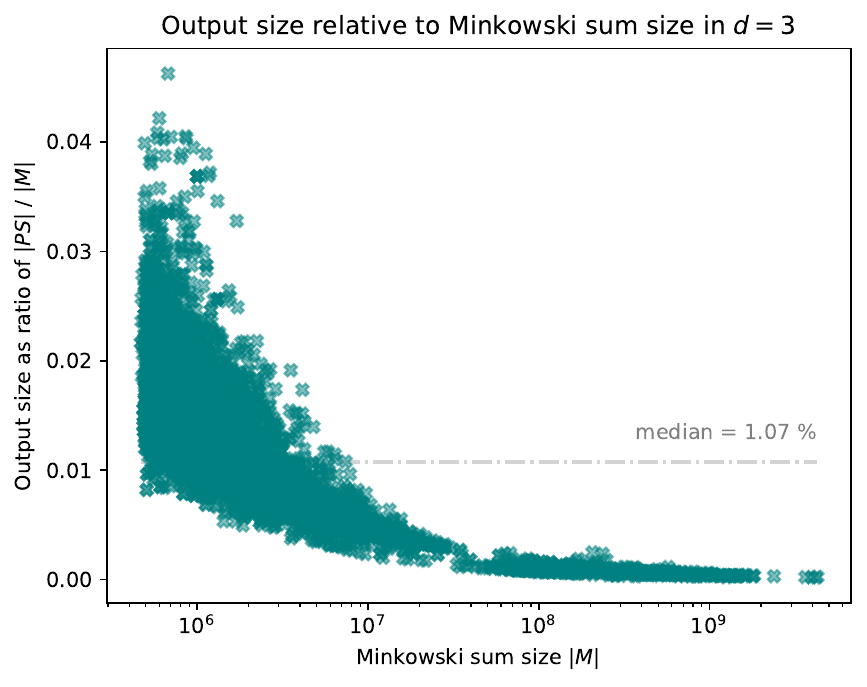}
    \caption{Output sizes measured as ratio of Pareto-optimal points in the Minkowski sum for the route planning benchmark using $d=3$ cost dimensions.}
    \label{fig:outputBench}
\end{figure}

Next, we want to emphasize the practical relevance of output-sensitive algorithms for Pareto sum computation in three dimensions. In Figure \ref{fig:outputGen} we report the ratio of Pareto-optimal points in the Minkowski sum forming the final Pareto sum. For the four generators (uniform, exponential, Gaussian, and sphere), the ratio of final Pareto sum points quickly drops well below $0.5 \%$ as indicated by the upper gray line. Since the constant generator always produces an output size of $k=12$, the ratio is significantly lower than for the other input generators. Thus, all algorithms with quadratic space consumption compute and maintain more than $99.5 \%$ redundant points, which is especially wasteful when operating on Minkowski sums of up to 100 million points. Particularly, approaches which are not tailored to the Pareto sum problem explicitly (e.g. the KLP algorithm \cite{kung1975finding}) rely on the entire Minkowski sum being available to obtain its Pareto front. This phenomenon is relevant not only for generated data but also occurs in real-world applications such as tri-objective route planning. Figure \ref{fig:outputBench} depicts the same ratio of Pareto-optimal points in the Minkowski sum. Here, the maximum ratio observed is below $5 \%$ and drops well below $1 \%$ as Minkowski sum sizes increase. In particular, when the Pareto sum is obtained repeatedly or in a hierarchical structure, such as Contraction Hierarchies, output-sensitive space consumption (and running times) are essential for practical applications. 

\begin{figure}
    \centering
    \includegraphics[width=0.7\linewidth]{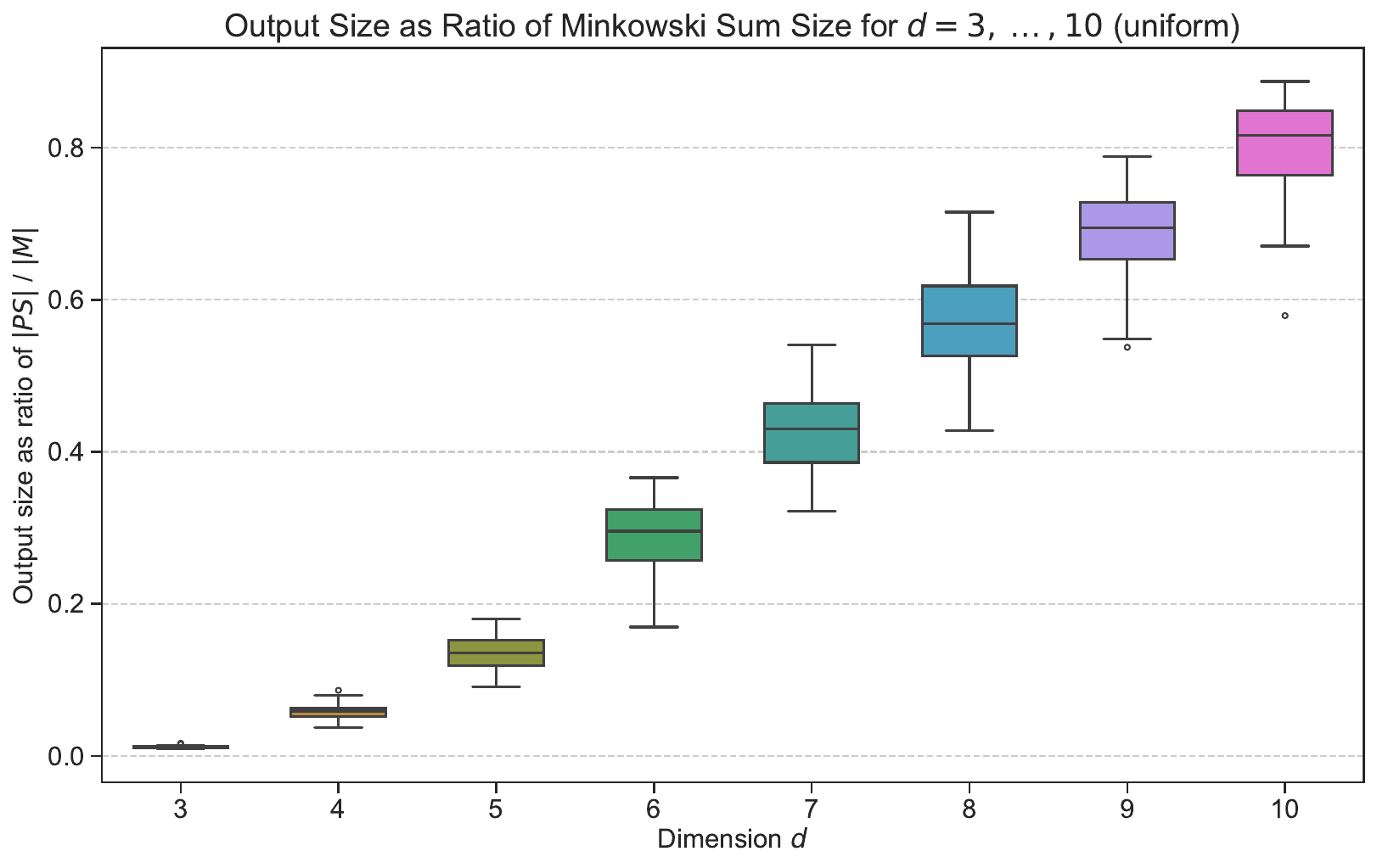}
    \caption{Output size as ratio of Pareto-optimal points in the Minkowski sum measured on uniformly distributed inputs across dimensions $d=3, \dots, 10$.}
    \label{fig:outputHigher}
\end{figure}

Beyond the three-dimensional case, we investigate the ratio of output points in the Minkowski sum for up to $d=10$ dimensions. Figure~\ref{fig:outputHigher} depicts these ratios on uniformly generated data. For $d=3$, the Pareto sum comprises only $1.2 \%$ of the Minkowski sum points. As the number of dimensions increases, so does the ratio of Pareto-optimal points in $M$, exceeding $80 \%$ for $d=10$. We focus on two groups of particular interest, namely $d=3,4,5$ and $d=10$. For the former, the output ratio consistently remains below $20 \%$, whereas the latter yields the highest overall ratio of more than $80 \%$. This distinction is particularly relevant when comparing our algorithms to competing approaches that are not tailored towards output-sensitivity.

\begin{figure}
    \centering
    \includegraphics[width=0.7\linewidth]{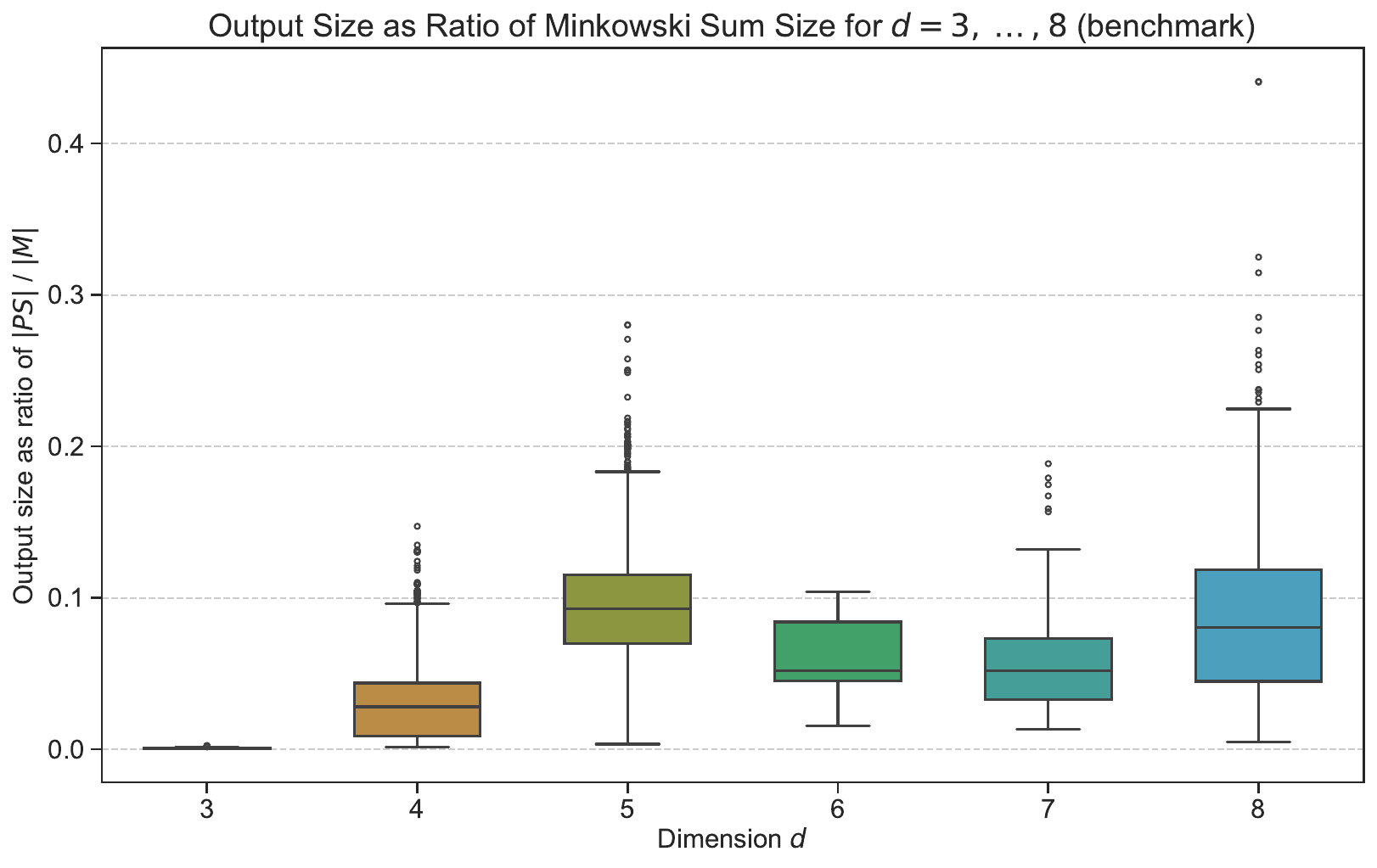}
    \caption{Output size as ratio of Pareto-optimal points in the Minkowski sum measured on the route planning benchmark across dimensions $d=3, \dots, 8$.}
    \label{fig:outputAllBench}
\end{figure}

Figure~\ref{fig:outputAllBench} shows the ratio of output points in the Minkowski sum for the route planning benchmark across $d=3,\dots,8$ cost dimensions. Note that the underlying instances, and hence $|M|$, differ across the values of $d$, and that we only consider larger instances with $|M| \geq 100{,}000$ points. Across all tested dimensions, the median ratio remains below $10 \%$. The largest increase occurs from $d=3$ to $d=5$, where the median ratio rises from $0.07 \%$ to $2.8 \%$ and $9.2 \%$ for $d=4$ and $d=5$, respectively. For $d=3$, the cost dimensions (travel time, distance, and elevation gain) tend to take similar values across many paths, so dominance prunes a large share of them and only few points remain in the Pareto sum. Adding energy consumption of electric vehicles and surface penalty as fourth and fifth criteria introduces considerably more variation between paths, since energy consumption in particular depends on numerous external factors such as rolling resistance and the number of accelerations. Consequently, more paths become Pareto-optimal. Beyond $d=5$, however, additional cost dimensions cause the ratio to stabilize or even decrease, such that for $d=8$ the median ratio is $8.0 \%$. This underlines the need for output-sensitive algorithms in multi-objective route planning as well.

\subsection{A Closer Look at the Improvements of Sort \& Compare}
\begin{figure}
    \centering
    \includegraphics[width=0.6\linewidth]{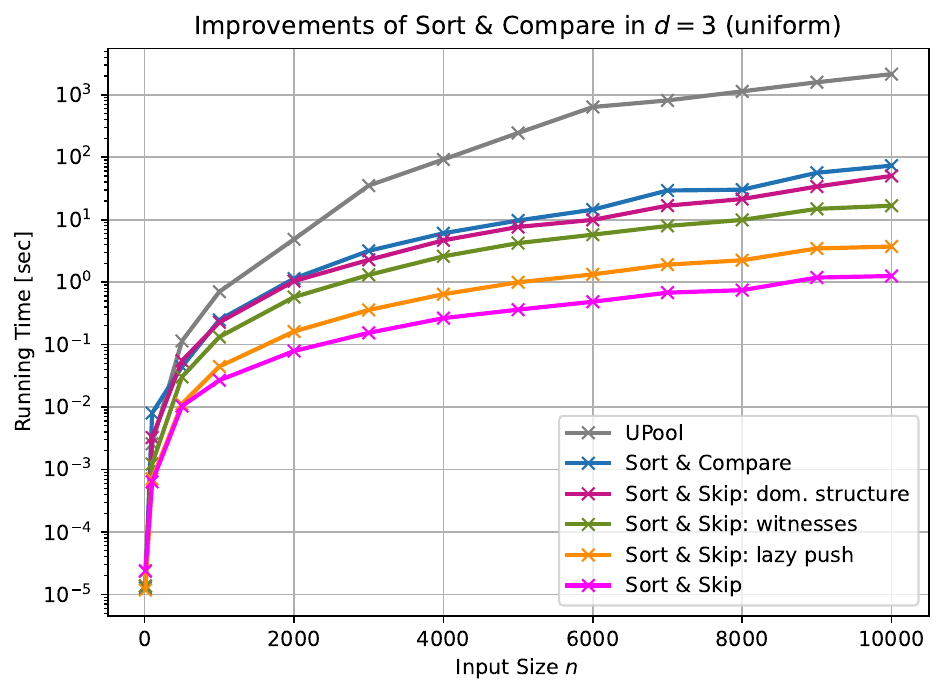}
    \caption{Running times of different Sort \& Compare variants on uniform inputs in $d=3$ dimensions: the classical version \cite{FunkeHSST24LB}, the individual improvements (dimensionality reduction of the dominance structure, witnesses, and lazy push based on full dominance check), and the Sort \& Skip algorithm, compared to the Unidirectional Pooling (UPool) algorithm~\cite{kerberenes2022computing}.}
    \label{fig:SCvariants}
\end{figure}

As described in Section~\ref{sec:skip}, we propose three improvements to the original Sort \& Compare algorithm~\cite{FunkeHSST24LB}: a dimensionality reduction of the dominance structure and two checks performed before inserting points into the priority queue, namely a witness check and a full dominance check in the form of a lazy push. Figure~\ref{fig:SCvariants} depicts the running times of several variants of Sort \& Compare on uniform inputs in $d=3$ dimensions. Shown are the classical Sort \& Compare, each of the three improvements individually (dom.\ structure, witnesses, and lazy push), the final Sort \& Skip algorithm combining all of them, and the Unidirectional Pooling (UPool) algorithm~\cite{kerberenes2022computing}. First, we observe that the classical Sort \& Compare is on average already one order of magnitude faster than UPool. Hence, we do not consider UPool in the subsequent experiments. Moreover, each of the three improvements individually reduces the running time compared to the base version of Sort \& Compare. Reducing the dimensionality of the dominance structure to $d-1$ halves the practical running time, although it yields the smallest improvement of our suggestions. The preliminary witness check against the most recent row dominator results in a speedup by a factor of $3$. Finally, the full dominance check against the entire dominance structure $F$ prior to any insertion into the priority queue yields the largest improvement of more than one order of magnitude. Combining all three improvements, our Sort \& Skip algorithm achieves an average speedup by a factor of $60$ over Sort \& Compare on the largest input size.

\subsection{Number of Regions in Subdivision and Maximal Empty Orthants}
\label{sec:numberRegions}
\begin{figure}
    \centering
    \includegraphics[width=0.49\linewidth]{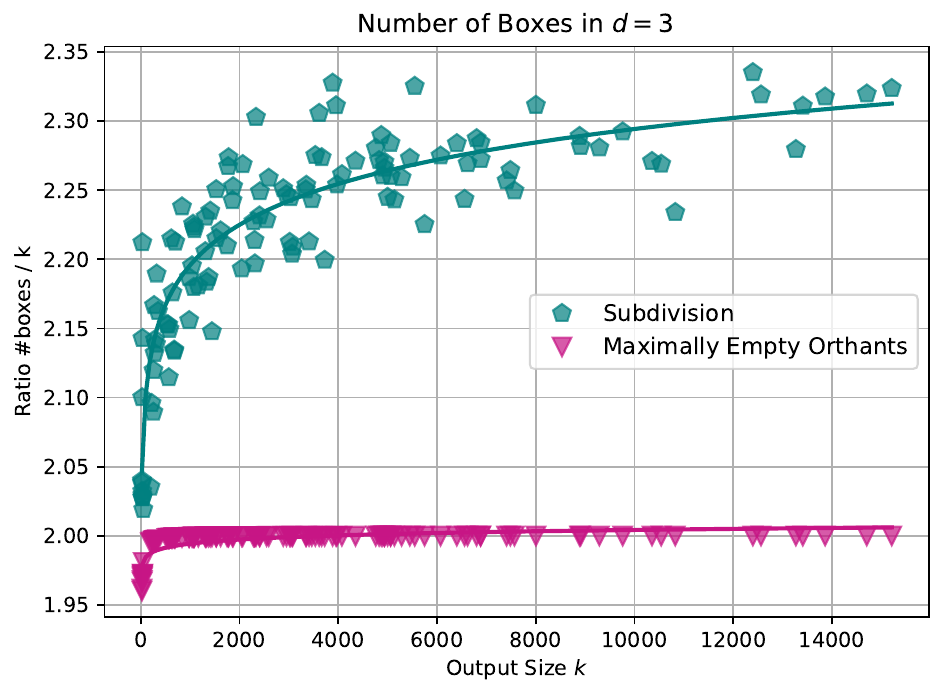} \hfill
    \includegraphics[width=0.49\linewidth]{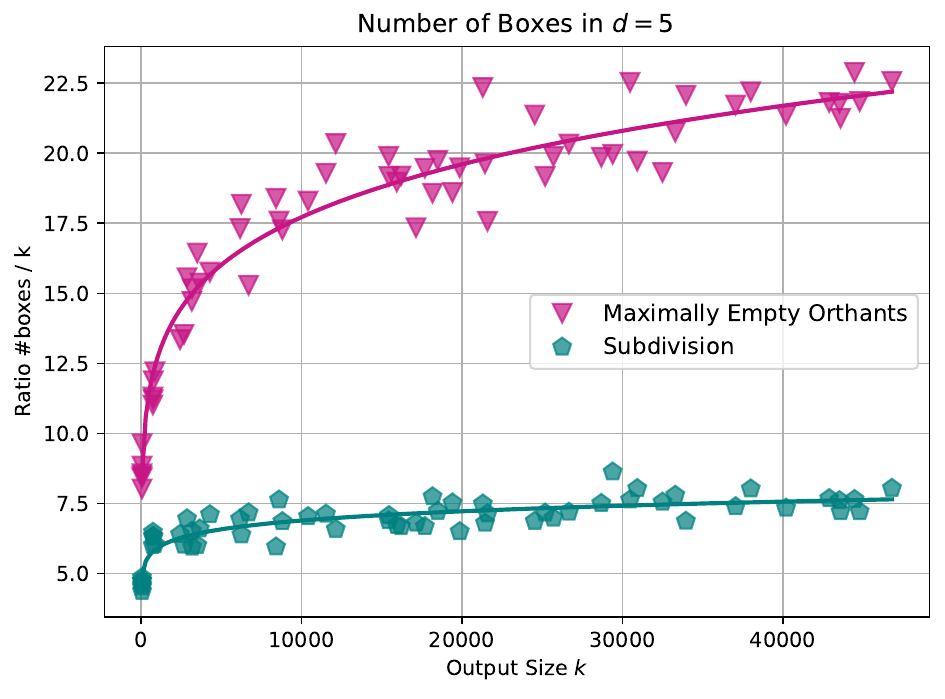}
    \caption{Comparison of the amount of considered regions during the Subdivision and Maximal Empty Orthants algorithms in $d=3$ (left) and $d=5$ (right) dimensions. Note that the maximal empty orthants approach fulfills the bound of $2k+1$ of \cite{DK15} for $d=3$.}
    \label{fig:boxes}
\end{figure}

Figure~\ref{fig:boxes} compares the number of regions considered by the subdivision and maximal empty orthants algorithms as a function of the output size $k = |PS(A,B)|$ in $d=3$ and $d=5$ dimensions. In the three-dimensional experiments, the maximal empty orthants algorithm always attains its theoretical bound of $2k+1$ corners. Consequently, the measured ratio is independent of the output size $k$. The subdivision algorithm considers a comparable number of boxes, ranging between $2k$ and $2.33k$. For $d=5$, this is reversed: the subdivision algorithm considers significantly fewer regions than the maximal empty orthants algorithm, with $4.6k$ to $8.6k$ boxes compared to $8k$ to $23k$ regions on the measured instances. This indicates that maximal empty orthants are of practical relevance primarily in low dimensions such as $d=3$, whereas subdivision is more robust to increasing dimensionality and thus scales better.

\subsection{Results on Synthetic Data}\label{sub:genData}
\begin{figure}
    \centering
    \includegraphics[width=0.49\linewidth]{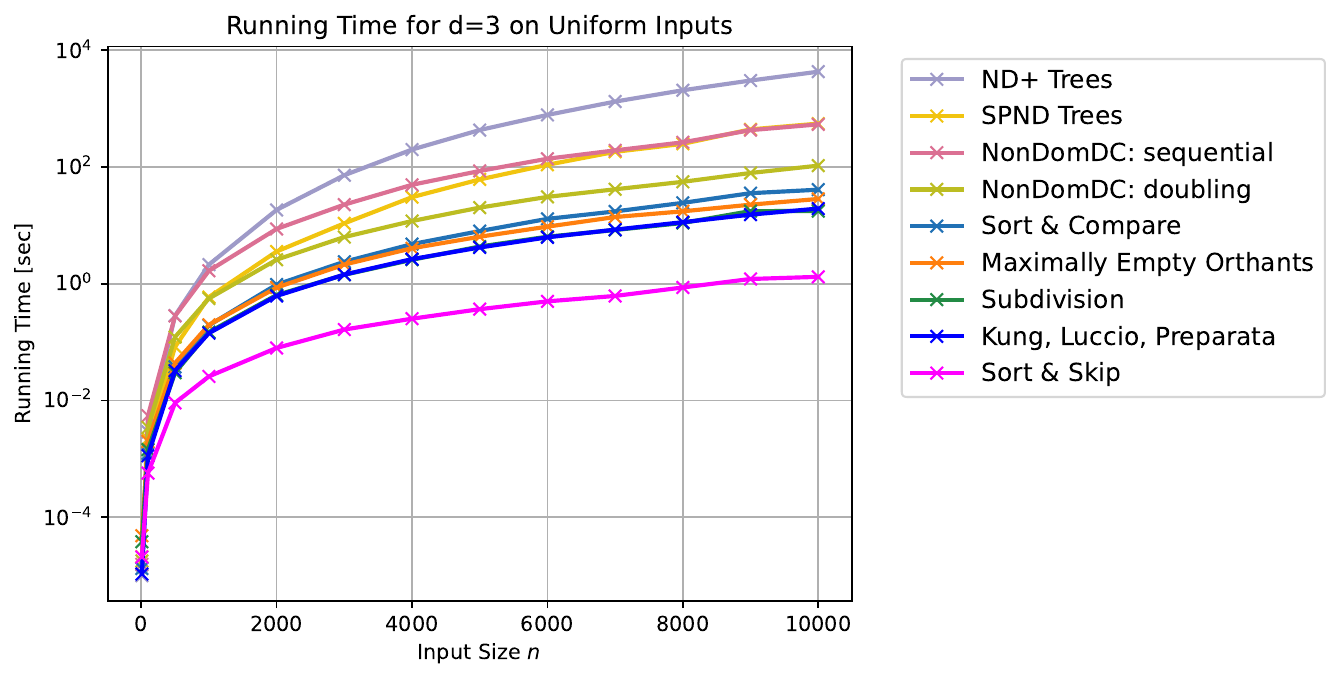} \hfill
    \includegraphics[width=0.49\linewidth]{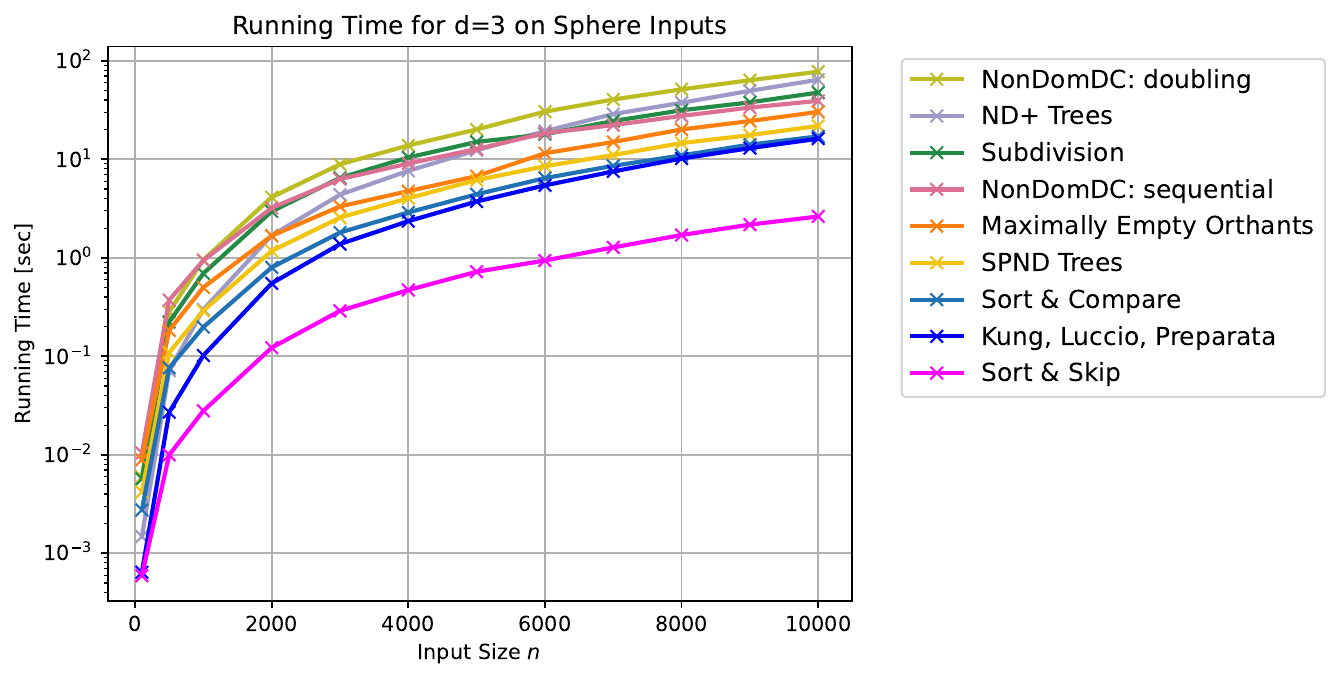}\\
     \includegraphics[width=0.49\linewidth]{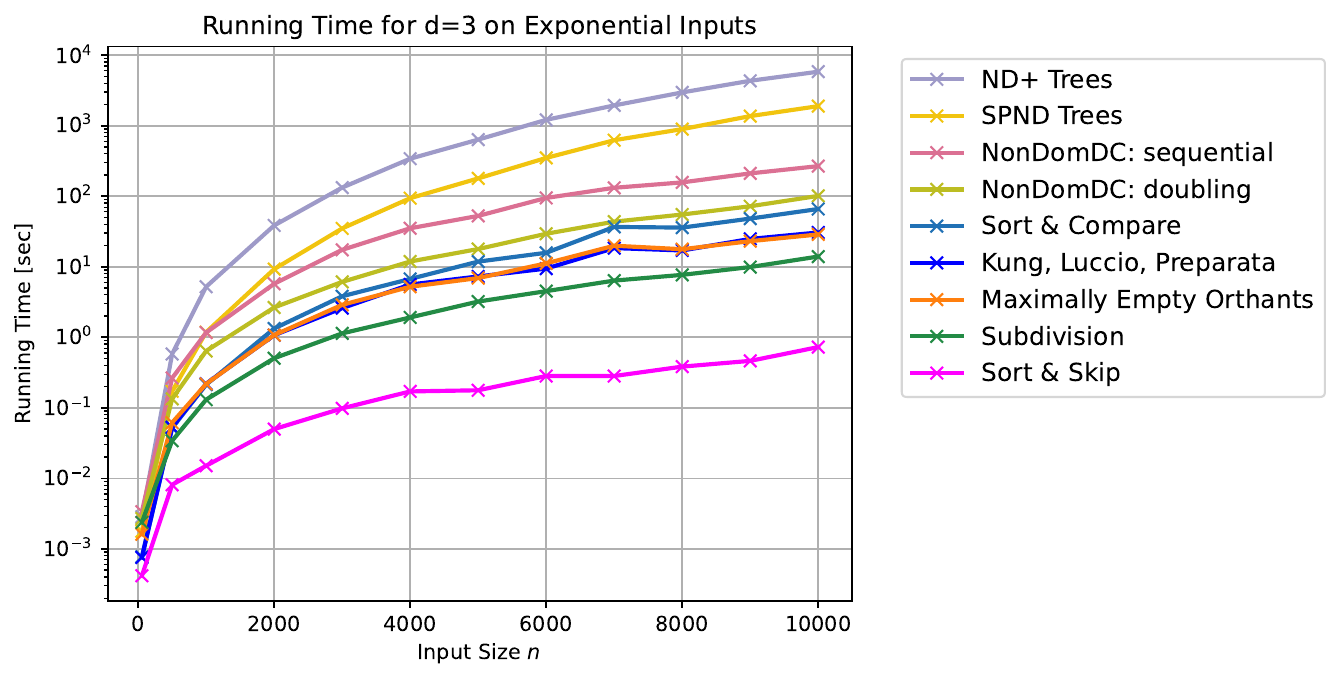} \hfill
    \includegraphics[width=0.49\linewidth]{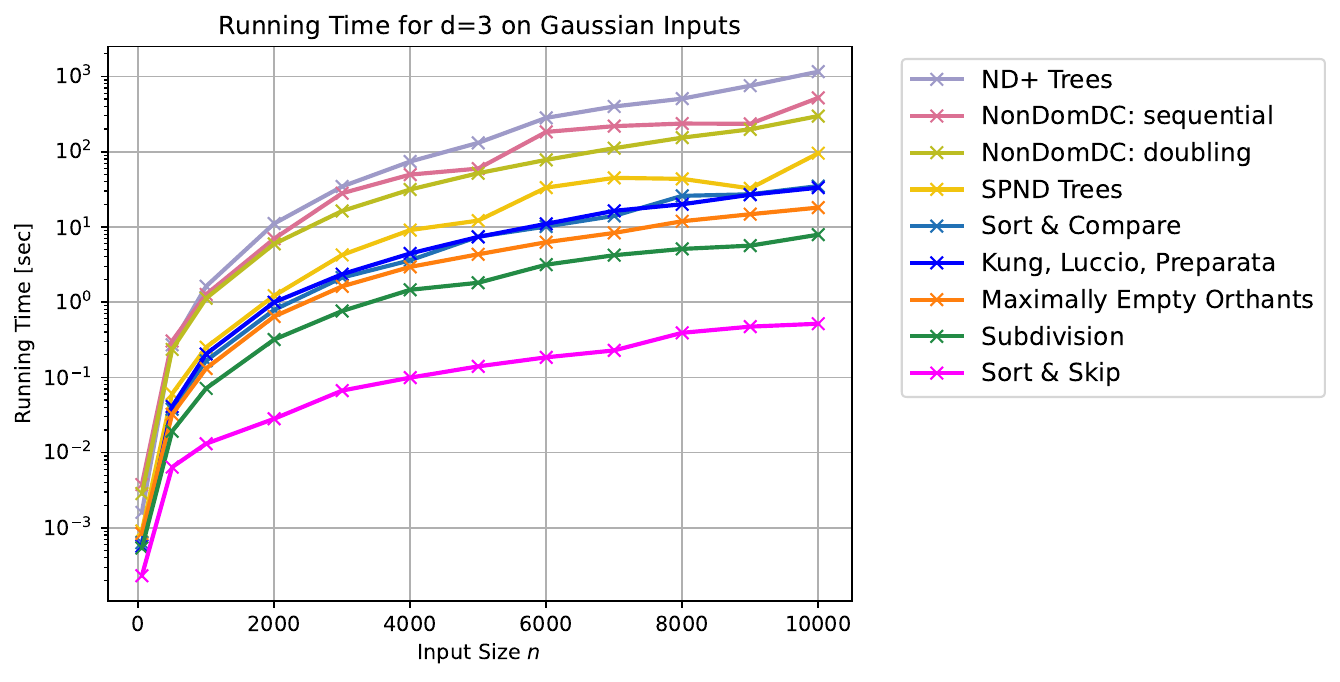}\\
    \caption{Running times on generated data in $d=3$ dimensions following the uniform, sphere, exponential and Gaussian generators.}
    \label{fig:results3d}
\end{figure}

Figure~\ref{fig:results3d} reports the running times for computing the Pareto sum on generated data in $d=3$ dimensions, using the uniform, sphere, exponential, and Gaussian input generators. Our proposed Sort \& Skip algorithm significantly outperforms all other considered algorithms, including all competing approaches. Compared to KLP, the best-performing competing approach, Sort \& Skip achieves average speedups ranging from $6$ to $71$. On three of the four input types, Sort \& Skip outperforms KLP by an order of magnitude while maintaining output-sensitive space consumption. Regardless of the input generator, the competing approaches ND$^+$, SPND, and both versions of NonDomDC are consistently outperformed by at least one of our proposed algorithms. Among the previously existing approaches, Sort \& Compare, when adjusted to higher dimensions,
is outperformed only by KLP. Hence, KLP achieves the best running times among existing approaches but requires quadratic space, whereas Sort \& Compare is the fastest existing approach with output-sensitive space consumption. The running times of the subdivision and maximal empty orthants algorithms are fairly similar, which is consistent with our finding in Section~\ref{sec:numberRegions} that the number of considered regions does not differ substantially between the two algorithms in $d=3$ dimensions. On exponential and Gaussian inputs, subdivision is faster than maximal empty orthants, presumably because these inputs yield larger output sizes than sphere inputs, as shown in Figure~\ref{fig:outputGen}. On sphere inputs, maximal empty orthants outperforms subdivision, which underlines the dependence on the output size.

\subsubsection{Constant Output Sizes}
\begin{figure}
    \centering
    \includegraphics[width=0.49\linewidth]{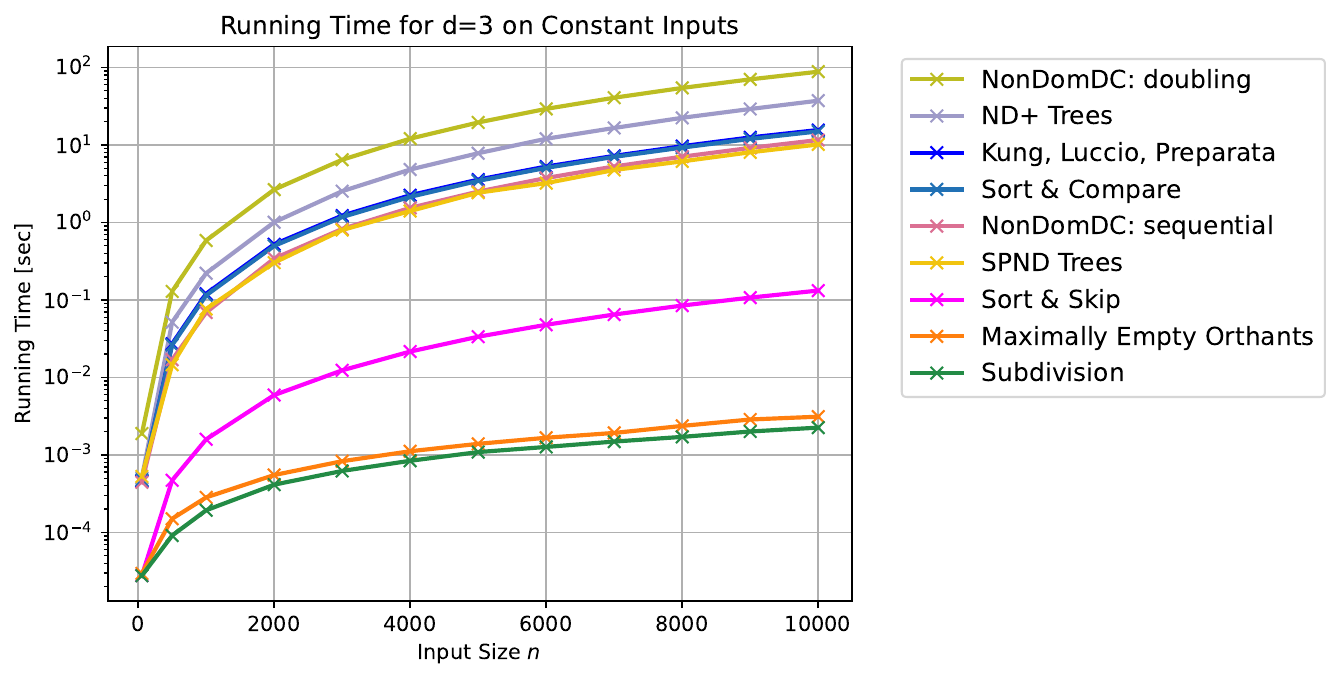}\hfill
        \includegraphics[width=0.49\linewidth]{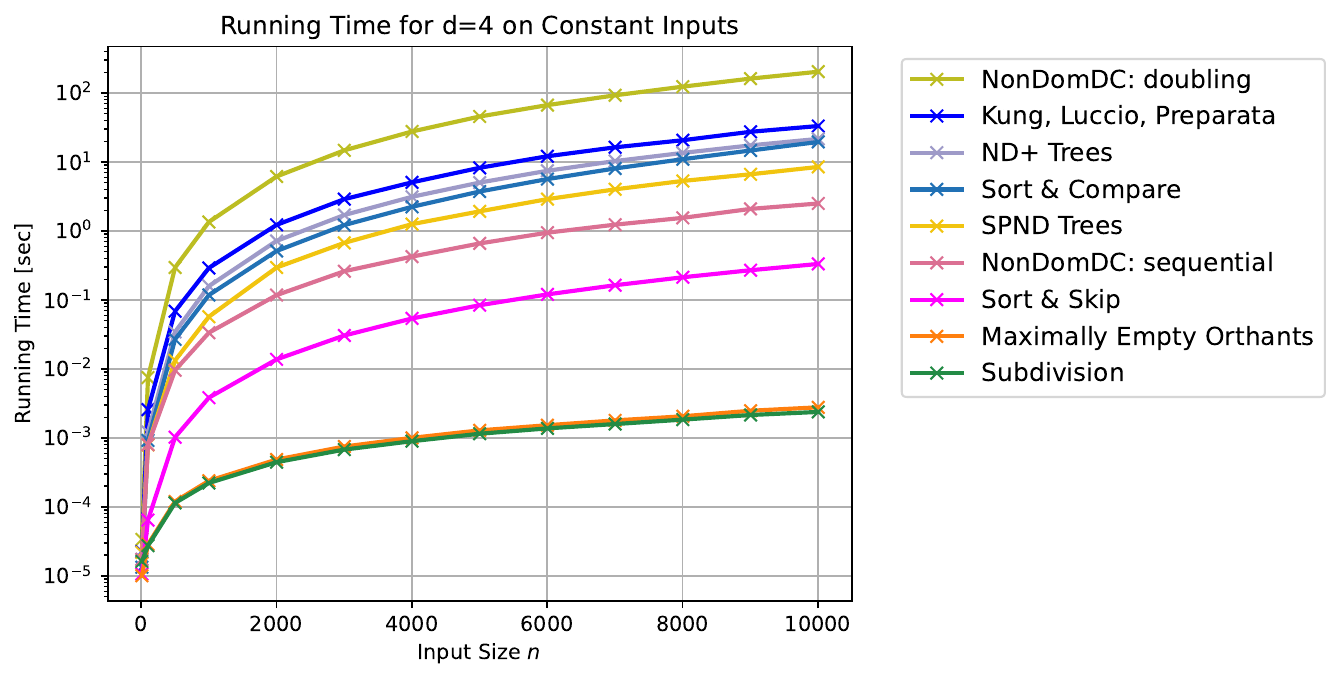}\\
    \includegraphics[width=0.49\linewidth]{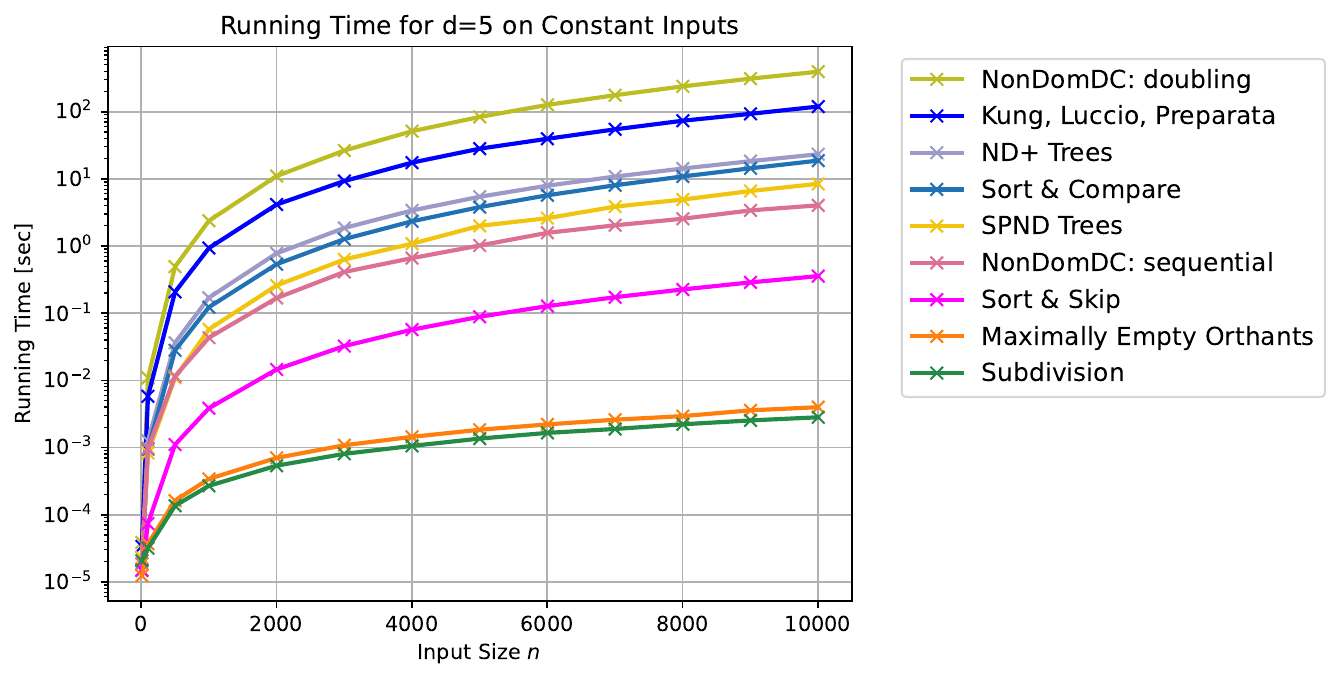}\hfill
    \includegraphics[width=0.49\linewidth]{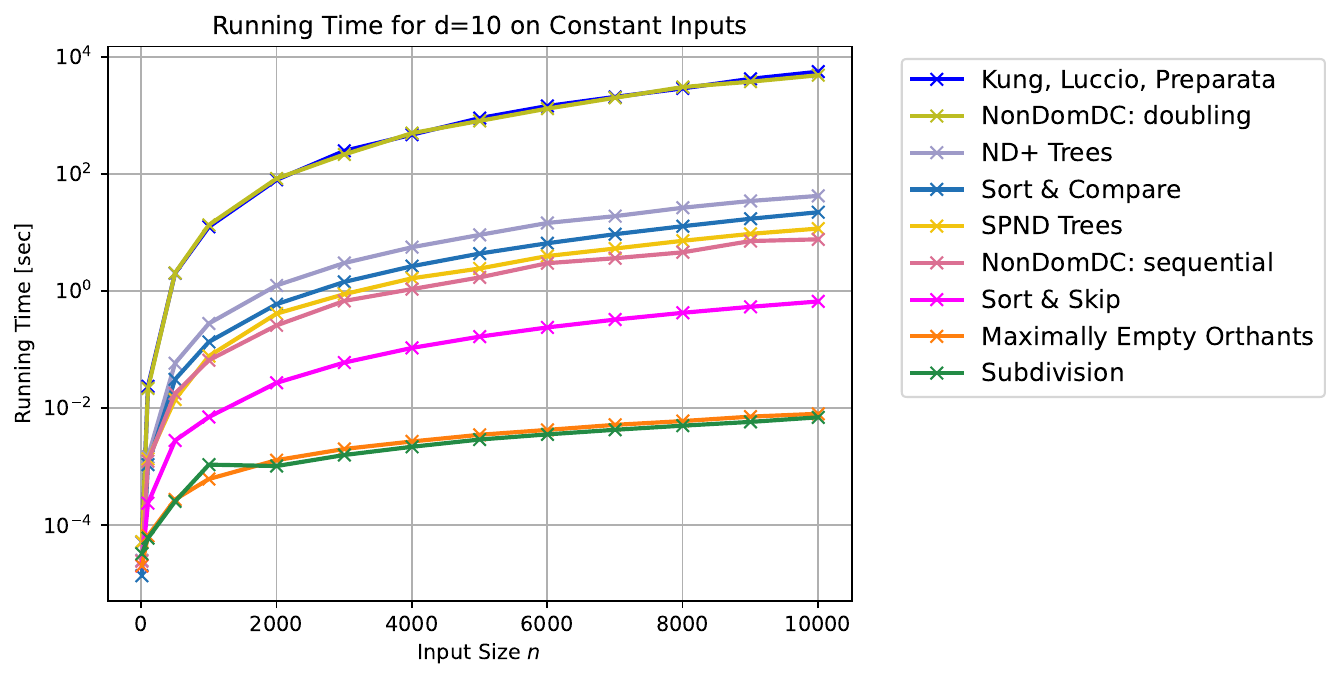}\\
    \caption{Running times on generated data having a constant output size across $d \in \{3,4,5,10\}$.}
    \label{fig:constant}
\end{figure}

The subdivision and maximal empty orthants algorithms are the first algorithms for the Pareto sum problem in $d \geq 3$ dimensions with output-sensitive running times. Hence, we investigate their practical performance on instances with small output sizes. In particular, we use the \textit{constant} generator described in Section~\ref{sub:generator}, which ensures that the Pareto sum always consists of $k=12$ points, regardless of the input size $n$ and the dimension $d$. Figure~\ref{fig:constant} shows the running times of all algorithms on these instances for $d \in \{3,4,5,10\}$. As predicted by our theoretical analysis, the subdivision and maximal empty orthants algorithms consistently outperform all competing algorithms by more than three orders of magnitude across all dimensions (e.g., a speedup of $4500$ over the best competing approach for $d=3$), with subdivision being slightly faster than maximal empty orthants. In contrast to the previous experiment, KLP performs poorly on these instances, and its performance deteriorates further with increasing dimension. For $d=10$, KLP requires 92 minutes on average for the largest instance, whereas subdivision computes the corresponding Pareto sum in only 6 milliseconds. Together with its quadratic space consumption, this renders KLP ill-suited for such instances. The best-performing competing approach is the sequential version of NonDomDC, since it sequentially merges Pareto subsets, which are extremely small here. Compared to Sort \& Skip, our best-performing algorithm in the previous experiments, subdivision achieves a speedup of $58$ for $d=3$ and of two orders of magnitude for $d \geq 4$. Still, Sort \& Skip remains at least one order of magnitude faster than all competing approaches.

\subsubsection{Beyond Three Dimensions}
\begin{figure}
    \centering
    \includegraphics[width=0.49\linewidth]{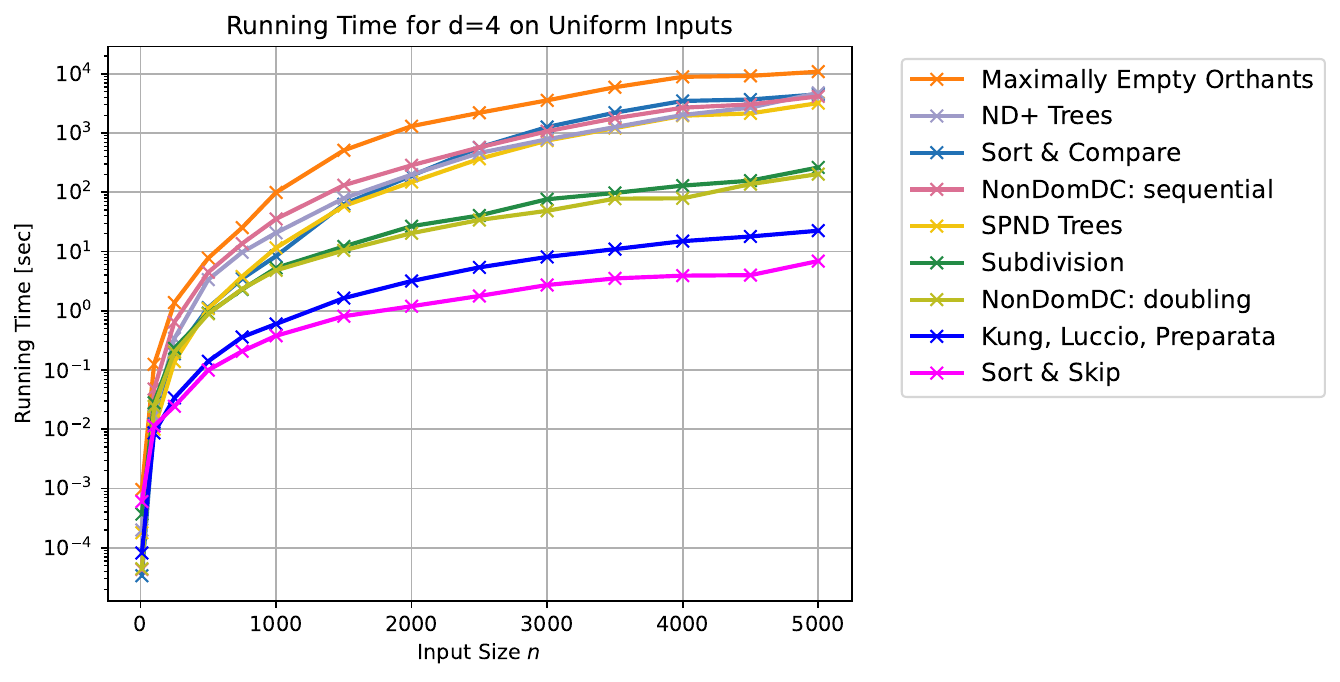} \hfill
    \includegraphics[width=0.49\linewidth]{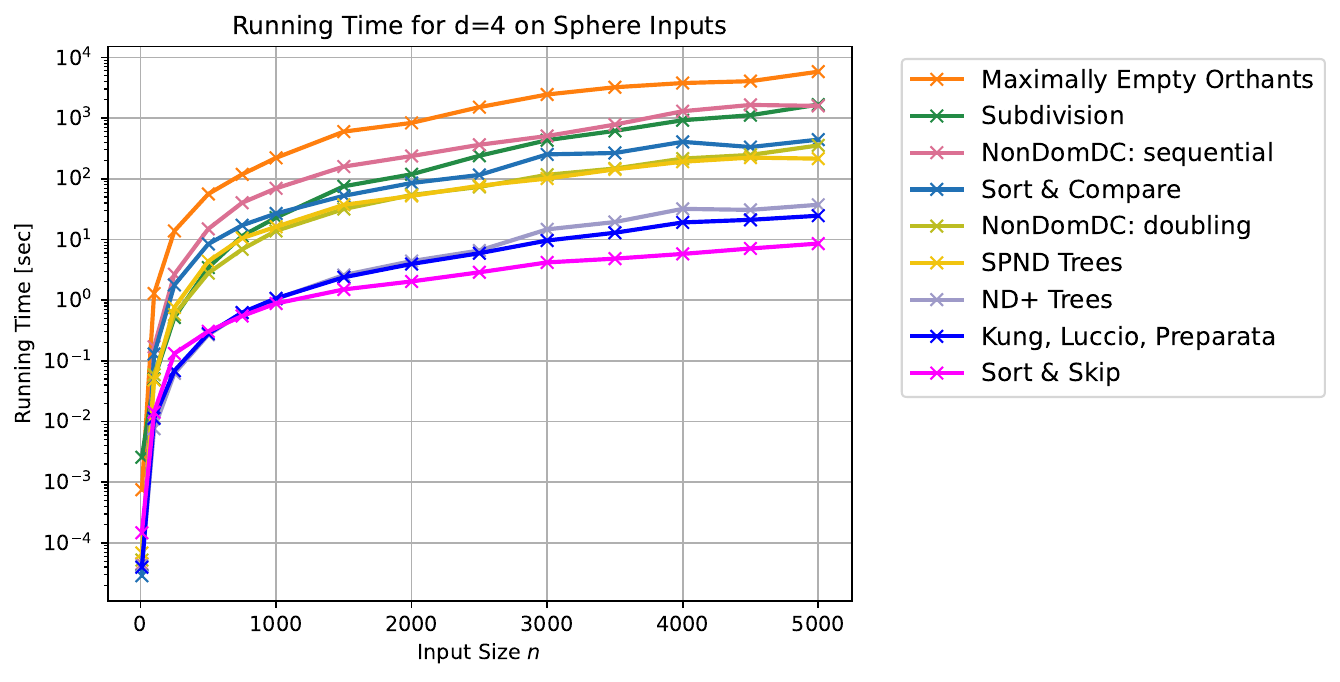}\\
     \includegraphics[width=0.49\linewidth]{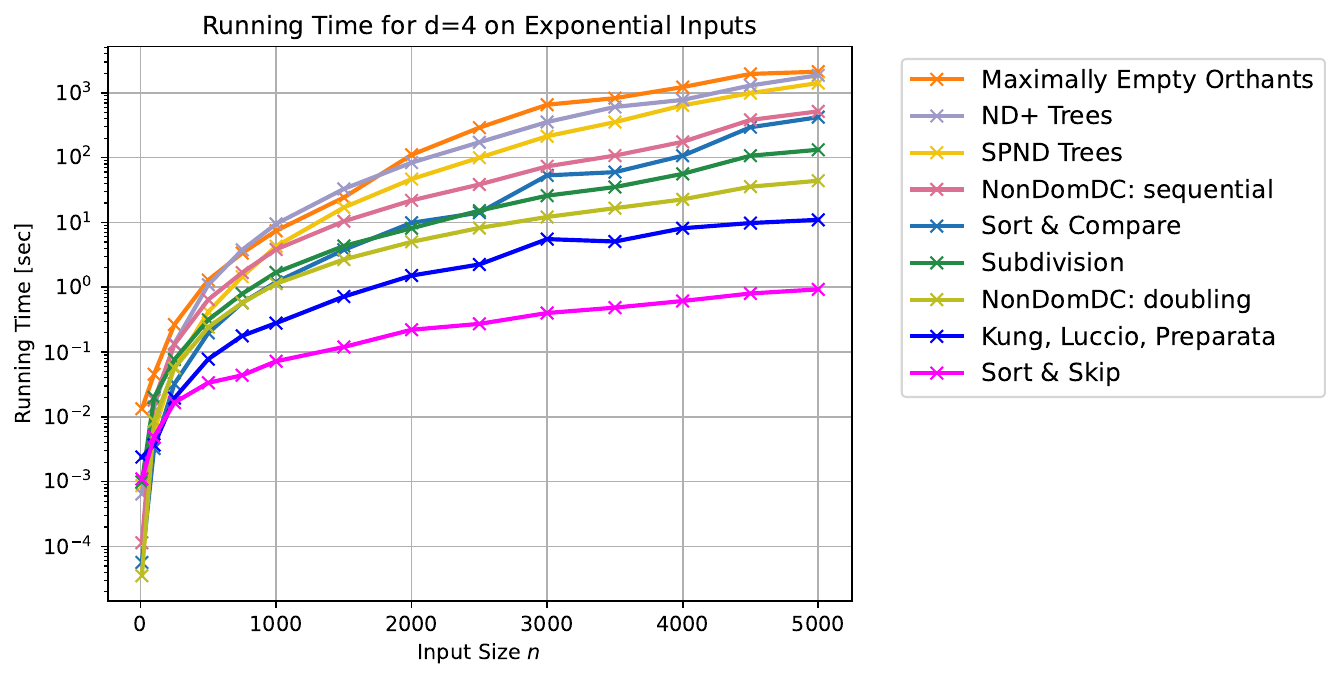} \hfill
    \includegraphics[width=0.49\linewidth]{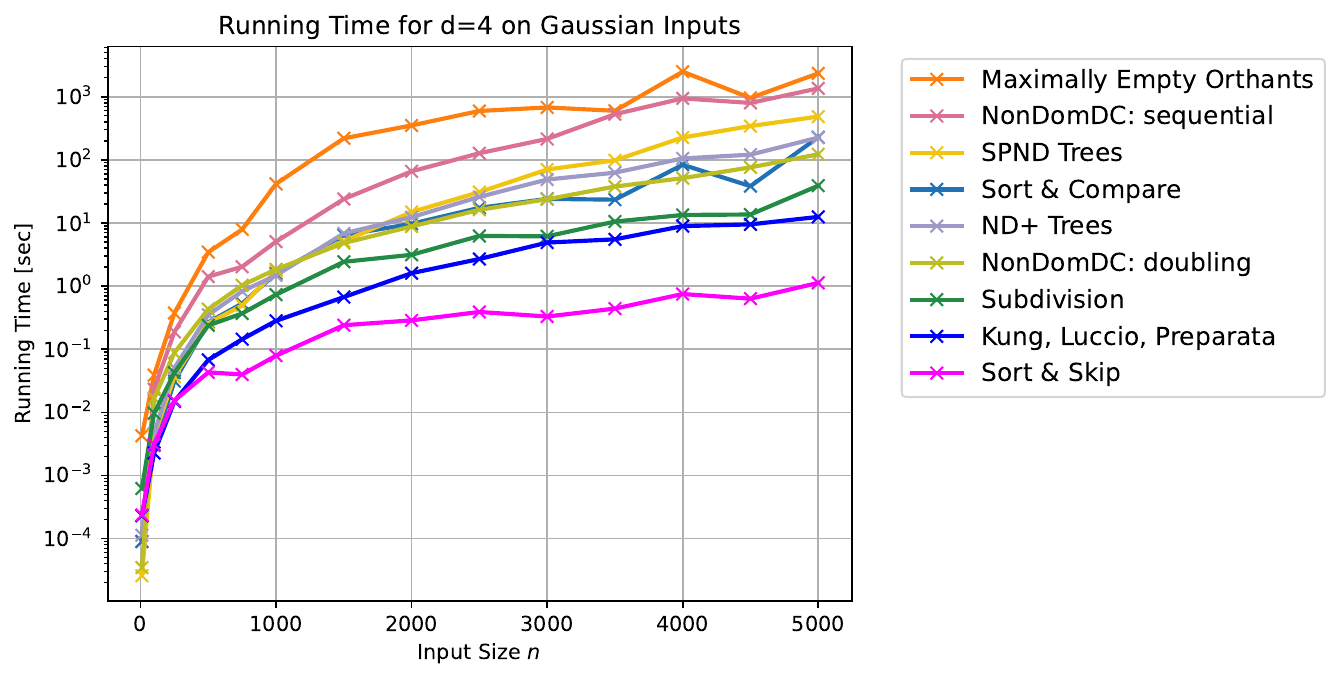}\\
    \caption{Running times on generated data in $d=4$ dimensions following the uniform, sphere, exponential and Gaussian generators.}
    \label{fig:results4d}
\end{figure}

\begin{figure}
    \centering
    \includegraphics[width=0.49\linewidth]{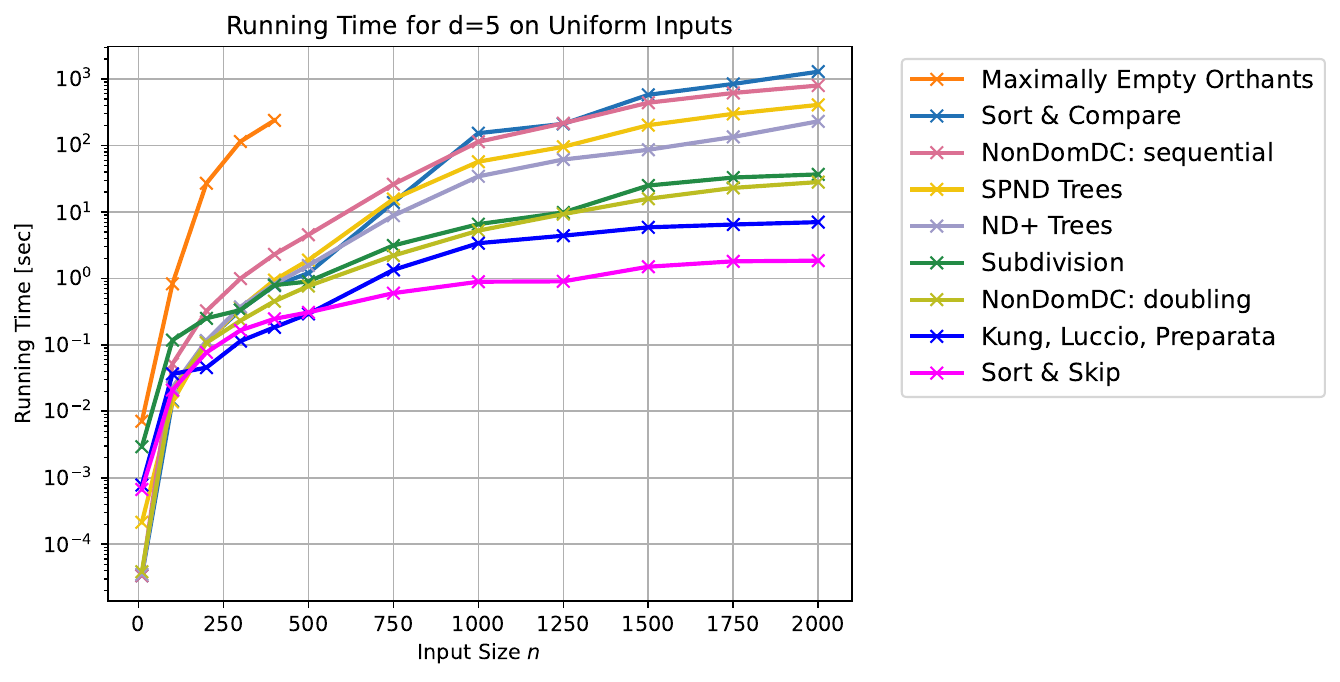} \hfill
    \includegraphics[width=0.49\linewidth]{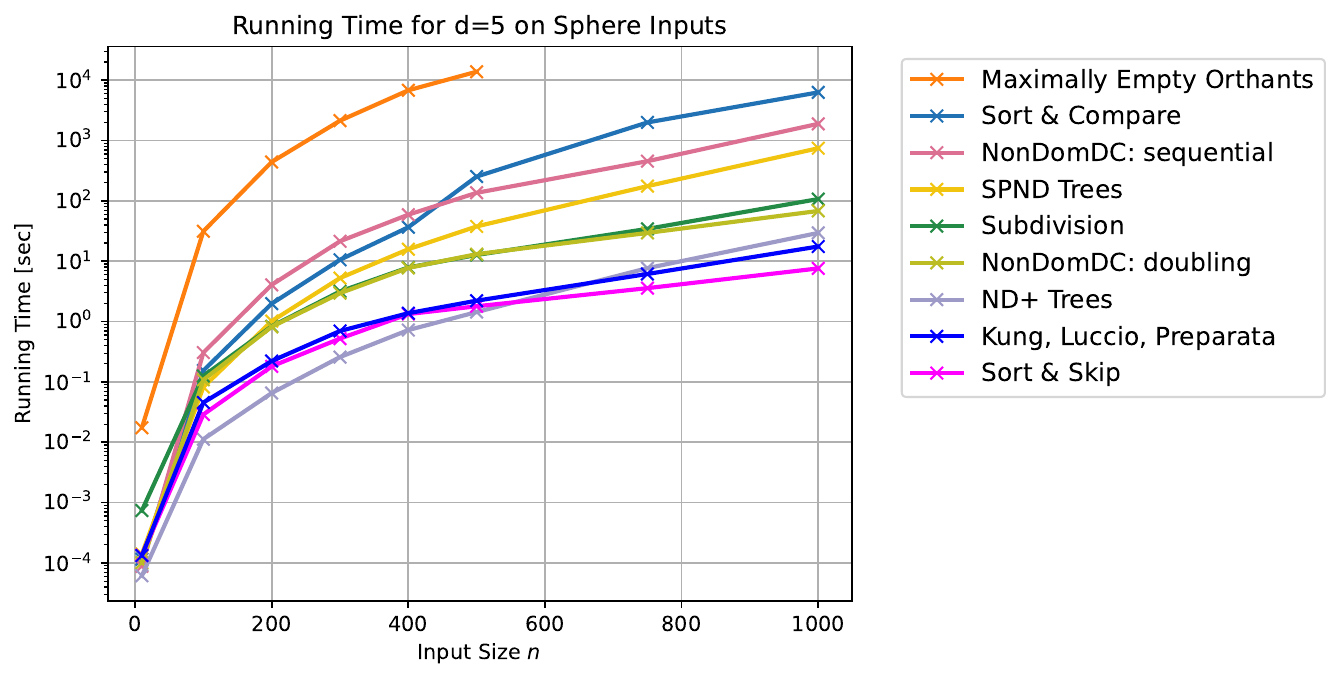}\\
     \includegraphics[width=0.49\linewidth]{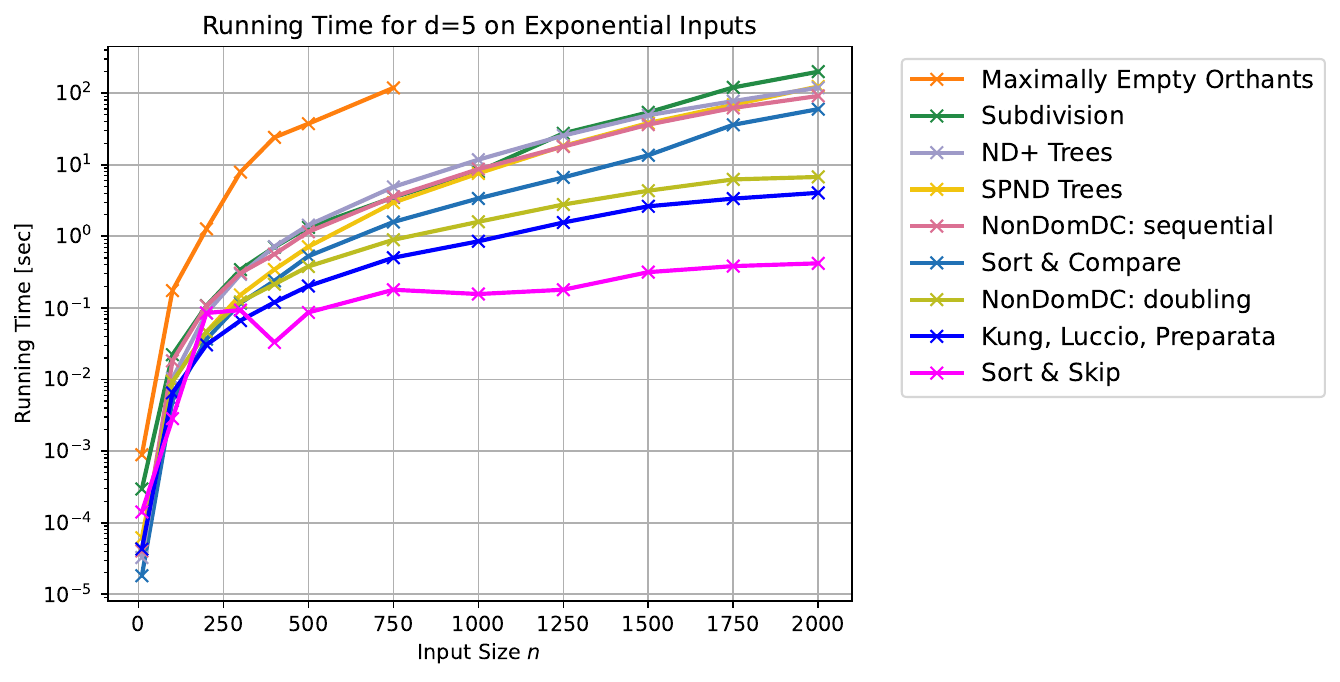} \hfill
    \includegraphics[width=0.49\linewidth]{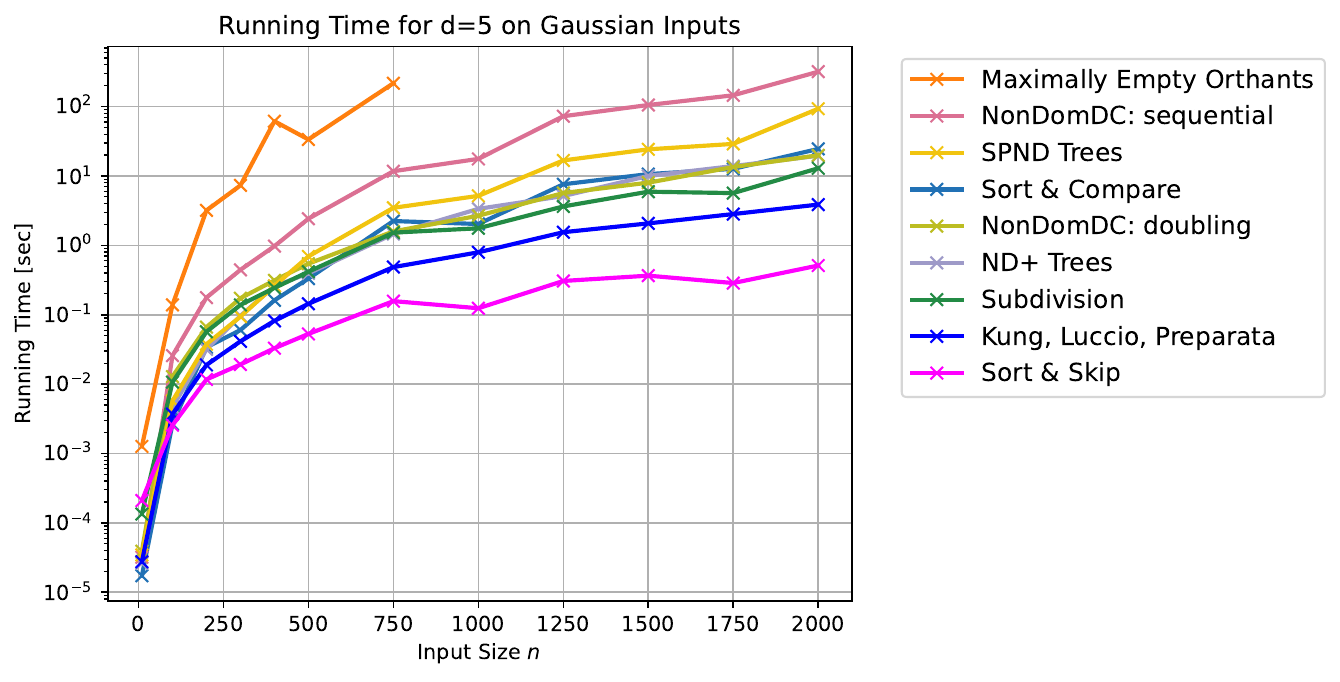}\\
    \caption{Running times on generated data in $d=5$ dimensions following the uniform, sphere, exponential and Gaussian generators.}
    \label{fig:results5d}
\end{figure}

\begin{figure}
    \centering
    \includegraphics[width=0.49\linewidth]{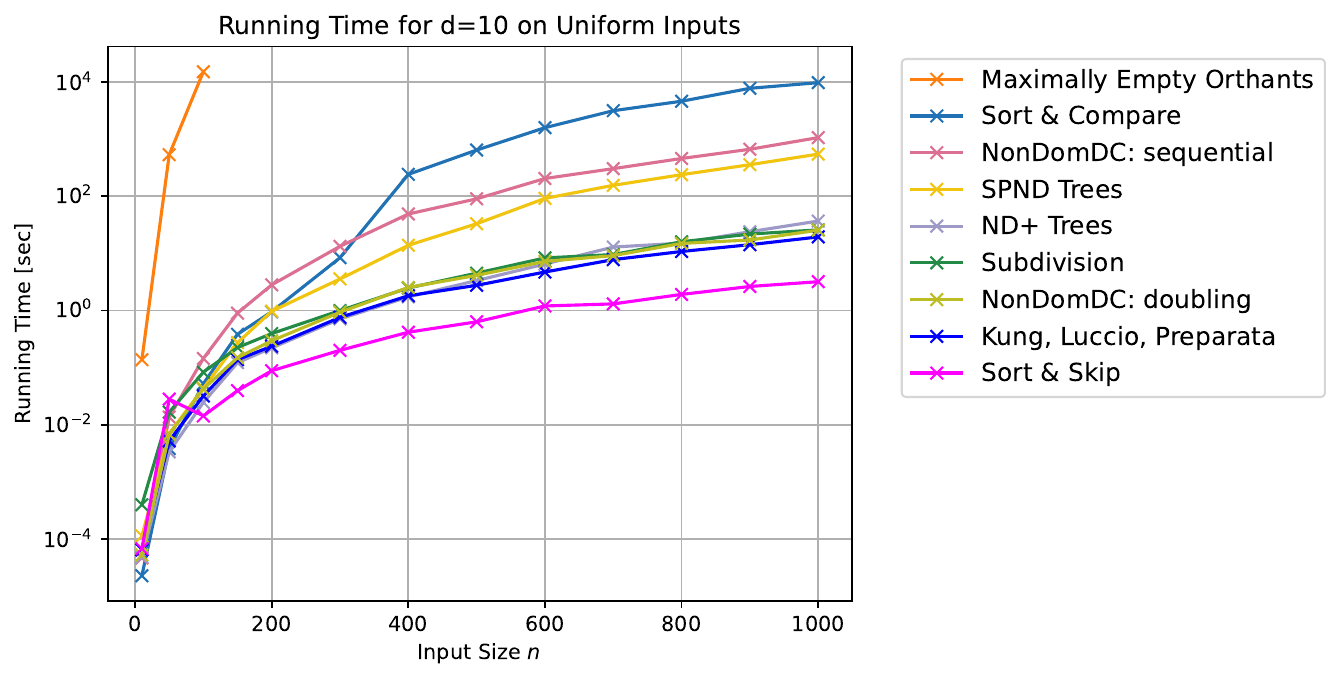} \hfill
    \includegraphics[width=0.49\linewidth]{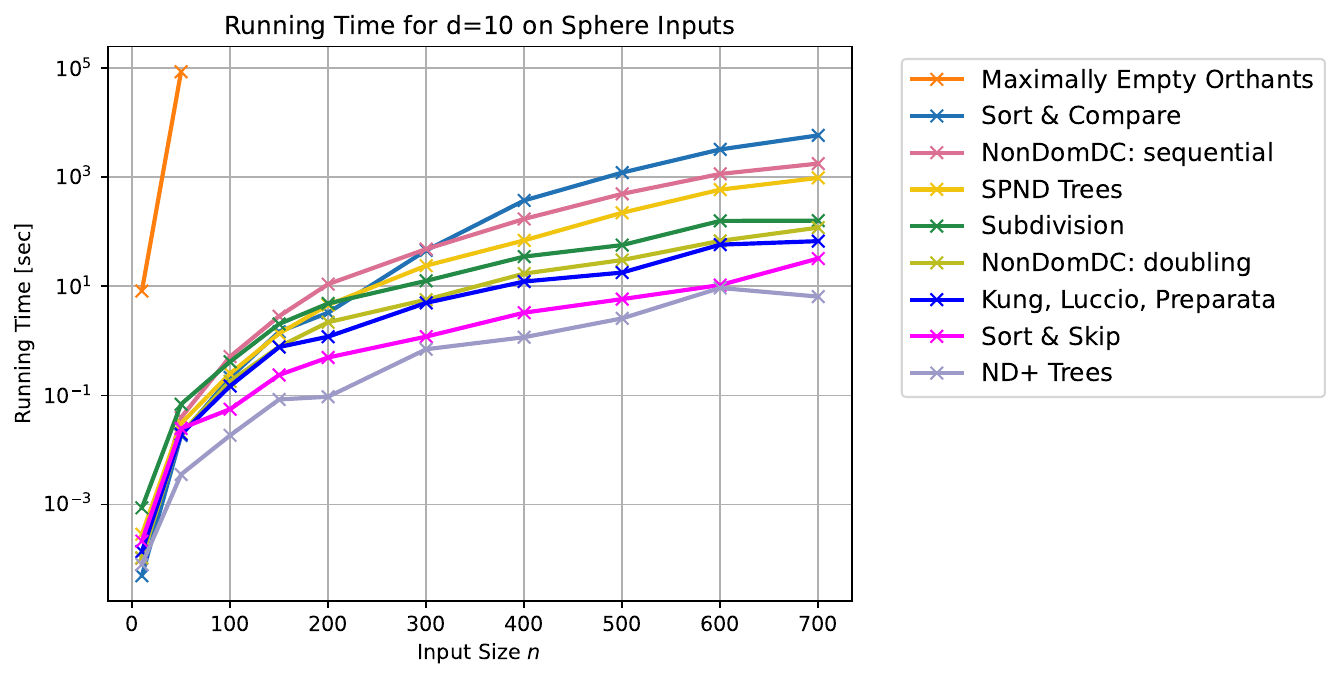}\\
     \includegraphics[width=0.49\linewidth]{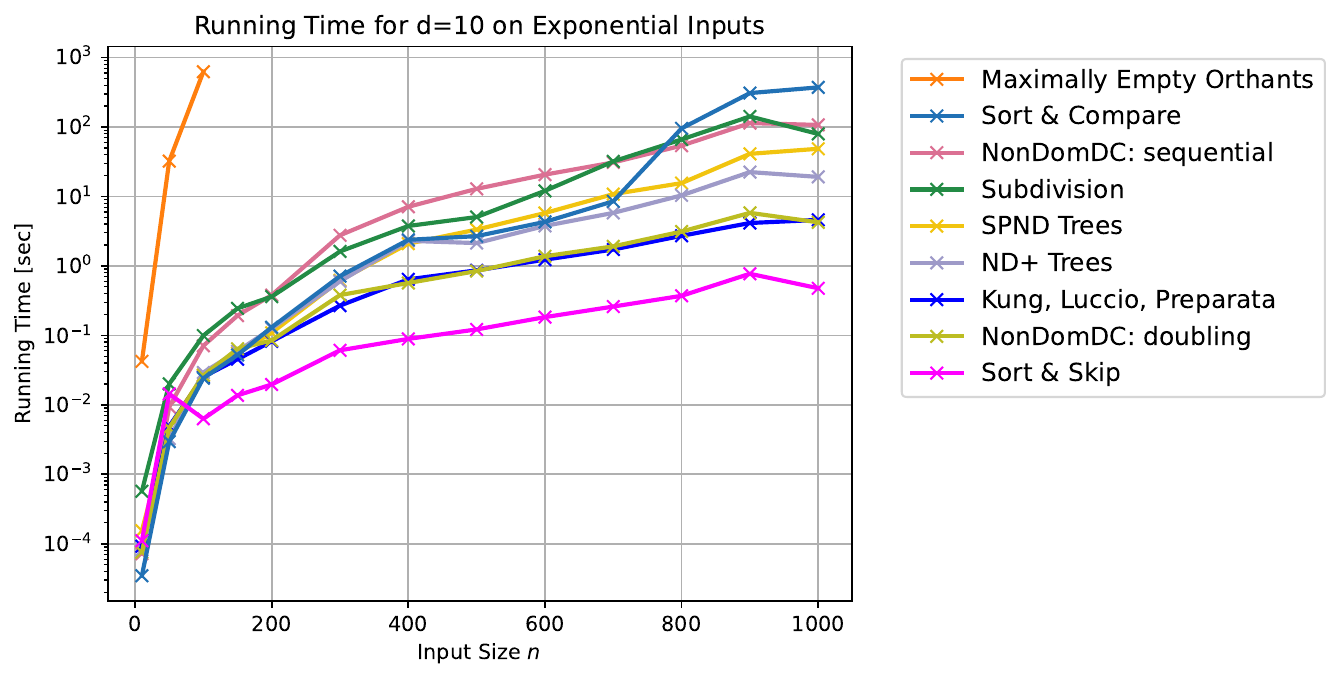} \hfill
    \includegraphics[width=0.49\linewidth]{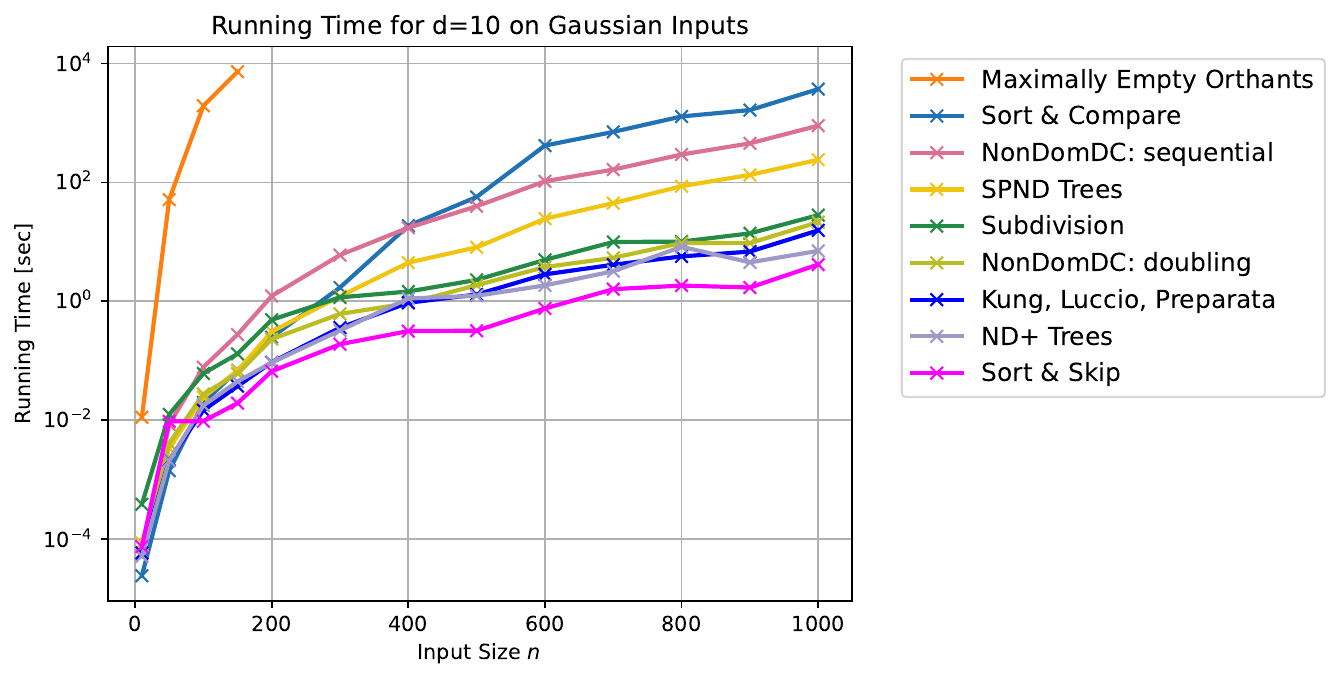}\\
    \caption{Running times on generated data in $d=10$ dimensions following the uniform, sphere, exponential and Gaussian generators.}
    \label{fig:results10d}
\end{figure}

Figures~\ref{fig:results4d}, \ref{fig:results5d}, and~\ref{fig:results10d} report the running times of all algorithms for $d=4$, $d=5$, and $d=10$ dimensions, respectively, on instances generated by the uniform, sphere, exponential, and Gaussian generators. For $d=4$ and $d=5$, Sort \& Skip is consistently the fastest algorithm, followed by KLP. On exponential and Gaussian inputs, Sort \& Skip achieves speedups of up to one order of magnitude over KLP. In contrast, maximal empty orthants is the slowest algorithm and exceeds the time limit of three hours from $d=5$ onwards. ND$^+$ trees perform significantly better on sphere instances than on those of the other generators, presumably because the output size is smaller for sphere inputs, as indicated in Figure~\ref{fig:outputGen}. For $d=10$, this effect becomes even more pronounced: ND$^+$ trees are the fastest algorithm on sphere inputs and also outperform KLP on Gaussian inputs. Sort \& Skip remains the fastest algorithm on uniform, exponential, and Gaussian inputs, achieving speedups of $6.0$ to $9.7$ over KLP on uniform and exponential inputs and of $4.5$ over ND$^+$ on Gaussian inputs. The two output-sensitive algorithms show contrasting behavior: maximal empty orthants exceeds the time limit already for small input sizes and is thus not applicable in such high dimensions, whereas subdivision scales similarly to the competing approaches, making it the more robust of the two output-sensitive algorithms.

\subsection{Results on Real-World Data}\label{sub:benchmark}
\begin{figure}
    \centering
    \includegraphics[width=0.9\linewidth]{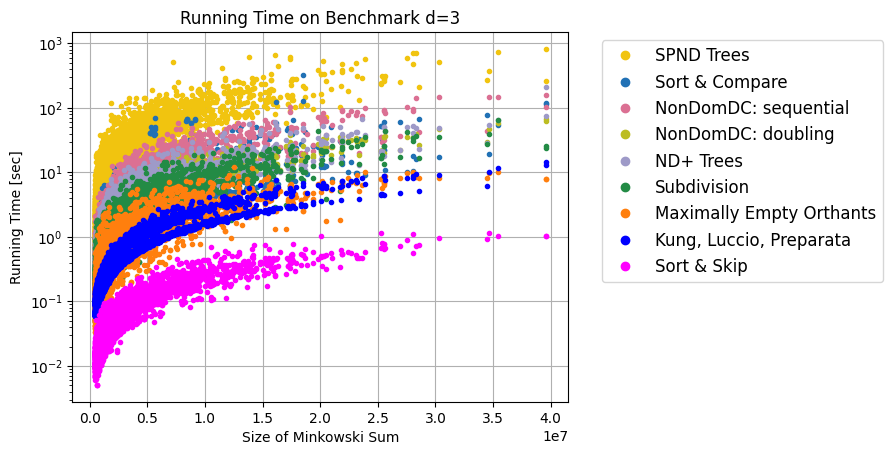}
    \caption{Running times on route planning benchmark using $d=3$ cost dimensions.}
    \label{fig:benchmark_all}
\end{figure}

For the route planning benchmark, we start with $d=3$ cost dimensions (distance, travel time, and elevation gain). Figure~\ref{fig:benchmark_all} depicts the running times of all algorithms on each instance. As in the experiments on generated data, Sort \& Skip consistently outperforms all other algorithms. Compared to KLP, the second-best algorithm, Sort \& Skip achieves an average speedup of $8$ and a maximum speedup of $35$. Especially on real-world data, output-sensitive space consumption is crucial for designing efficient and resource-friendly algorithms, as discussed in Section~\ref{sub:OutputExp}. Note that while our machine provides 256~GB of RAM, our algorithms with output-sensitive space consumption require only a fraction of these resources. In contrast, KLP may well exceed the available memory on instances arising in practical applications. Regarding the algorithms with output-sensitive running times, both subdivision and maximal empty orthants exhibit consistent running times on this benchmark due to the small output sizes, which amount to only about $1 \%$ of the Minkowski sum (see Figure~\ref{fig:outputBench}). In contrast to most generated inputs, maximal empty orthants is now faster than subdivision, which can be attributed to the lower number of required regions, as described in Section~\ref{sec:numberRegions}. Among the remaining competing approaches, ND$^+$ trees perform best, while SPND trees are the slowest.

\begin{table}[t]
  \centering
  \caption{Average and maximum speedup of the Sort \& Skip algorithm over the KLP algorithm on the route planning benchmark for $d \in \{3,4,5,8\}$ cost dimensions derived from the running times shown in Figure~\ref{fig:benchmark_level}.}
  \label{tab:speedupBench}
  \begin{tabular}{l|rrrr} \hline
     & \quad $d=3$ & \quad $d=4$ & \quad $d=5$ & \quad $d=8$ \\ \hline
    Average speedup & $9.0$ & $2.3$ & $3.8$ & $15.8$ \\
    Maximum speedup & $55.5$ & $10.1$ & $28.6$ & $162.4$ \\ \hline
  \end{tabular}
\end{table}

\begin{figure}
    \centering
    \includegraphics[width=0.49\linewidth]{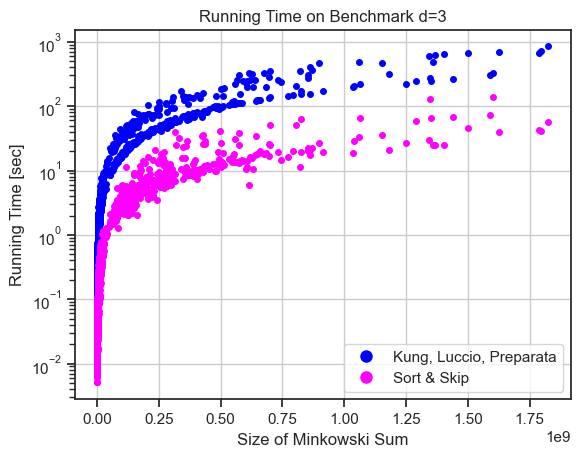} \hfill
    \includegraphics[width=0.49\linewidth]{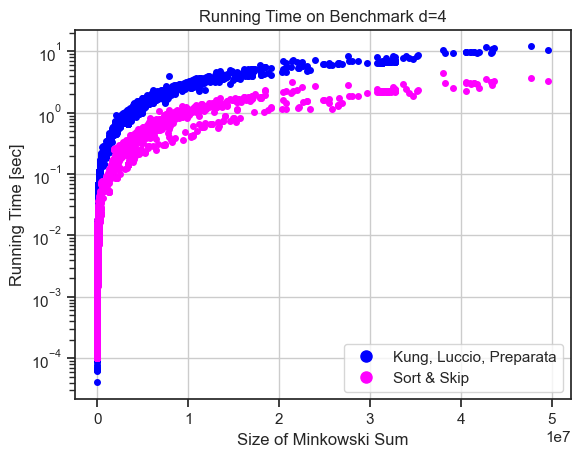} \\
    \includegraphics[width=0.49\linewidth]{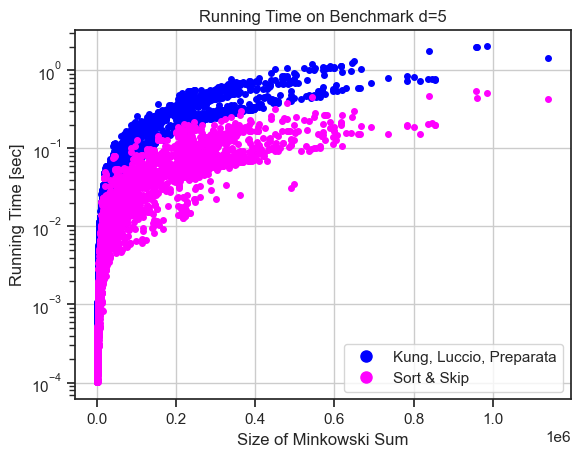} \hfill
    \includegraphics[width=0.49\linewidth]{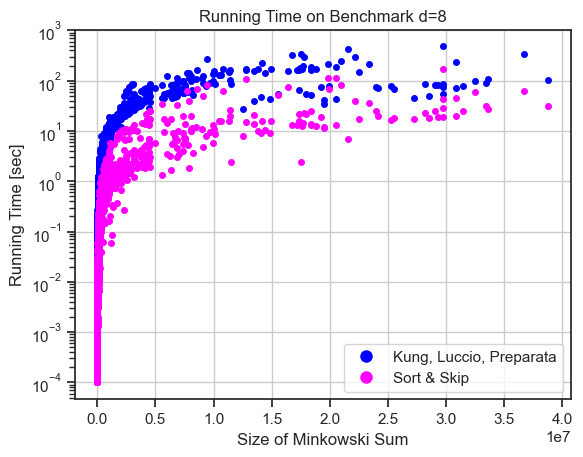}
    \caption{Running times on route planning benchmark considering $d=3, 4, 5, 8$ cost dimensions.}
    \label{fig:benchmark_level}
\end{figure}

Based on these observations, the final experiment focuses on the two best-performing algorithms, namely our Sort \& Skip algorithm and KLP, the best competing approach. Figure~\ref{fig:benchmark_level} depicts their running times on the route planning benchmark for $d \in \{3,4,5,8\}$ cost dimensions, with instance sizes ranging from about one million to one billion Minkowski sum points. Across all instances, Sort \& Skip is consistently faster than KLP, with the resulting speedups summarized in Table~\ref{tab:speedupBench}. On average, the largest speedups occur for $d=3$ and $d=8$, the latter reaching $15.8$ and thus exceeding one order of magnitude. For $d=4$ and $d=5$, Sort \& Skip achieves average speedups of $2.3$ and $3.8$, respectively. This drop partially coincides with the output ratios reported in Figure~\ref{fig:outputAllBench}: from $d=3$ to $d=5$, the median ratio of Pareto-optimal points in the Minkowski sum rises from $0.07 \%$ to $9.2 \%$, suggesting that the advantage of Sort \& Skip decreases as the relative output size grows. For $d=8$, however, the median ratio remains at a similar level of $8.0 \%$, while the speedup increases substantially, indicating that further factors, such as the differing instance sizes, affect the performance gap.

A similar pattern emerges for the maximum speedups: for $d=3,4,5$, Sort \& Skip outperforms KLP by at least one order of magnitude, and for $d=8$, the maximum speedup of $162.4$ even exceeds two orders of magnitude. Beyond running time, Sort \& Skip requires only output-sensitive space, whereas the quadratic space consumption of KLP becomes prohibitive for instances of this scale, as storing up to one billion Minkowski sum points quickly exhausts the available memory in practical applications. Overall, these results underline the practical suitability of Sort \& Skip for real-world multi-criteria route planning.

\section{Conclusion and Future Work}
We presented three algorithms for the Pareto sum problem in every fixed dimension $d \geq 3$. Sort \& Skip is simple, uses output-sensitive space, and consistently outperforms the state of the art on synthetic and real-world data. Spatial Subdivision and Pareto Sum via maximal empty orthants are, to the best of our knowledge, the first algorithms for $d \geq 3$ whose running time is output-sensitive, which answers an open question of~\cite{FunkeHSST24LB}. They are faster by orders of magnitude when the output is small. For $d = 3$ and $k \in \bigO(n)$, the latter runs in time $\tilde{\bigO}(nk)$, which matches the two-dimensional case up to logarithmic factors.

Several questions remain open. First, is a dependence on the dimension in the exponent of the output size necessary? We believe that it is. The maximal empty orthant algorithm cannot avoid it, because the number of maximal empty orthants is $\Theta(k^{\lfloor d/2 \rfloor})$ in the worst case ~\cite{KRSV08}, so a better bound needs a different representation of the search region, maybe this can be explained via a fine-grained lower bound. Secondly, the boxes in the subdivision algorithm seem to grow linearly in practice, can we maybe explain this using smoothed analysis?  Finally, on the practical side, Sort \& Skip is the fastest algorithm unless the output is small, although its running time is quadratic. It would be interesting to combine it with the output-sensitive algorithms, for example by choosing the algorithm based on an estimate of the output size.

\subsection*{Acknowledgements}
We thank Ernst Althaus, Marvin Künnemann-Goos and Sabine Storandt for helpful discussions.

\subsection*{AI Declaration}
We have used Opus 5.5 to aid with the implementation and suggestions of engineering techniques in Section \ref{sec:eng-query}. Moreover when prompted if there was a faster algorithm or better way to store the boxes than the subdivision algorithm it found the very relevant work of Klamroth, Lacour and Vanderpooten \cite{KLV15}.  We relied on Opus 5.5 and Fable 5.2 to restate the results we need for the maximal empty orthants algorithm (Section~\ref{sec:meo}) in our notation and to draft the proofs of the known results of \cite{KLV15}. Finally, we have used Fable 5.2 for proofreading, feedback, literature search, to create TikZ figures and rewriting suggestions. Fable 5.2 found a simple proof of Lemma \ref{lemma:boxes-d}, which we kept. All content was checked by the authors, who take full responsibility for it.
\bibliography{lipics-v2021-sample-article}
\appendix

\section{Generating Constant Output Size} \label{sec:const_out}
For non-negative sets $A,B$ of size $n$, with maximum value $M$ in any dimension, we construct constant-size sets \[A^+ = \{(-5M,5M,0),(-4M,4M,0),(M,-2M,0),(2M,-3M,0)\}\] and $B^+ = \{(-M,M,0),(M,-M,0),(3M,-3M,0) \}$. The resulting augmented sets $A^* = A \cup A^+$ and $B^*=B \cup B^+$ are Pareto sets, since the augmenting points are chosen to be mutually non-dominated with points in the original sets. However, all points in the original Minkowski sum $A+B$, and all points in $A+B^+$ and $A^+ +B$, are dominated by points in $A^+ + B^+$, leaving a Pareto sum $PS(A^*,B^*)$ of constant size. This construction follows Theorem $13$ in \cite{GokajKST25} and adapts it to three dimensions. For higher dimensions $d > 3$, the construction generalizes by simply concatenating $d-3$ zero-entries to the points in $A^+$ and $B^+$ to fill up to the given dimension. 

\section{Competing Approaches}
\label{sec:competing}
\subsection*{A Brute Force Algorithm}
\label{sub:bruteForce}
The straightforward idea to compute the Pareto sum of two Pareto sets $A,B$ is to first obtain their Minkowski sum $M$. Then, for each point $p \in M$ we naively determine whether it is dominated by another point by comparing $p$ to all other points in $M$. If $p$ is non-dominated, it is added to the Pareto sum $C$. However, this dominance check requires $\bigO(n^2)$ time per point and thus the overall running time for the Brute Force algorithm is in $\bigO(n^4)$. In terms of the space consumption, we can simply compute the coordinate values of $p$ on demand, hence we do not need to store the entire Minkowski sum resulting in an output-sensitive space consumption in $\bigO(n+k)$. By adapting the dominance check, this algorithm can be extended for arbitrary dimensions.

\subsection*{SPND Tree}
The space-partitioned non-dominance trees (SPND) \cite{lang2022space} arrange $d$-dimensional points of a Pareto set in leaf nodes of a $(d-1)$-nary tree ensuring that the bounding rectangles of all children are non-overlapping. In order to maintain balance in the tree, rebuilding is performed after $512$ insertions. The Pareto sum is obtained by computing the Minkowski sum $M=A+B$ and deciding for each point $m \in M$ if it is non-dominated against the tree while dominated points are deleted from the tree. After processing $M$, the final Pareto sum is the set stored in the SPND tree.

\subsection*{NonDomDC}
The idea for the NonDomDC approach \cite{klamroth2024efficient} is that columns/rows of the Minkowski sum matrix are Pareto sets. The algorithm then merges columns of $M$ until the final Pareto sum is obtained. In the implementation, we use SPND trees to represent the result of the merge procedure and perform the dominance check against as suggested by the authors in \cite{klamroth2024efficient}. NonDomDC offers two variants: the first merges columns sequentially and the second merges columns in a merge-sort like manner called doubling NonDomDC. 

\subsection*{ND+ Tree}
The most recent ND+ trees \cite{karathanasis_et_al:LIPIcs.ESA.2025.59} are binary trees storing of a given Pareto set in leaf nodes of size at most $m$. In each level of the ND+ tree rooted at $v$, one dimension is fixed and the two children are formed by having smaller or larger values than the median of all points stored in the subtree of $v$ in the given level dimension. The Pareto sum is obtained by computing $M$, sorting $M$ lexicographically and performing the dominance check for each point in $M$ while omitting the first dimension. Due to the initial sorting, this algorithm ensures that only points of the final Pareto sum are ever inserted into the tree, whereas the SPND trees might include points that are later pruned. Since the parameter $m$, the number of points stored in one leaf node, was not given clearly in the paper, we determined a suitable choice for our experiments in a sensitivity analysis.

\subsection*{KLP}
The Kung-Luccio-Preparata (KLP) algorithm \cite{kung1975finding} computes and sorts the Minkowski sum and then performs the dominance check for each point by using a projection to two-dimensions. Using a red-black tree to maintain current points of the projected two-dimensional Pareto front, the dominance check boils down to a query on said tree. Non-dominated points are then added to the Pareto sum and the tree is updated, deleting dominated points if necessary.

\subsection*{UPool}
The UPool algorithm \cite{kerberenes2022computing} uses the structure of the Minkowski sum and a priority queue to process points in lexicographic order. A point is inserted into the queue once both of its orthogonal parents have been processed. Candidates extracted from the queue are checked for dominance against previously established Pareto sum points with the use of a k-d-tree. Since the points are processed in lexicographic order, no pruning of the tree is necessary.

\end{document}